\documentclass[10pt,letterpaper]{article}

\usepackage[T1]{fontenc}
\usepackage{lmodern,microtype}
\usepackage[margin=2.1cm]{geometry}
\usepackage{amsmath,amssymb,bm}
\usepackage{fixcmex}
\usepackage{graphicx,booktabs}
\usepackage{placeins}
\usepackage[font=small,labelfont=bf,skip=7pt]{caption}

\usepackage{tikz}
\usetikzlibrary{arrows.meta,decorations.markings}
\usepackage{pgfplots}
\usepgfplotslibrary{groupplots}
\pgfplotsset{compat=1.15}

\usepackage[
  backend=bibtex,
  style=numeric,
  sorting=none,
  giveninits=true,
  maxbibnames=99
]{biblatex}
\makeatletter
\ifdefstring{\abx@version}{3.21}{%
  \iftoggle{blx@bibtex}{%
    \AtBeginDocument{%
      \ifcsundef{blx@lastcites@0}
        {\csletcs{blx@lastcites@0}{blx@prelim@lastcites@0}}{}}%
  }{}%
}{}
\makeatother

\usepackage{hyperref}
\usepackage[nameinlink,noabbrev]{cleveref}
\hypersetup{
	pdftitle={sl2cfoam++: Recurrence-based and hypergraph-aware library for the computation of Lorentzian EPRL spin-foam amplitudes},
	pdfauthor={Jeremy Martinon},
    colorlinks=true,
    urlcolor=blue,
    linkcolor=black,
    citecolor=blue
    }
\AddToHook{env/table/begin}{\renewcommand{\arraystretch}{1.12}}
\allowdisplaybreaks[1]
\numberwithin{equation}{section}
\newcommand{\foam}{\texttt{sl2cfoam++}}
\newcommand{\nextfoam}{\texttt{sl2cfoam-next}}
\newcommand{\SU}{\ensuremath{\mathrm{SU}(2)}}
\newcommand{\SL}{\ensuremath{\mathrm{SL}(2,\mathbb C)}}
\newcommand{\dd}{\mathrm d}
\newcommand{\ii}{\mathrm i}
\newcommand{\calE}{\mathcal E}
\newcommand{\Dl}{\Delta\ell}
\newcommand{\threej}[6]{\begin{pmatrix}#1&#2&#3\\#4&#5&#6\end{pmatrix}}
\newcommand{\sixj}[6]{\begin{Bmatrix}#1&#2&#3\\#4&#5&#6\end{Bmatrix}}

\definecolor{benchCPU}{HTML}{0072B2}
\definecolor{benchGPU}{HTML}{D55E00}
\definecolor{benchNext}{HTML}{444444}
\pgfplotsset{
  benchmark axis/.style={
    width=.267\textwidth,height=3.7cm,scale only axis,
    axis line style={black!55},tick style={black!55},
    tick label style={font=\scriptsize},label style={font=\small},
    title style={font=\small},grid=major,
    major grid style={black!10},minor tick num=0,
    log basis y=10,unbounded coords=jump,
    scaled ticks=false,legend cell align=left,
  },
  bench next/.style={benchNext,only marks,mark=square*,mark size=.8pt},
  bench cpu/.style={benchCPU,only marks,mark=*,mark size=.8pt},
  bench gpu/.style={benchGPU,only marks,mark=triangle*,mark size=1pt}
}

\title{\texttt{sl2cfoam++}: Recurrence-based and hypergraph-aware library
       for the computation of Lorentzian EPRL spin-foam amplitudes}
\author{Jeremy Martinon\\[.4em]
  \small Department of Physics, Florida Atlantic University,
  777 Glades Road, Boca Raton, FL 33431, USA\\
  \small\href{https://github.com/JMartinon/sl2cfoamxx}
             {\texttt{github.com/JMartinon/sl2cfoamxx}}}
\date{\today}

\begin{document}
\maketitle

\begin{abstract}
  We present \foam, a new C++ library for the numerical evaluation of
  Lorentzian Engle--Pereira--Rovelli--Livine (EPRL) spin-foam vertex
  amplitudes. The library combines a new recurrence-based algorithm for
  booster functions $B_4$ with sequence evaluation of Wigner $3j$/$6j$ symbols
  and hypergraph-aware tensor contractions, providing CPU and native multi-GPU
  evaluation paths for the vertex. By reusing partial tensor contractions, we
  reduce the leading arithmetic cost of dense vertex assembly from sixth to
  fifth order in the number of virtual-spin shells, with all other index
  dimensions held fixed. In direct benchmarks against \nextfoam, we observe
  speedups close to five orders of magnitude. On the same CPU, the computation
  time for a single fixed-intertwiners amplitude falls from more than 12 hours
  to $0.5$ seconds. We numerically investigate the semiclassical limit of the
  EPRL vertex, reaching spin scales of $\lambda=80$ and virtual-spin
  truncations of $\Delta \ell=40$. In this regime, we observe agreement
  between the numerical amplitudes and the semiclassical theory. For the
  two-vertex EPRL self-energy, we reach internal spins $K=48$ and virtual-spin
  truncations $\Dl=128$, finding growth compatible with a linear divergence
  over the sampled range.
\end{abstract}

\begingroup
  \linespread{0.96}\selectfont
  \tableofcontents
\endgroup
\clearpage

\section{Introduction}
\label{sec:intro}

The construction of a quantum theory of gravity requires reconciling the
dynamical nature of spacetime in general relativity with the principles of
quantum mechanics. Loop quantum gravity (LQG) provides a
background-independent and nonperturbative approach to this problem,
originating from the reformulation of general relativity in terms of
connection variables~\cite{Ashtekar1986}. Its kinematical Hilbert space admits
a basis of spin-network states, whose links carry irreducible representations
of \SU\ and whose nodes carry invariant intertwiners~\cite{RovelliSmolin1995}.
These states encode a quantum geometry: geometrical observables such as areas
and volumes acquire discrete spectra, with the spins and intertwiners
specifying the corresponding quantum numbers.

The spin-foam formalism provides a covariant description of the dynamics of
these states. A spin foam is a two-complex interpolating between spin
networks, with representations assigned to its faces and intertwiners to its
edges. Transition amplitudes are constructed as sums over these labels and can
be organized in terms of local face, edge, and vertex amplitudes
~\cite{ReisenbergerRovelli1997,Baez1998,Perez2013,Engle_2023}. In a simplicial
setting, the fundamental vertex is associated with a four-simplex, and more
complicated amplitudes are obtained by gluing several such building blocks and
summing over their common boundary data.

Among the four-dimensional spin-foam models, the
Engle--Pereira--Rovelli--Livine (EPRL) model is obtained by imposing the
simplicity constraints that relate topological BF theory to general
relativity~\cite{EPRL2008,FreidelKrasnov2008,Engle_2023}. In the Lorentzian
theory, the \SU\ representations carried by the boundary spin network are
embedded into unitary principal-series representations of \SL, with the
embedding controlled by the Barbero--Immirzi parameter $\gamma$. The resulting
four-simplex vertex depends on ten boundary spins, associated with its
triangular faces, and five intertwiners, associated with its tetrahedra.

A particularly important question is the relation between these quantum
amplitudes and classical discrete geometry. Coherent intertwiners provide
boundary states peaked on semiclassical tetrahedral geometries
~\cite{Livine2007}. For boundary data describing a nondegenerate Lorentzian
four-simplex, the large-spin expansion of the EPRL vertex contains oscillatory
contributions governed by the Regge action.~\cite{Regge1961,Barrett2010}. This
result provides one of the principal links between the spin-foam dynamics and
classical general relativity. Numerical calculations complement the
stationary-phase analysis by probing the approach to this asymptotic regime,
quantifying finite-spin effects, and evaluating amplitudes in regions where
the asymptotic approximation cannot be assumed~\cite{Dona2019}.

The Lorentzian vertex is, however, difficult to evaluate numerically. Its
original formulation involves noncompact \SL\ integrations and
infinite-dimensional representations. The booster decomposition reorganizes
the amplitude in terms of \SU\ recoupling invariants and Lorentzian booster
functions, at the price of introducing infinite sums over
virtual-spins~\cite{Speziale2017}. This decomposition enabled the development
of the original \texttt{sl2cfoam} library~\cite{DonaSarno2018}, the first
systematic numerical investigations of the Lorentzian EPRL vertex
~\cite{Dona2019}, and subsequently the \texttt{sl2cfoam-next}
library~\cite{Gozzini2021}. These tools substantially enlarged the class of
accessible amplitudes, but the rapidly increasing cost with the boundary spin
and virtual-spin truncation $\Dl$ remains a major limitation, particularly for
large-spin and multi-vertex calculations~\cite{Gozzini2021,DonaFrisoni2022}.

In this work we present \foam, a new C++ implementation of the Lorentzian EPRL
vertex. We first recall the vertex amplitude and its booster decomposition,
which identify the numerical ingredients required for its evaluation. We then
describe the computation of the booster functions, Wigner $3j$ and $6j$
symbols, and coherent-state coefficients, followed by the contraction
algorithms used to assemble them into fixed-intertwiner amplitudes, complete
vertex tensors, and coherent amplitudes. The library provides both CPU and
native CUDA backends, accessible directly from C++ as well as through
dedicated interfaces for Python, Julia, and Mathematica. Its algorithms change
the scaling of the dominant computational stages, and direct comparisons with
\texttt{sl2cfoam-next} show speedups close to five orders of magnitude. We use
this increased computational reach to investigate the large-spin behavior of
the Lorentzian EPRL vertex at larger spin scales and larger values of the
virtual-spin truncation $\Dl$ than were previously accessible numerically. We
also investigate the two-vertex self-energy divergence, using sampled
internal-spin increments up to $K=48$ and extrapolation in the virtual-spin
truncation. The resulting finite-range scaling is compatible with a linear
divergence.

\section{The Lorentzian EPRL vertex in the booster representation}
\label{sec:vertex}
\label{sec:boostdec}

\subsection{The EPRL state sum}

Consider an oriented two-complex $\mathcal C$ dual to a four-dimensional
simplicial triangulation. Its faces $f$, edges $e$, and vertices $v$
correspond respectively to triangles, tetrahedra, and four-simplices. We
restrict attention to the Lorentzian EPRL model with spacelike
tetrahedra~\cite{Conrady_2010}. Each face carries an \SU\ spin $j_f$, while
each edge carries an intertwiner label $i_e$ coupling the four spins incident
on that edge. For a closed two-complex, the partition function takes the
state-sum form~\cite{EPRL2008,Perez2013,Engle_2023}
\begin{equation}
  Z_{\mathcal C}
  =
  \sum_{\{j_f\},\{i_e\}}
  \prod_f A_f(j_f)\,
  \prod_e A_e(i_e)\,
  \prod_v A_v(\bm j_v,\bm i_v),
  \label{eq:partition-function}
\end{equation}
where $\bm j_v$ and $\bm i_v$ collect the spins and intertwiners incident on
$v$. The sums run over admissible labels. The face, edge, and vertex
amplitudes assign local weights to each labelled two-complex.

We use the face weight $A_f(j_f)=d_{j_f}$, where $d_j=2j+1$, and an
orthonormal intertwiner basis in which the edge weight is absorbed into the
vertex, so that $A_e(i_e)=1$~\cite{Engle_2023,Gozzini2021}. Equivalently, one
may use unnormalized intertwiners and an explicit edge weight $d_{i_e}$, as
in~\cite{Speziale2017,DonaFrisoni2022}. The relation between these conventions
is fixed below; throughout this paper, $A_v$ denotes the vertex in the
orthonormal boundary basis.

For a two-complex with boundary, the boundary spins and intertwiners are held
fixed, and the corresponding sum over internal labels defines an amplitude for
the prescribed boundary spin network. More general boundary states are treated
by linearity. Thus a multi-vertex calculation requires evaluating and
multiplying the local vertex amplitudes and summing over their shared data.
These internal sums need not converge without further regularization, even on
a finite two-complex ~\cite{Engle_2023}. Here we focus on the local vertex and
the representation of it used for numerical evaluation. A pedagogical account
of the construction and assembly of EPRL amplitudes is given
in~\cite{DonaFrisoni2022}.

\subsection{Boundary intertwiners and the simplicity map}

The boundary graph $\Gamma_5$ of a four-simplex has five nodes, labelled by
$a=1,\ldots,5$, and ten links $ab$, with $a<b$. A node represents a
tetrahedron and a link represents its triangle shared with another
tetrahedron. For fixed boundary spins $j_{ab}=j_{ba}$, the intertwiner space
at node $a$ is
\begin{equation}
  \mathcal H_a
  =
  \operatorname{Inv}_{\SU}
  \left(\bigotimes_{b\ne a}V^{j_{ab}}\right).
  \label{eq:boundary-space}
\end{equation}
We choose an orthonormal recoupling basis $\{|I_{i_a}\rangle\}$ of each
$\mathcal H_a$. A boundary spin-network basis state is then specified by the
ten spins $\bm j\!=\!(j_{ab})$ and the five basis labels $\bm i\!=\!(i_a)$.
General boundary states are linear combinations of these basis states. All
spins are physical nonnegative integer or half-integer angular momenta.

For a single tetrahedron, we write $\bm s=(s_1,s_2,s_3,s_4)$ and
$\bm m=(m_1,m_2,m_3,m_4)$ for the spins and magnetic indices on its four legs. The
tensor-product magnetic basis is
\[
  |\bm s,\bm m\rangle
  =
  \bigotimes_{t=1}^{4}|s_t,m_t\rangle.
\]
Writing $|I_i(\bm s)\rangle$ when the fixed spins are explicit, the magnetic
components of an intertwiner basis vector are
\[
  I_i(\bm s,\bm m)
  =
  \langle\bm s,\bm m|I_i(\bm s)\rangle.
\]
Thus $i$ labels a vector in the invariant subspace, whereas $\bm m$ labels the
magnetic basis of the full tensor product. We use the recoupling scheme that
pairs the first two legs and the last two legs through the intermediate spin
$i$. The corresponding Wigner $4jm$ invariant is
\begin{equation}
  \iota_i(\bm s,\bm m)
  =
  (-1)^{i+m_1+m_2}
  \threej{s_1}{s_2}{i}{m_1}{m_2}{-m_1-m_2}
  \threej{i}{s_3}{s_4}{m_1+m_2}{m_3}{m_4}.
  \label{eq:4jm}
\end{equation}
These invariants are real in the chosen convention and satisfy
~\cite{Speziale2017,DonaFrisoni2022}
\begin{equation}
  \sum_{\bm m}
  \iota_i(\bm s,\bm m)\,
  \iota_{i'}(\bm s,\bm m)
  =
  \frac{\delta_{ii'}}{d_i}.
  \label{eq:4jm-orthogonality}
\end{equation}
Consequently, the normalized magnetic components are $I_i(\bm s,\bm
m)=\sqrt{d_i}\,\iota_i(\bm s,\bm m)$. The allowed intertwiner labels obey
\begin{equation}
  \max\bigl\{|s_1-s_2|,|s_3-s_4|\bigr\}
  \leq i \leq
  \min\bigl\{s_1+s_2,s_3+s_4\bigr\},
  \label{eq:channels}
\end{equation}
together with $s_1+s_2+i\in\mathbb Z$ and $s_3+s_4+i\in\mathbb Z$. These
conditions express admissibility of both coupled triples: they impose the
triangle inequalities and require the sum of the three spins in each triple to
be an integer. The admissible values of $i$ advance in unit steps.

The local leg orders used throughout the paper are listed in
\Cref{tab:pairings}. Magnetic indices and, later, coherent-state normals
follow these same orders.

\begin{table}[htbp]
  \centering
  \begin{tabular}{cl}
    \toprule
    Tetrahedron & Boundary spins in local leg order $\bm j_a$\\
    \midrule
    $1$ & $(j_{12},j_{13},j_{14},j_{15})$\\
    $2$ & $(j_{23},j_{24},j_{25},j_{12})$\\
    $3$ & $(j_{34},j_{35},j_{13},j_{23})$\\
    $4$ & $(j_{45},j_{14},j_{24},j_{34})$\\
    $5$ & $(j_{15},j_{25},j_{35},j_{45})$\\
    \bottomrule
  \end{tabular}
  \caption{Local recoupling convention. At each tetrahedron, the first two
    entries and the last two entries are paired according to \Cref{eq:4jm}.}
  \label{tab:pairings}
\end{table}

The Lorentzian dynamics is introduced through the embedding of these \SU\ data
into representations of \SL. A unitary principal-series representation is
labelled by $\rho\in\mathbb R$ and $k\in\frac12\mathbb Z$, and decomposes
under the canonical \SU\ subgroup as~\cite{Ruhl1970,Speziale2017}
\begin{equation}
  \mathcal H^{(\rho,k)}
  =
  \bigoplus_{\ell=|k|}^{\infty}V^\ell,
  \label{eq:principal-series}
\end{equation}
with $\ell$ increasing in unit steps. The simplicity map embeds $V^j$ into the
lowest-spin component of a selected Lorentzian representation:
\begin{equation}
  Y_{\gamma,\eta}^{(j)}:
  |j,m\rangle
  \longmapsto
  |\rho_j,k_j;j,m\rangle,
  \qquad
  k_j=j,
  \qquad
  \rho_j=\gamma(j+\eta),
  \qquad
  \eta\in\{0,1\},
  \qquad
  \gamma\in\mathbb R^+.
  \label{eq:ymap}
\end{equation}
The usual prescription is $\eta=0$, corresponding to $(\rho_j,k_j)=(\gamma
j,j)$~\cite{Speziale2017}. The shifted choice $\eta=1$, used in \nextfoam, is
motivated by the weak implementation of linear simplicity at finite spin
~\cite{Alexandrov2010,Gozzini2021}.

Let $\vec L$ and $\vec K$ denote the rotation and boost generators. We
normalize the mixed \SL\ Casimir as $C_2=\vec L\cdot\vec K$, with eigenvalue
$k_j\rho_j$, while the \SU\ Casimir has eigenvalue $j(j+1)$ on $V^j$. Writing
$Y=Y_{\gamma,\eta}^{(j)}$, \SU\ covariance implies
\[
  Y^\dagger K_rY=\beta_j L_r^{(j)},
  \qquad r=1,2,3,
\]
where $L_r^{(j)}$ acts on $V^j$. Contracting with the rotation generators
determines $\beta_j$ as the ratio of these Casimir eigenvalues:
\begin{equation}
  \beta_j
  =
  \frac{k_j\rho_j}{j(j+1)}
  =
  \gamma\frac{j+\eta}{j+1},
  \qquad j>0.
  \label{eq:simplicity-coefficient}
\end{equation}
The shifted prescription $\eta=1$ therefore imposes linear simplicity weakly
at finite spin:
\[
  \langle j,m|
  Y^\dagger(K_r-\gamma L_r)Y
  |j,m'\rangle=0
  \qquad\text{for all }m,m',r.
\]
Here ``weakly'' means equality of matrix elements between embedded spin-$j$
states. It does not assert an operator identity on the full Lorentzian
representation, since boosts also connect the selected subspace to higher
spins. For $\eta=0$, the proportionality coefficient is instead
$\beta_j=\gamma j/(j+1)$ and approaches $\gamma$ as $j\to\infty$.

The library supports both prescriptions. Unless stated otherwise, we use
$\eta=0$ and suppress the dependence on $\gamma$ and $\eta$ in the vertex
notation. Although both choices satisfy $\rho_j/j\to\gamma$ as $j\to\infty$,
this relation alone does not establish identical large-spin coherent
amplitudes. Their comparison is discussed in \Cref{sec:physics}.

\subsection{The group-integral vertex}

Associate a group element $g_a\in\SL$ with each boundary tetrahedron. The
matrix elements of a Lorentz transformation projected onto the boundary spin
sector are
\[
  \langle j_{ab},m_{ab}|
  (Y_{\gamma,\eta}^{(j_{ab})})^\dagger
  D^{(\rho_{ab},j_{ab})}(g_a^{-1}g_b)
  Y_{\gamma,\eta}^{(j_{ab})}
  |j_{ab},m_{ba}\rangle
  =
  D^{(\rho_{ab},j_{ab})}_{j_{ab}m_{ab},\,j_{ab}m_{ba}}
  (g_a^{-1}g_b).
\]
Here $m_{ab}$ and $m_{ba}$ label the two ends of the same link. The
magnetic-index amplitude is ~\cite{EPRL2008,Speziale2017,DonaFrisoni2022}
\begin{equation}
  \mathcal A_v(\bm j,\bm m)
  =
  \int_{\SL^{\,4}}
  \prod_{a=2}^{5}\dd g_a
  \prod_{a<b}
  D^{(\rho_{ab},j_{ab})}_{j_{ab}m_{ab},\,j_{ab}m_{ba}}
  (g_a^{-1}g_b),
  \qquad
  g_1=1.
  \label{eq:vertex-group}
\end{equation}
The integrand is invariant under a common left multiplication
$g_a\mapsto h g_a$. One group integration would therefore contribute the infinite volume of
\SL; gauge fixing $g_1=1$ removes this
redundancy~\cite{EnglePereira2009Finiteness}.

Contraction with the magnetic components of the five boundary basis
intertwiners gives
\begin{equation}
  A_v(\bm j,\bm i)
  =
  \sum_{\bm m}
  \mathcal A_v(\bm j,\bm m)
  \prod_{a=1}^{5}\mathcal I^{(a)}_{i_a}(\bm m_a).
  \label{eq:vertex-intertwiner}
\end{equation}
In this expression, $\bm m$ collects all twenty boundary magnetic indices,
while $\bm m_a$ contains the four at node $a$. The array
$\mathcal I^{(a)}_{i_a}(\bm m_a)$ is obtained from the all-outgoing components
$I_{i_a}(\bm j_a,\bm m_a)$ by applying the fixed linear \SU-invariant duality
maps required by the link orientations, with the spin arguments suppressed.
These maps use the invariant bilinear pairing, represented by the $\epsilon$
tensor~\cite{DonaFrisoni2022}; their signs follow the graphical convention of
\Cref{fig:vertex-booster}. They act linearly on boundary states, without
complex-conjugating their expansion coefficients.

\subsection{The booster decomposition}

The booster decomposition separates the compact recoupling structure of
\Cref{eq:vertex-group} from its noncompact integrations ~\cite{Speziale2017}.
The first step is to resolve each product $g_a^{-1}g_b$ by inserting a
complete canonical basis of the Lorentzian representation:
\begin{equation}
  D^{(\rho_j,j)}_{jm,\,jn}(g_a^{-1}g_b)
  =
  \sum_{\ell=j}^{\infty}\sum_{p=-\ell}^{\ell}
  D^{(\rho_j,j)}_{jm,\,\ell p}(g_a^{-1})
  D^{(\rho_j,j)}_{\ell p,\,jn}(g_b).
  \label{eq:virtual-resolution}
\end{equation}
This introduces the virtual-spin $\ell$, which labels an \SU\ component inside
the fixed representation $(\rho_j,j)$. The simplicity maps act at the boundary
ends of the link; there is no additional projection onto the lowest-spin
component between the two group matrices. Consequently, the sum over $\ell$ is
unbounded.

The matrices associated with the gauge-fixed node provide an immediate
simplification:
\begin{equation}
  D^{(\rho_j,j)}_{jm,\,\ell p}(1)
  =
  \delta_{j\ell}\delta_{mp}.
  \label{eq:gauge-fixed-link}
\end{equation}
Thus $\ell_{1b}=j_{1b}$ for $b=2,\ldots,5$. Only the six links between the
remaining nodes carry independent virtual-spin sums.

After applying \Cref{eq:virtual-resolution}, each group variable appears in
four representation matrices, one for each triangle of its tetrahedron. These
four-stranded group integrals can be treated separately. Using the Cartan
decomposition,
\begin{equation}
  g=u\,e^{r\sigma_3/2}v^{-1},
  \qquad
  u,v\in\SU,
  \qquad
  r\geq0,
  \label{eq:cartan}
\end{equation}
the Lorentz transformation is expressed as two rotations and a boost of
rapidity $r$ along the $z$ axis. Here $\sigma_3$ is the third Pauli matrix.
With the Haar normalization used in \cite{Speziale2017},
\begin{equation}
  \int f(g)\dd g=\int f(ue^{r\sigma_3/2}v^{-1})\dd\mu(r)\,\dd u\,\dd v,
  \qquad
  \dd\mu(r)=\frac{\sinh^2r}{4\pi}\,\dd r,
  \label{eq:cartan-measure}
\end{equation}
for all integrable $f$. The compact redundancy of the Cartan parametrization
is included in this normalization.

The representation matrices accordingly decompose as
\begin{equation}
  D^{(\rho,k)}_{jm,\,\ell n}(g)
  =
  \sum_p
  D^{(j)}_{mp}(u)\,
  d^{(\rho,k)}_{j\ell p}(r)\,
  D^{(\ell)}_{pn}(v^{-1}),
  \label{eq:cartan-matrix}
\end{equation}
where
\begin{equation}
  D^{(\rho,k)}_{jm,\,\ell n}(e^{r\sigma_3/2})
  =
  \delta_{mn}\,d^{(\rho,k)}_{j\ell m}(r).
  \label{eq:boost-matrix}
\end{equation}
The small-$d$ functions are the reduced matrix elements of the boost, whose
construction is described by R{\"u}hl ~\cite{Ruhl1970}. We use the
representation labels and phase convention of Speziale~\cite{Speziale2017}, in
which the resulting booster functions are real.

The simplicity map intertwines the action of the compact subgroup:
\begin{equation}
  D^{(\rho_j,j)}(u)\,Y_{\gamma,\eta}^{(j)}
  =
  Y_{\gamma,\eta}^{(j)}\,D^{(j)}(u),
  \qquad u\in\SU.
  \label{eq:ymap-su2}
\end{equation}
It can therefore be moved through the compact rotations and placed next to the
boost matrix elements. The two compact integrations are then evaluated using
the orthogonal projector onto the invariant
subspace~\cite{Speziale2017,DonaFrisoni2022},
\[
  P_{\bm s}
  =\int_{\SU}\dd u\,\bigotimes_{t=1}^{4}D^{(s_t)}(u)
  =\sum_i |I_i(\bm s)\rangle\langle I_i(\bm s)|.
\]
In magnetic components, this reads
\begin{equation}
  \begin{aligned}
    \int_{\SU}\dd u\,
    \prod_{t=1}^{4}D^{(s_t)}_{m_t n_t}(u)
    & =
    \sum_i I_i(\bm s,\bm m)\,
    \overline{I_i(\bm s,\bm n)}\\
    & =
    \sum_i d_i\,
    \iota_i(\bm s,\bm m)\,
    \iota_i(\bm s,\bm n).
  \end{aligned}
  \label{eq:su2-projector}
\end{equation}
The second equality uses the real $4jm$ convention of \Cref{eq:4jm}. For mixed
strand orientations, the corresponding linear duality maps are applied before
using the identity.

Applying \Cref{eq:su2-projector} to both rotations in \Cref{eq:cartan-matrix}
leaves one invariant tensor on the boundary-spin side and one on the
virtual-spin side. Their magnetic indices are connected through the four boost
matrices. The resulting scalar is the four-valent booster
~\cite{Speziale2017}:
\begin{equation}
  B_4^\gamma(\bm j,\bm\ell;i,k)
  =
  \sum_{\bm m}
  \iota_i(\bm j,\bm m)\,
  \iota_k(\bm\ell,\bm m)
  \int_0^\infty \dd\mu(r)\,
  \prod_{t=1}^{4}
  d^{(\rho_t,j_t)}_{j_t\ell_t m_t}(r),
  \qquad
  \rho_t=\gamma(j_t+\eta).
  \label{eq:booster-rapidity}
\end{equation}
Here $\bm j$, $\bm\ell$, and $\bm m$ each contain four local labels. The
magnetic sum runs over $m_t=-j_t,\ldots,j_t$; the invariant tensors enforce
$\sum_t m_t=0$. The dependence on $\eta$ is understood in $B_4^\gamma$. Its
virtual-intertwiner $k$ is an \SU\ intertwiner label, not the principal-series
label appearing in \Cref{eq:principal-series}.

For four equally oriented strands, the complete local reduction can be written
as
\begin{equation}
  \int_{\SL}\dd g\,
  \prod_{t=1}^{4}
  D^{(\rho_t,j_t)}_{j_t m_t,\,\ell_t n_t}(g)
  =
  \sum_{i,k}d_i d_k\,
  \iota_i(\bm j,\bm m)\,
  B_4^\gamma(\bm j,\bm\ell;i,k)\,
  \iota_k(\bm\ell,\bm n).
  \label{eq:halfedge-decomposition}
\end{equation}
This identity displays the origin of both the booster and the intertwiner
dimension factors. Contracting the boundary side with the normalized magnetic
components $I_{i_a}(\bm j_a,\bm m_a)= \sqrt{d_{i_a}}\,\iota_{i_a}(\bm j_a,\bm
m_a)$ selects $i=i_a$ by \Cref{eq:4jm-orthogonality}. The resulting virtual
invariant tensor $\iota_{k_a}(\bm\ell_a,\bm n_a)$ is multiplied by
$\sqrt{d_{i_a}}\,d_{k_a}B_4^\gamma$. The appropriate dualizations give the
corresponding identity for the strand orientations of the vertex.

\begin{figure}[htbp]
  \centering
  \resizebox{0.6\linewidth}{!}{\begin{tikzpicture}[
    line cap=round, line join=round, line width=2pt,
    every node/.style={font=\LARGE},
    mid arrow/.style={
        postaction={decorate},
        decoration={markings, mark=at position 0.5 with {
            \pgftransformxshift{2pt}
            \arrow{Stealth[length=7pt, width=8pt]}
        }}
    }
]
\colorlet{channel}{red!80!black}

\foreach \n/\angle in {1/36, 2/108, 3/180, 4/-108, 5/-36} {
    \begin{scope}[rotate=\angle]
        \coordinate (c\n-a) at (-0.47055,4.65813);
        \coordinate (c\n-b) at ( 0.47055,4.65813);
    \end{scope}
}

\draw[mid arrow]          (c1-b) -- (c1-a) node[midway, above left=-3pt]  {$i_1$};
\draw[mid arrow, channel] (c2-a) -- (c2-b) node[midway, left=-3pt]        {$k_2$};
\draw[mid arrow, channel] (c3-a) -- (c3-b) node[midway, below=-2pt]       {$k_3$};
\draw[mid arrow, channel] (c4-a) -- (c4-b) node[midway, right=-2pt]       {$k_4$};
\draw[mid arrow, channel] (c5-a) -- (c5-b) node[midway, above right=-3pt] {$k_5$};

\draw[mid arrow] (c1-a) -- (c2-b) node[midway, above left]       {$j_{12}$};
\draw[mid arrow] (c3-b) -- (c2-a) node[midway, below left]       {$\ell_{23}$};
\draw[mid arrow] (c3-a) -- (c4-b) node[midway, below right]      {$\ell_{34}$};
\draw[mid arrow] (c5-b) -- (c4-a) node[midway, above right]      {$\ell_{45}$};
\draw[mid arrow] (c5-a) -- (c1-b) node[midway, above]            {$j_{15}$};
\draw[mid arrow] (c1-b) -- (c4-a) node[midway, above right=-2pt] {$j_{14}$};
\draw[mid arrow] (c4-b) -- (c2-a) node[midway, above]            {$\ell_{24}$};
\draw[mid arrow] (c2-b) -- (c5-a) node[midway, above left]       {$\ell_{25}$};
\draw[mid arrow] (c5-b) -- (c3-a) node[midway, right]            {$\ell_{35}$};
\draw[mid arrow] (c3-b) -- (c1-a) node[midway, left]             {$j_{13}$};

\foreach \n/\angle in {2/108, 3/180, 4/-108, 5/-36} {
    \begin{scope}[rotate=\angle]
        \draw[channel] (-0.47055,5.34187) -- (0.47055,5.34187);
        \foreach \sign in {-1,1} {
            \begin{scope}[xscale=\sign]
                \draw (0.47055,6.03824) -- (0.47055,5.34187)
                   -- (1.41164,5.83050) -- (1.41164,6.21667);
                \draw (1.41164,7.17650) -- (1.41164,7.56267)
                   -- (0.47055,8.05129) -- (0.47055,7.35493);
            \end{scope}
        }
        \draw (0,6.69658) ellipse [x radius=2.00036cm, y radius=0.67736cm];
        \draw[blue!75] (-2.35274,7.45084) -- (2.35274,7.45084);
        \coordinate (p\n-a) at (-1.41164,7.56267);
        \coordinate (p\n-b) at (-0.47055,8.05129);
        \coordinate (p\n-c) at ( 0.47055,8.05129);
        \coordinate (p\n-d) at ( 1.41164,7.56267);
    \end{scope}
}

\draw (p2-b) -- (p2-c) node[midway, left=4pt]  {$i_2$};
\draw (p3-b) -- (p3-c) node[midway, below]      {$i_3$};
\draw (p4-b) -- (p4-c) node[midway, right=4pt] {$i_4$};
\draw[channel] (p5-b) -- (p5-c) node[midway, above right] {$i_5$};

\path (p2-a) node[left]             {$j_{23}$}
      (p2-b) node[below left=-3pt]  {$j_{24}$}
      (p2-c) node[above left=-2pt]  {$j_{25}$}
      (p2-d) node[left]             {$j_{12}$};
\path (p3-a) node[below right=-3pt] {$j_{34}$}
      (p3-b) node[below right=-2pt] {$j_{35}$}
      (p3-c) node[below left=-2pt]  {$j_{13}$}
      (p3-d) node[below left=-3pt]  {$j_{23}$};
\path (p4-a) node[right]            {$j_{45}$}
      (p4-b) node[above right=-2pt] {$j_{14}$}
      (p4-c) node[below right=-3pt] {$j_{24}$}
      (p4-d) node[right]            {$j_{34}$};
\path (p5-a) node[above]            {$j_{15}$}
      (p5-b) node[above]            {$j_{25}$}
      (p5-c) node[right=2pt]        {$j_{35}$}
      (p5-d) node[above right=-3pt] {$j_{45}$};
\end{tikzpicture}}
  \caption{Graphical booster decomposition of the Lorentzian EPRL vertex,
    adapted from Eq.~(25) of~\cite{DonaFrisoni2022} with tetrahedra labelled
    by $a=1,\ldots,5$. Each oval represents the rapidity integration; together
    with the couplings on its two sides, it forms a booster $B_4^\gamma(\bm
    j_a,\bm\ell_a;i_a,k_a)$. The blue transverse lines indicate the simplicity
    maps. The virtual-intertwiners $k_2,\ldots,k_5$ are summed with weights
    $d_{k_a}$, while the six virtual-spins are summed over
    $\ell_{ab}\geq j_{ab}$. The central closed \SU\ graph evaluates to a $15j$ invariant.
    Gauge fixing at tetrahedron $1$ leaves $\ell_{1b}=j_{1b}$ and $k_1=i_1$.}
  \label{fig:vertex-booster}
\end{figure}
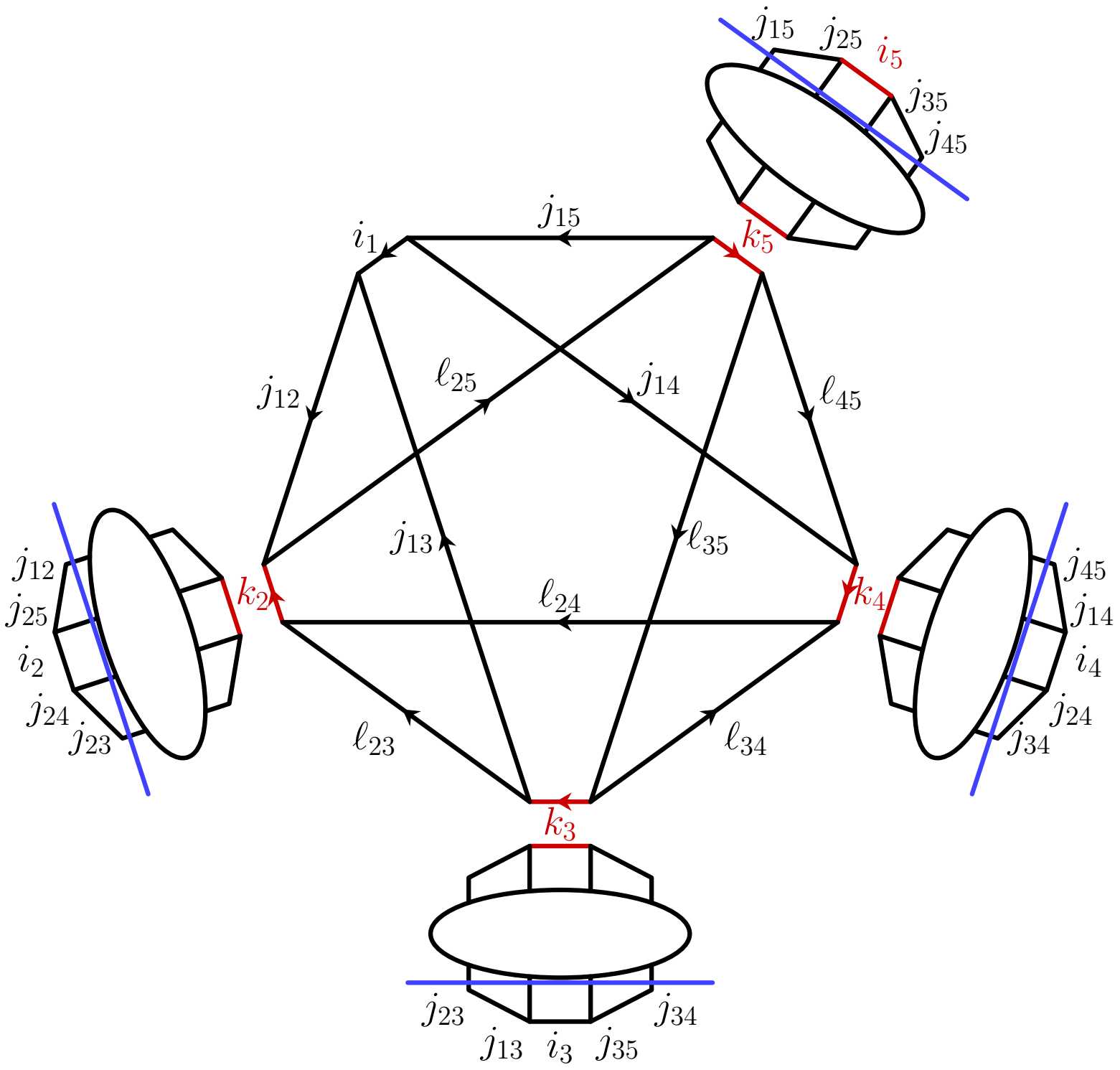

Applying this reduction at each of the four integrated nodes gives the
graphical expression in \Cref{fig:vertex-booster}. Starting from a boundary
basis vector $|I_{i_a}\rangle$, each group integral has been replaced by a
booster connecting the boundary spins to the virtual-spins, followed by an
internal invariant tensor labelled by $k_a$. The remaining internal
intertwiners are connected according to the original four-simplex graph. At
the gauge-fixed node there is no group integral and therefore no booster: the
original basis vector $|I_{i_1}\rangle$ contributes directly to the central
\SU\ graph.

\subsection{The vertex in booster form}

The central graph in \Cref{fig:vertex-booster} contains ten
\SU\ representation labels and five intertwiner labels. For the pairings of
\Cref{tab:pairings}, its evaluation is a $15j$ symbol of the first kind
~\cite{Gozzini2021,DonaFrisoni2022}. We write
\begin{equation}
  \{15j\}(\bm j_1,\bm\ell;i_1,\bm k)
  =
  \left\{
  \begin{array}{ccccc}
    i_1       & j_{14}    & k_4       & \ell_{24} & k_2\\
    j_{15}    & \ell_{45} & \ell_{34} & \ell_{23} & j_{12}\\
    \ell_{25} & k_5       & \ell_{35} & k_3       & j_{13}
  \end{array}
  \right\},
  \label{eq:15j-labels}
\end{equation}
where
\begin{equation}
  \begin{split}
    \bm j_1&=(j_{12},j_{13},j_{14},j_{15}),\\
    \bm\ell\;&=(\ell_{23},\ell_{24},\ell_{25},
              \ell_{34},\ell_{35},\ell_{45}),\\
    \bm k\;&=(k_2,k_3,k_4,k_5).
  \end{split}
  \label{eq:virtual-labels}
\end{equation}
In particular, the four spins incident on the gauge-fixed node remain explicit
arguments of this invariant.

Collecting the four local reductions and the intertwiner at node $1$ gives the
vertex amplitude ~\cite{Speziale2017,Gozzini2021}
\begin{equation}
  A_v(\bm j,\bm i)
  =
  \left(\prod_{a=1}^{5}\sqrt{d_{i_a}}\right)
  \sum_{\substack{\ell_{ab}\geq j_{ab}\\ab\in\calE}}
  \sum_{\bm k}
  \{15j\}(\bm j_1,\bm\ell;i_1,\bm k)
  \prod_{a=2}^{5}
  d_{k_a}\,
  B_4^\gamma(\bm j_a,\bm\ell_a;i_a,k_a),
  \label{eq:vertex}
\end{equation}
with $\calE=\{23,24,25,34,35,45\}$. The local lists $\bm\ell_a$ follow
\Cref{tab:pairings}, replacing $j_{ab}$ by $\ell_{ab}$ while retaining
$\ell_{1b}=j_{1b}$. Each virtual-spin advances in unit steps, and each $k_a$
runs over the admissible virtual-intertwiners for $\bm\ell_a$.

The factors $\sqrt{d_{i_a}}$ arise from the normalized boundary intertwiners,
including the one at the gauge-fixed node. The factors $d_{k_a}$ come from the
compact Haar projectors. This also explains the edge-weight convention in
\Cref{eq:partition-function}: on a closed two-complex, the two factors
$\sqrt{d_{i_e}}$ supplied by the vertices at the ends of an edge reproduce the
explicit weight $d_{i_e}$ of the unnormalized convention.

Equation~\eqref{eq:vertex} separates the two kinds of representation-theoretic
data. The $15j$ symbol contains the compact \SU\ recoupling structure, while
the four boosters contain the noncompact integrations and the dependence on
$\gamma$ and the simplicity prescription. No approximation has been introduced
by this decomposition.

However, numerical evaluation requires truncating the six unbounded
virtual-spin sums. We truncate each sum at the same nonnegative integer $\Dl$,
summing over
\begin{equation}
  \mathcal L_{\Dl}
  =
  \prod_{ab\in\calE}
  \{j_{ab},j_{ab}+1,\ldots,j_{ab}+\Dl\},
  \label{eq:virtual-spin-truncation}
\end{equation}
and denote the restricted sum by $A_v(\bm j,\bm i;\Dl)$. This truncation
bounds each virtual-spin increment separately and gives $(\Dl+1)^6$ candidate
configurations before admissibility restrictions. A truncation of the face
spins $j_f$ in the partition function would bound a different sum.

The original vertex is recovered as $\Dl\to\infty$. Convergence with
increasing $\Dl$ must be assessed separately from the accuracy of the booster
and recoupling calculations ~\cite{Dona2019,DonaFrisoni2022}. For fixed
boundary spins, the components $A_v(\bm j,\bm i;\Dl)$ form a rank-five tensor
over the five intertwiner labels.

The sums in \Cref{eq:vertex} are not evaluated by independently recomputing
the booster functions and the $15j$ symbol for each summand. Instead, the
required booster values and the recoupling data entering the $15j$ are
generated in batches and organized into multidimensional arrays, which we
refer to as tensors. The remaining sums are then performed as tensor
contractions. Depending on the computational target and available memory,
these arrays may be constructed in full or in bounded blocks. This
organization separates the generation of the numerical building blocks from
their assembly into the amplitude. The following sections describe these
building blocks before presenting the contraction algorithms in
\Cref{sec:contractions}.

\section{Coherent boundary states and coherent amplitudes}
\label{sec:coherent-states}

\subsection{Coherent intertwiners}

To specify semiclassical boundary geometries, we use Livine--Speziale coherent
intertwiners~\cite{Livine2007}. A normalized spin coherent state is obtained
by rotating a highest-weight state:
\begin{equation}
  |j,\hat{n}\rangle
  =
  D^{(j)}\bigl(u(\hat{n})\bigr)|j,j\rangle,
  \qquad
  \hat{n}\in S^2,
  \label{eq:spin-coherent}
\end{equation}
where $u(\hat{n})\in\SU$ represents a rotation taking the positive $z$ axis to
$\hat{n}$. Choosing a representative $u(\hat{n})$ also fixes the phase of the
state. This choice must be held fixed when comparing complex
amplitudes~\cite{Dona2019}.

For four spins $\bm s=(s_1,s_2,s_3,s_4)$ and four unit vectors
$\bm n=(\hat{n}_1,\hat{n}_2,\hat{n}_3,\hat{n}_4)$, group averaging gives the
invariant state
\begin{equation}
  |\Psi(\bm s,\bm n)\rangle
  =
  \int_{\SU}\dd h\,
  \bigotimes_{t=1}^{4}
  D^{(s_t)}(h)|s_t,\hat{n}_t\rangle,
  \label{eq:ls-intertwiner}
\end{equation}
where the Haar measure is normalized. For positive spins, when the vectors
span three dimensions and satisfy the closure condition
\begin{equation}
  \sum_{t=1}^{4}s_t\hat{n}_t=\vec{0},
  \label{eq:closure}
\end{equation}
they describe the face normals and relative areas of a nondegenerate
tetrahedral geometry~\cite{BianchiDonaSpeziale2011}. The group average makes
the intertwiner invariant under a simultaneous rotation of its four
constituent coherent states~\cite{Livine2007}.

Expanding in the orthonormal recoupling basis gives
\begin{equation}
  |\Psi(\bm s,\bm n)\rangle
  =
  \sum_i C(i;\bm s,\bm n)\,|I_i(\bm s)\rangle.
  \label{eq:ls-expansion}
\end{equation}
Since $|I_i(\bm s)\rangle$ is invariant, the group integral drops out of its
overlap with \Cref{eq:ls-intertwiner}. Using its magnetic components, the
coefficients are
\begin{equation}
  \begin{split}
    C(i;\bm s,\bm n)
    &=
    \langle I_i(\bm s)|\Psi(\bm s,\bm n)\rangle\\
    &=
    \sum_{\bm m}\overline{I_i(\bm s,\bm m)}
    \prod_{t=1}^{4}
    D^{(s_t)}_{m_t s_t}\bigl(u(\hat{n}_t)\bigr)\\
    &=
    \sqrt{d_i}
    \sum_{\bm m}
    \iota_i(\bm s,\bm m)
    \prod_{t=1}^{4}
    D^{(s_t)}_{m_t s_t}\bigl(u(\hat{n}_t)\bigr).
  \end{split}
  \label{eq:coherent-coefficients}
\end{equation}
The last equality uses $I_i(\bm s,\bm m)=\sqrt{d_i}\,\iota_i(\bm s,\bm m)$ and
the reality of these components. Thus $C(i;\bm s,\bm n)$ is a coefficient in
the intertwiner basis, whereas $I_i(\bm s,\bm m)$ is a component in the
magnetic basis. This fixes the normalization of $C$ independently of the
numerical method used to evaluate it.

Although the individual spin coherent states are normalized, the
group-averaged intertwiner generally is not:
\begin{equation}
  \|\Psi(\bm s,\bm n)\|^2
  =
  \sum_i |C(i;\bm s,\bm n)|^2.
  \label{eq:coherent-norm}
\end{equation}
We retain these unnormalized coherent intertwiners. Unit-normalized
intertwiners would instead require dividing each coefficient vector by the
square root of \Cref{eq:coherent-norm}, thereby changing the normalization and
spin dependence of the resulting amplitude.

\subsection{The coherent vertex amplitude}

At tetrahedron $a$, let $\hat{n}_{ab}$ be the outward unit normal to its face
shared with tetrahedron $b$, expressed in the local frame of $a$. The two
normals $\hat{n}_{ab}$ and $\hat{n}_{ba}$ belong to different frames and are
specified separately. We arrange the four normals at each node in the same
order as the spins in \Cref{tab:pairings}, and define
\[
  C_a(i_a)=C(i_a;\bm j_a,\bm n_a).
\]
The local states use the all-outgoing convention of \Cref{eq:4jm}; they enter
the oriented vertex through the same linear duality maps as in
\Cref{eq:vertex-intertwiner}. Any additional boundary-state phases are
included in the coefficients $C_a$~\cite{Dona2019}.

The vertex evaluated on this boundary state is
\begin{equation}
  A_{\mathrm{coh}}(\bm j,\bm n;\Dl)
  =
  \sum_{i_1,\ldots,i_5}
  A_v(\bm j,\bm i;\Dl)
  \prod_{a=1}^{5}C_a(i_a).
  \label{eq:coherent}
\end{equation}
Here $\bm n$ denotes all twenty boundary normals. The vertex is linear in each
boundary ket, so this contraction uses $C_a(i_a)$ rather than
$\overline{C_a(i_a)}$. The conjugation in \Cref{eq:coherent-coefficients}
belongs to the basis bra used to extract $C_a$. The spins remain fixed:
coherence here concerns the intertwiner degrees of freedom, not a
superposition over boundary spins.

Equation~\eqref{eq:coherent} defines the amplitude without requiring the full
vertex tensor to be constructed first. The direct contraction strategies used
for this scalar are presented in \Cref{sec:contractions}; the numerical
evaluation of the coefficients is described in
\Cref{sec:coherent-coefficients}.

For the large-spin study, we keep the normals fixed and scale the spins along
admissible sequences,
\begin{equation}
  j_{ab}(\lambda)=\lambda j_{ab}^{(0)},
  \qquad
  \rho_{ab}^{(\eta)}(\lambda)
  =
  \gamma\lambda j_{ab}^{(0)}+\gamma\eta.
  \label{eq:coherent-scaling}
\end{equation}
Both Euclidean and Lorentzian four-simplex boundary geometries can be
investigated in this way within the Lorentzian EPRL
model~\cite{Barrett2010,Dona2019}. The two simplicity prescriptions satisfy
$\rho_{ab}^{(\eta)}/j_{ab}\to\gamma$, but their representation labels differ
by the finite shift $\gamma$. In \Cref{sec:physics}, we explain how the finite
shift changes the saddle coefficients and subleading corrections. We then
compare numerical amplitudes for $\rho=\gamma(j+1)$ with the corresponding
asymptotic expansion and assess their dependence on the virtual-spin
truncation $\Dl$.

\section{Booster functions from real recurrences and shared quadrature}
\label{sec:boosters}

Consider the booster at tetrahedron~2 in \Cref{eq:vertex}. In the local leg
order of \Cref{tab:pairings}, its entries are
\[
  B_4^\gamma\bigl((j_{23},j_{24},j_{25},j_{12}),
                  (\ell_{23},\ell_{24},\ell_{25},j_{12});i,k\bigr).
\]
The boundary spins are fixed, and gauge fixing imposes $\ell_{12}=j_{12}$.
Each choice of $\ell_{23},\ell_{24},\ell_{25}$ gives a matrix indexed by the
boundary and virtual-intertwiners $i$ and $k$. We call the increase
$\ell_t-j_t$ on local leg $t$ its \emph{lift}. The matrices required at one
tetrahedron for the different choices of lifts form a \emph{booster block}.

Speziale's spectral representation~\cite{Speziale2017} allows us to reuse the
same coupling coefficients across these matrices. It expresses each entry as a
sum over a discrete label $\nu$ and an integral over $\rho$. We call each term
of the sum a \emph{spectral sector}. At each $(\rho,\nu)$ we compute two
tables of Lorentzian coupling coefficients, one for each pair of legs in
\Cref{eq:4jm}. We derive their initial values in closed form and use the
recurrence relations of Anderson, R{\k{a}}czka, Rashid and
Winternitz~\cite{Anderson1970} to fill the tables. We then show how to use the
same integration points throughout the block at fixed $\nu$.

\subsection{Phase convention and choice of integration variable}

We write $(\rho,\nu)$ for a principal-series label, reserving $k$ for the
virtual-intertwiner. Speziale's convention \cite[Eqs.~(21)--(23) and
(A.12)]{Speziale2017} multiplies R{\"u}hl's boost matrices~\cite{Ruhl1970} by
$e^{\ii\pi(\ell-j)/2}e^{\ii\Phi_j^\rho-\ii\Phi_\ell^\rho}$, with
\begin{equation}
  e^{\ii\Phi_s^\rho}
  =
  \frac{\Gamma(1+s+\ii\rho)}
       {|\Gamma(1+s+\ii\rho)|}.
  \label{eq:speziale-phase}
\end{equation}
This quotient fixes the sign of the phase. It gives
\begin{equation}
  \overline{d^{(\rho,\nu)}_{j\ell p}(r)}
  =
  (-1)^{j-\ell}d^{(\rho,\nu)}_{j\ell,-p}(r),
  \label{eq:boost-conjugation}
\end{equation}
and real booster functions.

For the rapidity integral in \Cref{eq:booster-rapidity}, \texttt{sl2cfoam} and
\nextfoam\ use Collet's expansion \cite{DonaSarno2018,Gozzini2021,Collet}.
With the coefficients in \Cref{app:collet}, the simple matrix elements take
the form
\begin{equation}
  \begin{split}
    d^{(\rho,j)}_{j\ell p}(r)
    ={}&
    \frac{e^{\ii\pi\frac{\ell-j}{2}}
    e^{\ii\Phi_j^\rho-\ii\Phi_\ell^\rho}}
        {(e^r-e^{-r})^{j+\ell+1}}
    \biggl[
    \sum_{m=0}^{\ell+p}Y_m^{(-)}
    e^{(\ell+p-2m-\ii\rho)r}
    \\
    &\hspace{2.5cm}
    +
    \sum_{n=0}^{\ell-p}Y_n^{(+)}
    e^{(\ell-p-2n+\ii\rho)r}
    \biggr].
  \end{split}
  \label{eq:collet-exponentials}
\end{equation}
The $Y$ coefficients are independent of $r$, but the numerator vanishes to
order at least $j+\ell+1$ at the origin. Resolving cancellations between the
exponential terms requires high precision in these
implementations~\cite{DonaSarno2018,Gozzini2021}. At $\rho=0$, individual
coefficients can have poles, so one must combine the two branches before
taking the limit.

The substitution $x=e^{-r}$ maps $r\in[0,\infty)$ to $x\in(0,1]$, with
$\dd r=-\dd x/x$. Large-rapidity oscillations accumulate near $x=0$, where
\nextfoam\ adapts the Gauss--Kronrod panels to the spins, $\gamma$ and the
requested accuracy~\cite{Gozzini2021}. We integrate over the intermediate
representation label $\rho$. In the cases examined, the spectral integrand
typically has a localized, approximately bell-shaped envelope with few
oscillations over its dominant support. The choice of quadrature order below
follows from the algebraic structure of the integrand.

\subsection{Spectral representation of the booster}

For $\bm\rho=(\rho_1,\rho_2,\rho)$, $\bm\nu=(\nu_1,\nu_2,\nu)$ and
$\bm J=(J_1,J_2,J)$, the \SL\ Clebsch--Gordan coefficient factorizes into \SU\ one
as
\begin{equation}
  C^{\rho\nu JM}_{\rho_1\nu_1J_1m_1,\rho_2\nu_2J_2m_2}
  =
  X(\bm\rho,\bm\nu;J_1,J_2,J)\,
  C^{JM}_{J_1m_1,J_2m_2}.
  \label{eq:cg-factorization}
\end{equation}
Here $X$ denotes the Lorentz coefficient $\chi$ of Ref.~\cite{Speziale2017}.
Suppressing the representation labels of $X$, we have
\begin{equation}
  \begin{split}
    \sqrt{d_i d_k}\,B_4^\gamma(\bm j,\bm\ell;i,k)
    ={}&
    (-1)^\sigma\sqrt{d_{j_4}d_{\ell_4}}
    \int_{-\infty}^{\infty}\dd\rho
    \sum_{\nu=-\min\{i,k\}}^{\min\{i,k\}}4(\rho^2+\nu^2)
    \\
    &\times
    \overline{X(j_1,j_2,i)X(i,j_3,j_4)}
    X(\ell_1,\ell_2,k)X(k,\ell_3,\ell_4),
  \end{split}
  \label{eq:booster-X}
\end{equation}
with
\[
  \sigma=j_1-j_2+j_3-j_4-\ell_1+\ell_2-\ell_3+\ell_4.
\]
The simplicity map fixes the external $\rho_t$ and leaves the intermediate
$\rho$ free. If $F_\nu(\rho)$ denotes the term under the integral and sum in
\Cref{eq:booster-X}, the symmetry~\cite{Speziale2017}
\begin{equation}
  F_{-\nu}(\rho)=F_\nu(-\rho).
  \label{eq:booster-label-symmetry}
\end{equation}
allows us to restrict the tables to $\nu\geq0$.

The Kerimov--Verdiev formula~\cite{KerimovVerdiev1978}, with the normalization
and phases of Ref.~\cite{Speziale2017}, gives
\begin{equation}
  \begin{split}
    X(\bm\rho,\bm\nu;J_1,J_2,J)
    ={}&
    \frac{e^{\ii\pi(\mathcal V+\mathcal J)/2}}
        {4\sqrt{2\pi}}\,
    x(\bm\rho,\bm\nu)
    \Gamma\!\left(\frac{1-\ii\mathcal P+\mathcal V}{2}\right)
    \Gamma\!\left(\frac{1-\ii\mathcal P-\mathcal V}{2}\right)
    \\
    &\times
    \sqrt{d_{J_1}d_{J_2}d_J}\,
    \kappa(\bm\rho,\bm\nu;J_1,J_2,J),
  \end{split}
  \label{eq:X-kappa}
\end{equation}
where
\begin{equation}
  \mathcal P=\rho_1+\rho_2+\rho,
  \qquad
  \mathcal V=\nu_1+\nu_2+\nu,
  \qquad
  \mathcal J=J_1+J_2+J.
  \label{eq:coupling-totals}
\end{equation}
The unit-modulus factor $x$ is specified in Eq.~(46) of
Ref.~\cite{Speziale2017}. For the explicit expression of $\kappa$, introduce
\begin{equation}
  \begin{aligned}
    z_1&=\frac{1-\mathcal V-\ii(\rho_1-\rho_2-\rho)}{2},
    &
    z_2&=\frac{1+\mathcal V+\ii(\rho_1-\rho_2+\rho)}{2},
    \\
    z_3&=\frac{1-\nu_1+\nu_2+\nu-\ii(\rho_1+\rho_2-\rho)}{2},
    &
    z_4&=\frac{1-\nu_1+\nu_2+\nu-\ii\mathcal P}{2}.
  \end{aligned}
  \label{eq:kappa-gamma-arguments}
\end{equation}
The complete finite sum is then ~\cite[Eq.~(45)]{Speziale2017}
\begin{equation}
  \begin{aligned}
    \kappa(\bm\rho,\bm\nu;J_1,J_2,J)
    ={}&
    \frac{e^{\ii\pi(J_1-J_2+J-\nu_1-\nu_2)}}{\sqrt{d_J}}\,
    e^{-\ii(\Phi_{J_1}^{\rho_1}+\Phi_{J_2}^{\rho_2}-\Phi_J^\rho)}
    \sqrt{\frac{(J_1-\nu_1)!(J_2+\nu_2)!}
               {(J_1+\nu_1)!(J_2-\nu_2)!}}
    \\
    &\times
    \sum_{n=\max\{-J_1,\nu-J_2\}}^{\min\{J_1,\nu+J_2\}}
    \sqrt{\frac{(J_1-n)!(J_2+\nu-n)!}
               {(J_1+n)!(J_2-\nu+n)!}}
    \threej{J_1}{J_2}{J}{n}{\nu-n}{-\nu}
    \\
    &\times
    \sum_{u=\max\{\nu_1,n\}}^{J_1}
    \sum_{v=\max\{-\nu_2,n-\nu\}}^{J_2}
    \frac{(-1)^{u+v-\nu_1+\nu_2}(J_1+u)!(J_2+v)!}
    {(J_1-u)!(u-\nu_1)!(u-n)!
    (J_2-v)!(v+\nu_2)!(\nu-n+v)!}
    \\
    &\times
    \frac{\Gamma(z_1+u)\Gamma(z_2+v)
         \Gamma(z_3-n+u+v)}
    {\Gamma(1-\ii\rho_1+u)\Gamma(1-\ii\rho_2+v)
    \Gamma(1+\ii\rho+u+v)\Gamma(z_4-n)}.
  \end{aligned}
  \label{eq:kappa}
\end{equation}

For fixed $n$, shifting the lower limits of the $u,v$ sums and factoring out
Gamma functions gives a double-terminating, double-balanced Kamp\'e de
F\'eriet function of type
$F^{1:3;3}_{1:2;2}(1,1)$~\cite{SrivastavaKarlsson1985}, whose terms can cancel
strongly. We use \Cref{eq:kappa} only to derive the initial value for each
table.

For each pair of booster legs, we write
\begin{equation}
  \kappa_{12}^{\bm s}(c)
  =
  \kappa(\rho_1,\rho_2,\rho;
         j_1,j_2,\nu;s_1,s_2,c),
  \label{eq:paired-kappa}
\end{equation}
and define $\kappa_{34}^{\bm s}(c)$ analogously. Using the permutation
relations of $X$ and
\begin{equation}
  \left|
  \Gamma\!\left(\frac{1-\ii\mathcal P+\mathcal V}{2}\right)
  \Gamma\!\left(\frac{1-\ii\mathcal P-\mathcal V}{2}\right)
  \right|^2
  =
  \frac{2\pi^2}
       {\cosh(\pi\mathcal P)+\cos(\pi\mathcal V)},
  \label{eq:gamma-spectral-weight}
\end{equation}
one obtains Eq.~(52) of Ref.~\cite{Speziale2017}. Using
\Cref{eq:booster-label-symmetry} gives
\begin{equation}
  \begin{split}
    B_4^\gamma(\bm j,\bm\ell;i,k)
    ={}&
    \mathcal N_4
    \sum_{\nu=0}^{\min\{i,k\}}s_\nu
    \int_{-\infty}^{\infty}\dd\rho\,(\rho^2+\nu^2)\;
    \frac{
    \overline{\kappa_{12}^{\bm j}(i)\kappa_{34}^{\bm j}(i)}
    \kappa_{12}^{\bm\ell}(k)\kappa_{34}^{\bm\ell}(k)}
    {\mathcal D_{12}(\rho,\nu)\mathcal D_{34}(\rho,\nu)},
  \end{split}
  \label{eq:booster-spectral}
\end{equation}
where $\nu$ advances in unit steps from $0$ or $\tfrac12$ according to the
parity of $i$ and $k$. We use
\begin{equation}
  s_\nu=
  \begin{cases}
    \tfrac12,&\nu=0,\\
    1,&\nu>0,
  \end{cases}
  \qquad
  \mathcal D_{12}(\rho,\nu)
  =
  \cosh[\pi(\rho_1+\rho_2+\rho)]
  +
  \cos[\pi(j_1+j_2+\nu)],
  \label{eq:spectral-den}
\end{equation}
with the analogous definition for $\mathcal D_{34}$, and
\begin{equation}
  \mathcal N_4
  =
  \frac{\pi^2}{32}\,d_i d_k
  \prod_{t=1}^{4}\sqrt{d_{j_t}d_{\ell_t}}\,
  \exp\!\left[
  \ii\pi\left(
  \frac12\sum_{t=1}^{4}(j_t-\ell_t)+i-k
  \right)\right].
  \label{eq:booster-prefactor}
\end{equation}
The half weight at $\nu=0$ compensates for extending that sector from the
positive $\rho$ half-line to $\mathbb R$. The normalization then agrees with
\Cref{eq:booster-rapidity}.

\subsection{Closed initial coefficient and real recurrence}
\label{sec:minseed}

Consider the two coefficients for local legs~1 and~2 in
\Cref{eq:booster-spectral}. At fixed $(\rho,\nu)$ the three
\SL\ representations $(\rho_1,j_1)$, $(\rho_2,j_2)$ and $(\rho,\nu)$ are the
same in both coefficients. What changes is the choice of \SU\ components
within these representations. We denote their spins by $J_1,J_2,J$,
respectively. They start at $j_1,j_2,\nu$ and advance in unit steps, subject
to the condition that $J_1$ and $J_2$ can couple to $J$.

Suppressing the fixed representation labels, we can thus read both
coefficients from a single table indexed by $(J_1,J_2,J)$,
\begin{equation}
  \kappa_{12}^{\bm j}(i)=\kappa(j_1,j_2,i),
  \qquad
  \kappa_{12}^{\bm\ell}(k)=\kappa(\ell_1,\ell_2,k).
  \label{eq:kappa-target-cells}
\end{equation}
Changing $\ell_1$, for instance, leaves the boundary coefficient unchanged and
selects another entry for the virtual coefficient. A second table supplies the
coefficients for legs~3 and~4. The three general recurrence
relations~\cite{Anderson1970} each raise one of the three spins by one unit,
expressing a new entry in terms of neighbouring ones. To start the recurrence
we need one initial coefficient, or \emph{seed}, for each table.

\subsubsection{Eliminating the sums at the minimal spin}

We start with $J_1=j_1$ and $J_2=j_2$. The smallest possible coupled spin must
satisfy both the triangle inequality $J\geq |j_1-j_2|$ and the representation
bound $J\geq\nu$. Thus the starting triple is
\begin{equation}
  \bm J_0=(j_1,j_2,J_0),
  \qquad J_0=\max\{|j_1-j_2|,\nu\}.
  \label{eq:recurrence-seed-cell}
\end{equation}
Here $0\leq\nu\leq j_1+j_2$ and $\nu+j_1+j_2\in\mathbb Z$. To evaluate the
seed $\kappa_{\min}(J_0)=\kappa(j_1,j_2,J_0)$, we write
\begin{equation}
  \begin{aligned}
    h&=j_1+j_2, & N&=h-J_0,\\
    n_-&=\max\{-j_1,\nu-j_2\}, &
    n_+&=\min\{j_1,\nu+j_2\}.
  \end{aligned}
  \label{eq:min-seed-parameters}
\end{equation}
The last two quantities are the endpoints of the magnetic sum in
\Cref{eq:kappa}. Throughout this derivation we set $(\nu_1,\nu_2)=(j_1,j_2)$
in \Cref{eq:kappa-gamma-arguments}.

Setting $J_1=j_1$ and $J_2=j_2$ in \Cref{eq:kappa} collapses the $u$ sum to
$u=j_1$. After shifting its lower bound, the $v$ sum becomes a terminating
balanced ${}_3F_2(1)$ and is evaluated by the Pfaff--Saalsch\"utz
identity~\cite{AndrewsAskeyRoy1999}. At $J=J_0$, the triangle is saturated if
$J_0=|j_1-j_2|$, and the magnetic label is extremal if $J_0=\nu$. Either
condition reduces the factorial expansion of the Wigner $3j$ symbol to one
term.

Only the magnetic sum over $n=n_-,n_-+1,\ldots,n_+$ remains. We number its
terms starting from zero, so that $t=n-n_-$ counts the unit steps from the
lower endpoint. Even when $n$ is a half-integer, $t$ is an integer running
from $0$ to $n_+-n_-=h-J_0=N$.

Substituting $n=n_-+t$ and factoring out all terms independent of $t$, we
obtain the summand
\[
  (-1)^t\binom Nt\frac{(a_0)_t}{(b_0)_t},
  \qquad a_0=z_2-\nu+n_-,
  \qquad b_0=\overline{z_1}+n_-.
\]
Here $(a)_t=a(a+1)\cdots(a+t-1)$ and $(a)_0=1$. The Chu--Vandermonde
identity~\cite{AndrewsAskeyRoy1999} then gives
\begin{equation}
  \sum_{t=0}^{N}(-1)^t\binom Nt\frac{(a_0)_t}{(b_0)_t}
  =
  {}_2F_1\!\left(\begin{matrix}-N,a_0\\ b_0\end{matrix};1\right)
  =
  \frac{(b_0-a_0)_N}{(b_0)_N},
  \qquad b_0-a_0=-h-\ii\rho.
  \label{eq:min-vandermonde}
\end{equation}

Combining the resulting factors with the Gamma reflection formula and the
phase convention in \Cref{eq:speziale-phase} gives
\begin{equation}
  \begin{split}
    \kappa_{\min}(J_0)
    ={}&
    e^{\ii\pi(J_0+j_1-2j_2+n_+)}
    \mathcal Q_0
    \\
    &\times
    \frac{
    \Gamma(z_3+j_1-\nu)
    \Gamma(z_2-\nu+n_-)
    \Gamma(1-\overline{z_1}-n_+)
    }{
    \left|
    \Gamma(1+j_1+\ii\rho_1)
    \Gamma(1+j_2+\ii\rho_2)
    \Gamma(1+J_0+\ii\rho)
    \right|
    }
    \frac{1}{\Gamma(z_4-j_2-\nu)},
  \end{split}
  \label{eq:min-main}
\end{equation}
where the real positive normalization is
\begin{equation}
  \mathcal Q_0
  =
  \frac{(2J_0)!}{
  \sqrt{
  (J_0+j_1-j_2)!(J_0-j_1+j_2)!
  (J_0+\nu)!(J_0-\nu)!
  }}
  \sqrt{
  \frac{(2j_1)!(2j_2)!}{
  d_{J_0}\,N!\,(h+J_0+1)!
  }}.
  \label{eq:min-prefactor}
\end{equation}
Every factorial argument is a nonnegative integer on the admissible seed
lattice. The three numerator Gamma functions in \Cref{eq:min-main} have
arguments with real parts $(1+h-\nu)/2$, $(1+|j_1-j_2+\nu|)/2$ and
$(1+|j_1-j_2-\nu|)/2$, respectively. These are positive for every admissible
$\nu$. The last factor is the entire reciprocal Gamma function, including its
zeros. Thus the closed seed requires neither a finite sum nor a Wigner symbol.

\subsubsection{From the complex seed to a real recurrence}

Although $\kappa_{\min}$ is generally complex, we can fill the table using
real arithmetic. To see how, consider again legs~1 and~2. The recurrence
relations of Ref.~\cite{Anderson1970} use a different phase convention and a
continuous label
\begin{equation}
  \rho_{\mathrm A}=2\rho,
  \label{eq:anderson-rho}
\end{equation}
with the same conversion for $\rho_1$ and $\rho_2$. As shown in
Appendix~\ref{app:recurrences}, the auxiliary quantity
\begin{equation}
  Z(\bm J)
  =(-1)^{(J_1-j_1)+(J_2-j_2)}
  \sqrt{d_{J_1}d_{J_2}d_J}\,
  \frac{\kappa(\bm J)}{\sqrt{\mathcal D_{12}(\rho,\nu)}}
  \label{eq:stored-Z}
\end{equation}
obeys their recurrence. The sign and dimensions convert between conventions.
We have also split the denominator $\mathcal D_{12}$ in
\Cref{eq:booster-spectral} equally between the two coefficients for legs~1
and~2. This common rescaling leaves the homogeneous recurrence unchanged.

This normalization makes the phase of each recurrence step explicit. In
\Cref{eq:recurrence-stencil}, the coefficient of $Z(\bm J)$ is purely
imaginary, while those of the three lowered entries are real. Each ordinary
raising step increases the level $q(\bm J)=(J_1-j_1)+(J_2-j_2)+(J-J_0)$ by
one. We can therefore remove the seed phase $\phi_{12}$ and one factor of
$\ii$ per level by writing
\begin{equation}
  Z(\bm J)=e^{\ii\phi_{12}}\ii^{q(\bm J)}\mathcal F_{12}(\bm J),
  \qquad \mathcal F_{12}(\bm J)\in\mathbb R,
  \qquad \mathcal F_{12}(\bm J_0)=|Z(\bm J_0)|.
  \label{eq:real-coupling-table}
\end{equation}
The common phase cancels in the product $\overline{\kappa_{12}^{\bm
j}(i)}\kappa_{12}^{\bm\ell}(k)$. We thus propagate only the real table
$\mathcal F_{12}$. Its seed is positive, while later entries can have either
sign. We evaluate the seed directly in a form that stays finite even where
$\mathcal D_{12}$ vanishes.

With $d=j_1-j_2$, introduce the four shapes and centers
\begin{equation}
  \begin{aligned}
    (a_1,a_2,a_3,a_4)
    &=\tfrac12\bigl(
    1+h-\nu,\,
    1+|d+\nu|,\,
    1+|d-\nu|,\,
    1+h+\nu
    \bigr),\\
    (b_1,b_2,b_3,b_4)
    &=\bigl(
    \rho_1+\rho_2,\,
    \rho_2-\rho_1,\,
    \rho_1-\rho_2,\,
    -\rho_1-\rho_2
    \bigr).
  \end{aligned}
  \label{eq:seed-envelope-parameters}
\end{equation}
Define
\begin{equation}
  E_{12,\nu}(\rho)
  =\prod_{m=1}^{4}
   \left|
    \Gamma\!\left(a_m+\frac{\ii}{2}(\rho-b_m)\right)
   \right|,
  \qquad
  G_c(\rho)=|\Gamma(1+c+\ii\rho)|.
  \label{eq:seed-envelope}
\end{equation}
The initial real table value is
\begin{equation}
  \mathcal F_{12}(j_1,j_2,J_0)
  =
  \frac{
   \sqrt{d_{j_1}d_{j_2}d_{J_0}}\,\mathcal Q_0
  }{
   \pi\sqrt2\,
   |\Gamma(1+j_1+\ii\rho_1)
    \Gamma(1+j_2+\ii\rho_2)|
  }
  \frac{E_{12,\nu}(\rho)}{G_{J_0}(\rho)}.
  \label{eq:positive-real-seed}
\end{equation}
Indeed, the argument $z=z_4-j_2-\nu$ of the reciprocal Gamma function in
\Cref{eq:min-main} satisfies
\[
  z=\frac{1-h-\nu-\ii(\rho_1+\rho_2+\rho)}{2},
  \qquad |\sin(\pi z)|^2=\mathcal D_{12}/2.
\]
The Gamma reflection formula therefore gives
\begin{equation}
  \frac{|1/\Gamma(z)|}{\sqrt{\mathcal D_{12}}}
  =
  \frac{|\Gamma(1-z)|}{\pi\sqrt2}.
  \label{eq:seed-reflection-normalized}
\end{equation}
The identity extends through removable singularities. All four shapes in
\Cref{eq:seed-envelope-parameters} are at least $1/2$. We combine the
factorials, dimensions and Gamma magnitudes in logarithmic form before a
single exponentiation.

\subsubsection{Combining the recurrence branches}

A given entry can often be reached in several ways. For example, take
$j_1=j_2=1$, $\nu=0$ and allow both legs to lift by one. We can reach
$(2,2,2)$ by raising the first spin of $(1,2,2)$, the second spin of $(2,1,2)$
or the coupled spin of $(2,2,1)$. Each choice gives one \emph{branch} of the
recurrence.

Suppress the pair index on $\mathcal F$ and let $\bm e_1,\bm e_2,\bm e_3$ be
the unit vectors along $J_1,J_2,J$. Substitution of
\Cref{eq:real-coupling-table} into \Cref{eq:recurrence-stencil} gives the
three real relations
\begin{equation}
  \begin{split}
    L_r\mathcal F(\bm J+\bm e_r)
    ={}&\alpha_r\mathcal F(\bm J)
    -\beta_r\mathcal F(\bm J-\bm e_3)\\
    &-\eta_r\mathcal F(\bm J-\bm e_1)
    -\delta_r\mathcal F(\bm J-\bm e_2),
    \qquad r=1,2,3.
  \end{split}
  \label{eq:recurrence-structure}
\end{equation}
The three minus signs arise because the lowered entries are two levels below
the target and $\ii^{-2}=-1$.

To compute $\mathcal F(\bm t)$, we centre branch $r$ at $\bm J=\bm t-\bm e_r$.
If this triple is admissible and the leading coefficient $L_r$ is nonzero, we
divide by $L_r$ to obtain a prediction $v_r(\bm t;\rho)$. In our example the
first branch gives
\begin{equation}
  v_1\bigl((2,2,2);\rho\bigr)=
  \frac{\alpha_1\mathcal F(1,2,2)
        -\beta_1\mathcal F(1,2,1)
        -\delta_1\mathcal F(1,1,2)}{L_1},
  \label{eq:recurrence-branch-prediction}
\end{equation}
with all coefficients evaluated at $(1,2,2)$. The term in $\mathcal F(0,2,2)$
is absent because $J_1=0$ lies below $j_1=1$.

All admissible branches give the same value in exact arithmetic. In floating
point they propagate different rounding errors. We combine their predictions
using the ladder factors of the two external spins and the coupled spin,
\begin{equation}
  Q_a(s)=\sqrt{(s^2-j_a^2)(s^2+\rho_a^2)}\quad(a=1,2),
  \qquad Q_3(s)\equiv Q(s;\rho,\nu)=\sqrt{(s^2-\nu^2)(s^2+\rho^2)}.
  \label{eq:Q}
\end{equation}
For $\bm t=(t_1,t_2,t_3)$ we use the weighted average
\begin{equation}
  \mathcal F(\bm t)=\frac{\sum_r w_r v_r(\bm t;\rho)}{\sum_r w_r},
  \qquad w_r=\frac{Q_r(t_r)^2}{t_r^2(2t_r+1)}.
  \label{eq:recurrence-weighted-combination}
\end{equation}
The sums run over the available branches. A single prediction is used
directly.

Some entries, such as $(s,s,0)$, cannot be reached by raising a single spin.
We initialize the minimal boundary and exceptional diagonals separately.
Appendix~\ref{app:recurrences} gives these relations, the coefficients in
\Cref{eq:recurrence-structure} and the order in which the table is filled. At
fixed $\nu$ we precompute the neighbour indices and all factors independent of
$\rho$. Propagating $N_{\mathrm{cell}}$ entries at $n_\nu$ integration points
then costs $O(n_\nu N_{\mathrm{cell}})$ operations.

\subsubsection{Real booster integral}

We denote the total lift of the four legs by
$N_{\mathrm{lift}}=\sum_{t=1}^{4}(\ell_t-j_t)$ and write
\[
  \mathcal F_{12}^{\bm s}(c)
  =
  \mathcal F_{12}(s_1,s_2,c),
\]
with the analogous notation for the second pair. The level phases of the four
factors give $\ii^{N_{\mathrm{lift}}+2(k-i)}$, which cancels the phase in
\Cref{eq:booster-prefactor}. The signs in \Cref{eq:stored-Z} leave
$(-1)^{N_{\mathrm{lift}}}$. Thus \Cref{eq:booster-spectral} becomes
\begin{equation}
  \begin{split}
    B_4^\gamma(\bm j,\bm\ell;i,k)
    ={}&
    \frac{\pi^2}{32}(-1)^{N_{\mathrm{lift}}}
    \sum_{\nu\geq0}^{\min\{i,k\}}s_\nu
    \int_{\mathbb R}\dd\rho\,(\rho^2+\nu^2)
    \\
    &\times
    \mathcal F_{12}^{\bm j}(i)
    \mathcal F_{34}^{\bm j}(i)
    \mathcal F_{12}^{\bm\ell}(k)
    \mathcal F_{34}^{\bm\ell}(k).
  \end{split}
  \label{eq:booster-real}
\end{equation}
The spectral denominators are absorbed into the real coefficients. We store
$\widehat B_{ik}=\sqrt{d_i d_k}\,B_4^\gamma$ for the subsequent contraction.

\subsection{One Gauss rule per spectral sector}
\label{sec:adapted-gaussian}

At fixed $\nu\geq0$, each new integration point $\rho$ requires a fresh
evaluation of both coupling tables. We can reuse these tables throughout the
block if we choose the same integration points for every entry admitting
$\nu$. To construct a single Gauss rule, we express each integrand as a
polynomial of bounded degree times a positive weight common to the whole
block.

We begin with the seed in \Cref{eq:positive-real-seed}. It depends on $\rho$
only through $E_{12,\nu}(\rho)/G_{J_0}(\rho)$. The Gamma recurrence gives
\[
  \frac{G_J(\rho)}{G_{J-1}(\rho)}=\sqrt{J^2+\rho^2},
\]
precisely the square root appearing in the ladder factor $Q(J;\rho,\nu)$ in
\Cref{eq:Q}. Factoring out $E_{12,\nu}/G_J$ at each coupled spin thus removes
the spectral square roots from the recurrence.

For either pair $(a,b)=(1,2)$ or $(3,4)$, write $s=(\ell_a,\ell_b,J)$ and
$s_{\min}=(j_a,j_b,J_{0,ab})$, with $J_{0,ab}=\max\{|j_a-j_b|,\nu\}$. The
resulting factorization is
\begin{equation}
  \mathcal F_{ab}(s;\rho,\nu)
  = C_{ab}(s)\frac{E_{ab,\nu}(\rho)}{G_J(\rho)}P_s^{ab}(\rho),
  \qquad P_{s_{\min}}^{ab}=1,
  \label{eq:coupling-polynomial-factorization}
\end{equation}
where $C_{ab}(s)$ is independent of $\rho$. As shown by induction in
Appendix~\ref{app:adapted-gaussian}, the degree of the real polynomial is
bounded by the level of the entry,
\begin{equation}
  \deg P_s^{ab}\leq
  (\ell_a-j_a)+(\ell_b-j_b)+J-J_{0,ab}.
  \label{eq:coupling-polynomial-degree}
\end{equation}

We now apply this factorization to a single booster entry. Let
$\mathcal I_\nu(\rho)$ denote the integrand in \Cref{eq:booster-real}, including the
factor $\rho^2+\nu^2$. Two of the four coupling coefficients have coupled spin
$i$ and the other two have coupled spin $k$. Collecting their Gamma factors
gives the weight
\begin{equation}
  \omega_{\nu;i,k}(\rho)=
  \frac{E_{12,\nu}(\rho)^2 E_{34,\nu}(\rho)^2}
       {G_i(\rho)^2 G_k(\rho)^2}.
  \label{eq:gaussian-common-weight}
\end{equation}
Adding the four degree bounds and the degree of $\rho^2+\nu^2$ shows that
$\mathcal I_\nu/\omega_{\nu;i,k}$ is a polynomial of degree at most
$2+N_{\mathrm{lift}}+2i+2k-2J_{0,12}-2J_{0,34}$.

The weight still depends on the intertwiners. Let $I$ and $K$ be the largest
requested values of $i$ and $k$ in the block. The same Gamma recurrence gives
\begin{equation}
  \omega_{\nu;i,k}(\rho)
  =\omega_{\nu;I,K}(\rho)
  \prod_{u=i+1}^{I}(u^2+\rho^2)
  \prod_{v=k+1}^{K}(v^2+\rho^2).
  \label{eq:gaussian-weight-raising}
\end{equation}
The products advance in unit steps and empty products equal one. Using the
common weight adds $2(I-i)+2(K-k)$ to the degree bound, cancelling its
dependence on $i$ and $k$.

It remains to bound the total lift over the block. The leg joining each
tetrahedron to the gauge-fixed node has zero lift by
\Cref{eq:gauge-fixed-link}. Each of the other three lifts is at most $\Dl$ by
\Cref{eq:virtual-spin-truncation}, so we may take
$N_{\mathrm{lift}}^{\max}=3\Dl$ as a common upper bound. The degree of every
polynomial $\mathcal I_\nu/\omega_{\nu;I,K}$ is therefore at most
\begin{equation}
  D_\nu=2+N_{\mathrm{lift}}^{\max}+2I+2K-2J_{0,12}-2J_{0,34}.
  \label{eq:gaussian-block-degree}
\end{equation}
The common weight decays exponentially, so all its moments exist. An $n$-point
Gauss rule integrates polynomials through degree $2n-1$ exactly against this
weight. Hence
\begin{equation}
  n_\nu=\left\lceil\frac{D_\nu+1}{2}\right\rceil
  \label{eq:gaussian-rule-order}
\end{equation}
nodes suffice for every entry admitting the sector $\nu$.

\subsubsection{Constructing and using the Gauss rule}

The degree bound tells us how many nodes we need. Their positions $\rho_q$ and
weights $\lambda_q$ depend on the measure $\omega_{\nu;I,K}(\rho)\,\dd\rho$.
To find them we first sample the weight alone on an auxiliary grid. The more
expensive coupling tables are evaluated only at the $n_\nu$ final nodes.

We restrict the integral to $[-R,R]$, choosing $R$ from the decay of the
weight (\Cref{eq:gauss-radius}). We divide the interval into panels and apply
a 16-point Gauss--Legendre rule on each panel. Multiplying each panel weight
by the value of $\omega_{\nu;I,K}$ at the corresponding point gives a discrete
approximation to the measure.

The Gauss nodes are the zeros of the degree-$n_\nu$ polynomial orthogonal to
all lower degrees for this measure. To find them, we use the Stieltjes
procedure to construct the three-term recurrence of the orthogonal polynomials
in the scaled variable $x=\rho/R$. Its coefficients form a symmetric
tridiagonal matrix, the Jacobi matrix, whose eigenvalues $z_q$ are precisely
these zeros. Thus $\rho_q=Rz_q$. Evaluating the orthonormal polynomials at
$z_q$ gives $\lambda_q$ through \Cref{eq:gauss-christoffel}.

We can also reuse part of this construction across spectral sectors. When
$\nu$ changes by two, the parameters $a_m$ in
\Cref{eq:seed-envelope-parameters} change by integers. Increasing one of them
by one multiplies the weight by a positive quadratic polynomial,
\begin{equation}
  \left|\Gamma\!\left(a+1+\frac{\ii}{2}(\rho-b)\right)\right|^2
  =
  \left[a^2+\frac{(\rho-b)^2}{4}\right]
  \left|\Gamma\!\left(a+\frac{\ii}{2}(\rho-b)\right)\right|^2.
  \label{eq:gaussian-positive-modification}
\end{equation}
For each family of sectors spaced by two, we start with the smallest value of
each parameter in the family. We obtain the individual rules by updating the
Jacobi coefficients of this common measure through shifted QR factorizations
(Appendix~\ref{app:adapted-gaussian}).

Once the nodes and weights are known, we evaluate the coupling tables at each
$\rho_q$ and assemble the booster. The quadrature weights $\lambda_q$ already
account for $\omega_{\nu;I,K}$, which also occurs in the product of the
coupling coefficients. To count it only once, we apply the rule to the
polynomial $\mathcal I_\nu/\omega_{\nu;I,K}$,
\begin{equation}
  \int_{\mathbb R}\mathcal I_\nu(\rho)\,\dd\rho
  =
  \int_{\mathbb R}\frac{\mathcal I_\nu(\rho)}{\omega_{\nu;I,K}(\rho)}
                  \,\omega_{\nu;I,K}(\rho)\,\dd\rho
  \simeq
  \sum_{q=1}^{n_\nu}
  \frac{\lambda_q}{\omega_{\nu;I,K}(\rho_q)}
  \mathcal I_\nu(\rho_q).
  \label{eq:gaussian-physical-assembly}
\end{equation}
We evaluate the ratio in logarithmic form and never expand the polynomials
$P_s^{ab}$. At $\nu=0$, reflection symmetry allows us to combine opposite
nodes while retaining $s_0=1/2$. The CPU constructs the rules, fills the
tables and assembles the boosters for both CPU and GPU execution.

For the constructed rule, polynomial exactness through degree $2n_\nu-1$
applies to the \emph{discrete} measure in exact arithmetic. The finite
interval, the panel approximation and roundoff still affect the booster. We
test their combined effect against an independent reference in
\Cref{sec:benchmark-accuracy}.

\section{Wigner sequences and coherent-state coefficients}
\label{sec:wigner}

Once the four booster blocks are available, we turn to the $\SU$ invariant
$\{15j\}$ in \Cref{eq:vertex}. We express it in terms of Wigner $6j$ symbols.
For a coherent boundary state we also need the $3j$ symbols that enter the
five coefficient vectors $C_a(i_a)$ of \Cref{eq:coherent}. In both
calculations, many symbols differ by a single spin or magnetic number. We call
the values obtained by varying this label over its admissible range a
\emph{row}. A three-term recurrence generates the entire row from its two
ends.

\subsection{Recoupling the vertex}

With the ordering of \Cref{eq:15j-labels}, recoupling introduces one auxiliary
spin $x$ and expresses the first-kind $15j$ invariant as a sum of products of
five $6j$ symbols~\cite{Gozzini2021,DonaFrisoni2022},
\begin{align}
  \{15j\}(\bm j_1,\bm\ell;i_1,\bm k)
  &=(-1)^\Lambda\sum_x d_x\,
    \widehat S_A\widehat S_B\widehat S_C\widehat S_D\widehat S_E,
  \label{eq:15j}\\
  \Lambda
  &=i_1+\sum_{a=2}^{5}(k_a+j_{1a})+\sum_{ab\in\calE}\ell_{ab}.
  \label{eq:15jphase}
\end{align}
The five Wigner tensors $\widehat S_A,\ldots,\widehat S_E$ are listed in
\Cref{tab:sixj}. A hat denotes a bare $6j$ symbol, before we include the
phases and dimension factors in \Cref{sec:contractions}.

\begin{table}[htbp]
  \centering
  \begin{tabular}{cl}
    \toprule
    Tensor and varying arguments & Wigner $6j$ symbol\\
    \midrule
    $\widehat S_A(x,i_1,k_5,\ell_{25})$
    & $\sixj{i_1}{\ell_{25}}{x}{k_5}{j_{14}}{j_{15}}$\\
    \addlinespace[4pt]
    $\widehat S_B(x,k_5,k_4,\ell_{35},\ell_{45})$
    & $\sixj{k_5}{j_{14}}{x}{k_4}{\ell_{35}}{\ell_{45}}$\\
    \addlinespace[4pt]
    $\widehat S_C(x,k_3,k_4,\ell_{24},\ell_{34},\ell_{35})$
    & $\sixj{k_4}{\ell_{35}}{x}{k_3}{\ell_{24}}{\ell_{34}}$\\
    \addlinespace[4pt]
    $\widehat S_D(x,k_3,k_2,\ell_{23},\ell_{24})$
    & $\sixj{k_3}{\ell_{24}}{x}{k_2}{j_{13}}{\ell_{23}}$\\
    \addlinespace[4pt]
    $\widehat S_E(x,i_1,k_2,\ell_{25})$
    & $\sixj{i_1}{\ell_{25}}{x}{k_2}{j_{13}}{j_{12}}$\\
    \bottomrule
  \end{tabular}
  \caption{The five Wigner tensors in \Cref{eq:15j}. The left column lists the
    indices of each tensor at fixed boundary spins.}
  \label{tab:sixj}
\end{table}

To determine the range of $x$, write $\mathcal
T(a,b)=\{|a-b|,|a-b|+1,\ldots,a+b\}$ for the spins obtained by coupling $a$
and $b$. For instance, $\widehat S_B$ requires $x$ to belong to both
$\mathcal T(k_5,j_{14})$ and $\mathcal T(k_4,\ell_{35})$. The second condition occurs
again in $\widehat S_C$, which also requires $x\in\mathcal T(k_3,\ell_{24})$.
Following the five symbols around the cycle gives
\[
  x\in\mathcal T(i_1,\ell_{25})\cap\mathcal T(k_5,j_{14})
  \cap\mathcal T(k_4,\ell_{35})\cap\mathcal T(k_3,\ell_{24})
  \cap\mathcal T(k_2,j_{13}).
\]
An empty intersection gives a vanishing $15j$ symbol.

The table also shows why we keep the five tensors separate. At fixed $x$ and
intertwiners, changing $\ell_{23}$ affects only $\widehat S_D$ and the overall
phase in \Cref{eq:15j}. We can therefore reuse products involving the other
four symbols across different values of $\ell_{23}$. To exploit this freedom
when contracting with the boosters, we keep $x$ explicit and avoid tabulating
the full $15j$ invariant.

\subsection{Generating complete sequences}

For a single $6j$ symbol we can choose any of its six spins as the varying
label. Tetrahedral symmetry moves that label to the first position without a
phase. For a $3j$ symbol we can likewise vary one spin at fixed magnetic
numbers, or vary two magnetic numbers while keeping their sum $M$ fixed. The
$6j$ row and the latter $3j$ row take the forms
\begin{align}
  f_q^{(6)}&=\sixj{q}{a}{b}{c}{d}{e},
  &\max\{|a-b|,|d-e|\}&\leq q\leq\min\{a+b,d+e\},
  \label{eq:sixj-sequence}\\
  g_q^{(3)}&=\threej{a}{b}{c}{q}{M-q}{-M},
  &\max\{-a,M-b\}&\leq q\leq\min\{a,M+b\}.
  \label{eq:threej-magnetic-sequence}
\end{align}
The fixed triangles and parities must be admissible, and $q$ advances in unit
steps. For the $3j$ row with a varying spin, see
\Cref{eq:threej-spin-sequence}.

When a contraction needs many entries of the same row, we can replace
individual evaluations or table lookups~\cite{Johansson2016,Yu,FASTWIGXJ} by a
single recurrence. Following Johansson's \texttt{WIGSGLL}
library~\cite{WIGSGLL}, we use the algorithm of Luscombe and
Luban~\cite{Luscombe1998}. For each family, the Schulten--Gordon
recurrence~\cite{Schulten1975} relates three consecutive entries $w_q$,
\begin{equation}
  A_q w_{q+1}+B_q w_q+C_q w_{q-1}=0.
  \label{eq:wigner-three-term}
\end{equation}
At either endpoint the term outside the row drops out. The remaining two terms
fix the ratio of the endpoint value to its neighbour, up to the exceptional
cases discussed in Appendix~\ref{app:wigner-recurrences}.

In principle, two consecutive values determine the rest of the row. In
practice, if the desired solution decays towards the far endpoint, a small
admixture of the other solution due to roundoff can grow until it dominates.
We therefore start at both ends and propagate ratios inwards. In the
oscillatory region the entries can pass through zero, making ratios
ill-conditioned. There we use the linear recurrence directly. Orthogonality
fixes the overall scale of the row, and the sign at the upper endpoint fixes
its phase.

The normalization uses the full range of the individual symbol. For
$f_q^{(6)}$ it reads $\sum_q d_q d_c (f_q^{(6)})^2=1$. Consider, for example,
$j_{ab}=\ell_{ab}=1$, $k_2=\cdots=k_5=1$ and $i_1=0$. A cyclic permutation of
the columns gives
\[
  \widehat S_B(x)=\sixj{x}{1}{1}{1}{1}{1},
  \qquad
  \bigl(\widehat S_B(0),\widehat S_B(1),\widehat S_B(2)\bigr)
  =\left(-\frac13,\frac16,\frac16\right).
\]
All three entries contribute to the normalization, yet the triangle
$(i_1,\ell_{25},x)=(0,1,x)$ selects only $x=1$ in \Cref{eq:15j}. We thus
normalize each row before restricting it to the range needed by the other
tensors.

A row of $N$ entries takes $O(N)$ work and storage. The choice of row can
follow the layout of the contraction. For instance, at fixed
$(x,k_4,\ell_{35},\ell_{45})$ we can generate $\widehat S_B$ along $k_5$.
Independent rows are computed in parallel on the CPU. For GPU contractions, we
generate the $6j$ rows directly in the CUDA buffers that will hold the Wigner
tensors, avoiding a transfer of the complete arrays.

\subsection{Coherent coefficients from two magnetic sums}
\label{sec:coherent-coefficients}

Consider one tetrahedron with spins $\bm s$ and normals $\bm n$. The
expression for $C(i;\bm s,\bm n)$ in \Cref{eq:coherent-coefficients} contains
four magnetic sums. The intertwiner imposes $\sum_t m_t=0$, leaving three
independent magnetic numbers. A common rotation of the four normals leaves the
invariant overlap unchanged provided we retain the phases of the rotated
states. We use this freedom to align the first normal with the positive $z$
axis and remove one more sum.

For a normal with polar angles $(\theta,\phi)$, we represent the coherent
state by a normalized spinor $\bm z$ and the corresponding $\SU$ element
\begin{equation}
  \bm z=\begin{pmatrix}\cos(\theta/2)\\e^{\ii\phi}\sin(\theta/2)\end{pmatrix},
  \qquad
  u(\bm z)=\begin{pmatrix}z_0&-\overline{z_1}\\
  z_1&\overline{z_0}\end{pmatrix}.
  \label{eq:coherent-spinor}
\end{equation}
The components of the spin-$s$ state in the magnetic basis are the
highest-weight column of the Wigner matrix,
\begin{equation}
  \psi_s(m;\bm z)
  = D^{(s)}_{ms}\bigl(u(\bm z)\bigr)
  = \sqrt{\binom{2s}{s+m}}\,z_0^{s+m}z_1^{s-m}.
  \label{eq:coherent-magnetic-vector}
\end{equation}
Writing $\bm z_t$ for the spinor on leg $t$, we apply the same rotation
$h=u(\bm z_1)^\dagger$ to all four spinors and use $\bm z'_t=h\bm z_t$
directly. In particular, $\bm z'_1=(1,0)^T$, so
\Cref{eq:coherent-magnetic-vector} gives $\psi_{s_1}(m_1;\bm
z'_1)=\delta_{m_1,s_1}$.

The first pair of legs now has magnetic number $M=s_1+m_2$. The second pair
must carry $-M$, fixing $m_4=-M-m_3$. We write $\psi_t(m)=\psi_{s_t}(m;\bm
z'_t)$ and cyclically permute the second $3j$ symbol of \Cref{eq:4jm}. This
permutation preserves the phase and gives
\begin{equation}
  \begin{split}
    C(i;\bm s,\bm n)
    ={}&\sqrt{d_i}
    \sum_{M=-i}^{i}(-1)^{i+M}
    \threej{s_1}{s_2}{i}{s_1}{M-s_1}{-M}
    \psi_2(M-s_1)\\
    &\times \sum_{m_3}
    \threej{s_3}{s_4}{i}{m_3}{-M-m_3}{M}
    \psi_3(m_3)\psi_4(-M-m_3).
  \end{split}
  \label{eq:coherent-reduced-sum}
\end{equation}
Only admissible magnetic numbers enter the two sums.

At fixed $M$, the first $3j$ symbol gives a row in $i$ after a cyclic
permutation. For each $i$, the second gives a row in $m_3$ of the form
\Cref{eq:threej-magnetic-sequence} with total magnetic number $-M$. Stacking
these rows gives a real matrix with indices $(i,m_3)$. Multiplying it by the
complex vector $\psi_3(m_3)\psi_4(-M-m_3)$ evaluates the inner sum for every
$i$ at once. A change of the normals at fixed spins changes the vectors
$\psi_t$ alone, so both $3j$ tables can be reused.

To construct each $\psi_t$, we use the binomial form of
\Cref{eq:coherent-magnetic-vector}. At large spin an endpoint component can
underflow even when the central components are well resolved. Since
$|\psi_s(m;\bm z)|^2$ is a binomial distribution in $s+m$ with mean
$2s|z_0|^2$, we initialize the component nearest this mean in logarithmic
form. Its neighbours in either direction follow from
\begin{equation}
  \frac{\psi_s(m+1;\bm z)}{\psi_s(m;\bm z)}
  =\sqrt{\frac{s-m}{s+m+1}}\,\frac{z_0}{z_1}.
  \label{eq:coherent-vector-recurrence}
\end{equation}
At either pole we evaluate the single surviving component directly. Repeating
the calculation at the five tetrahedra gives the five complex vectors
$C_a(i_a)$ on the CPU in double precision, with the normalization of
\Cref{eq:coherent-coefficients}.

\section{Hypergraph-aware contraction algorithms}
\label{sec:contractions}

Expanding the $15j$ symbol in \Cref{eq:vertex} introduces the recoupling spin
$x$ in addition to the six virtual-spins $\bm\ell$ and the four
virtual-intertwiners $\bm k$. For equal boundary spins $j_{ab}=j$, each $k_a$
couples a virtual-spin to an unlifted spin $j$ and therefore takes at most
$2j+1$ values (\Cref{tab:pairings}). Once $\bm k$ is fixed, the triangle
$(k_2,j_{13},x)$ gives the same bound for $x$. The number $N_{i_1}$ of
admissible summands in a single vertex component thus satisfies
\[
  N_{i_1}\leq (\Dl+1)^6(2j+1)^5.
\]

Consider the benchmark with $j=10$ in \Cref{sec:benchmark-performance}. At
$\Dl=2$ each virtual-spin can take the values $10$, $11$ and $12$. This gives
$3^6=729$ choices of $\bm\ell$. For each choice we must still sum over the
four $k_a$ and $x$. Counting all tuples $(\bm\ell,\bm k,x)$ that satisfy the
triangle and parity conditions gives $871\,864\,308$ summands for the single
component $i_1=\cdots=i_5=20$. At $\Dl=12$ the same component has
approximately $7.09\times10^{12}$ summands.

For the full tensor, each boundary intertwiner ranges from $0$ to $20$. Only
$i_1$ enters the $15j$ symbol, so the number of admissible summands at fixed
$i_1$ is the same for all $21^4$ choices of the other four intertwiners. At
$\Dl=2$, expanding every component separately would therefore give
\[
  21^4\sum_{i_1=0}^{20}N_{i_1}\simeq 3.49\times10^{15}
  \quad\text{summands}.
\]

Many of these summands share the same tensor entries. At $\Dl=2$, for example,
fix the three virtual-spins incident on tetrahedron~5 at
$(\ell_{25},\ell_{35},\ell_{45})=(10,11,12)$. This fixes its booster matrix,
with row and column indices $i_5$ and $k_5$. The remaining spins $\ell_{23}$,
$\ell_{24}$ and $\ell_{34}$ can each still take three values. We can thus
compute the matrix once and reuse it for all $3^3=27$ choices of these spins.
The same reasoning applies to entire partial contractions.

We use this observation to organize the sums for three different outputs. We
first compute a single vertex component, with all five boundary intertwiners
fixed. Leaving those indices open gives the full rank-five tensor. For a
coherent amplitude the final result is again a scalar, and we can perform most
of the sums over boundary intertwiners before contracting any Wigner tensors.

\subsection{The vertex as a tensor network}

Substituting \Cref{eq:15j} into \Cref{eq:vertex} gives a product of five
Wigner symbols and four boosters under the sums over $\bm\ell$, $\bm k$ and
$x$. To distribute the sign $(-1)^\Lambda$ among the five symbols, we choose
one admissible triangle in each symbol. Adding the three spins of each
triangle gives the five integers
\begin{equation}
  \begin{aligned}
    e_A&=i_1+j_{14}+j_{15}, & e_B&=k_5+\ell_{35}+\ell_{45},\\
    e_C&=k_4+\ell_{24}+\ell_{34}, & e_D&=k_3+j_{13}+\ell_{23},\\
    e_E&=k_2+j_{12}+\ell_{25}. &&
  \end{aligned}
  \label{eq:phase-split}
\end{equation}
Since $\sum_\sigma e_\sigma=\Lambda$, the product of the five signs is the
required phase. Including the dimension factors, a convenient grouping is
\begin{equation}
  \begin{gathered}
    S_A=(-1)^{e_A}d_x\sqrt{d_{i_1}}\,\widehat S_A,
    \qquad S_\sigma=(-1)^{e_\sigma}\widehat S_\sigma
    \quad(\sigma=B,C,D,E),\\
    B_a=\sqrt{d_{i_a}}\,d_{k_a}
    B_4^\gamma(\bm j_a,\bm\ell_a;i_a,k_a)
    =\sqrt{d_{k_a}}\,\widehat B_{i_a k_a}
    \quad(a=2,\ldots,5).
  \end{gathered}
  \label{eq:weighted}
\end{equation}
Here the subscript of $B_a$ identifies the tetrahedron. In particular, $B_4$
is the tensor at tetrahedron~4, whereas $B_4^\gamma$ denotes the four-valent
booster function at any tetrahedron. The matrix $\widehat B$ is the one stored
at the end of \Cref{sec:boosters}. In the implementation we can distribute a
sign or dimension factor among tensors carrying the same indices, provided
their product is unchanged.

Suppressing the fixed boundary spins, we obtain
\begin{equation}
  \begin{aligned}
    A_{\bm i}(\Dl)\equiv A_v(\bm j,\bm i;\Dl)
    =\sum_{\substack{
    \ell_{23},\ell_{24},\ell_{25},\ell_{34},\ell_{35},\ell_{45}\\
    k_2,k_3,k_4,k_5,x}}\,&S_A(x,i_1,k_5,\ell_{25})\\
    {}\times&
    S_B(x,k_5,k_4,\ell_{35},\ell_{45})\\
    {}\times&
    S_C(x,k_3,k_4,\ell_{24},\ell_{34},\ell_{35})\\
    {}\times&
    S_D(x,k_3,k_2,\ell_{23},\ell_{24})\\
    {}\times&
    S_E(x,i_1,k_2,\ell_{25})\\
    {}\times&
    B_2(i_2,k_2,\ell_{23},\ell_{24},\ell_{25})\\
    {}\times&
    B_3(i_3,k_3,\ell_{34},\ell_{35},\ell_{23})\\
    {}\times&
    B_4(i_4,k_4,\ell_{45},\ell_{24},\ell_{34})\\
    {}\times&
    B_5(i_5,k_5,\ell_{25},\ell_{35},\ell_{45}).
  \end{aligned}
  \label{eq:network}
\end{equation}
Together with the index lists in \Cref{tab:sixj,tab:pairings}, this expression
defines a tensor network~\cite{RakhshanRabusseau2026}. Each tensor is an
array, and each index takes the same value in every array in which it appears.
The five $i_a$ label the output. The other eleven indices must be summed.

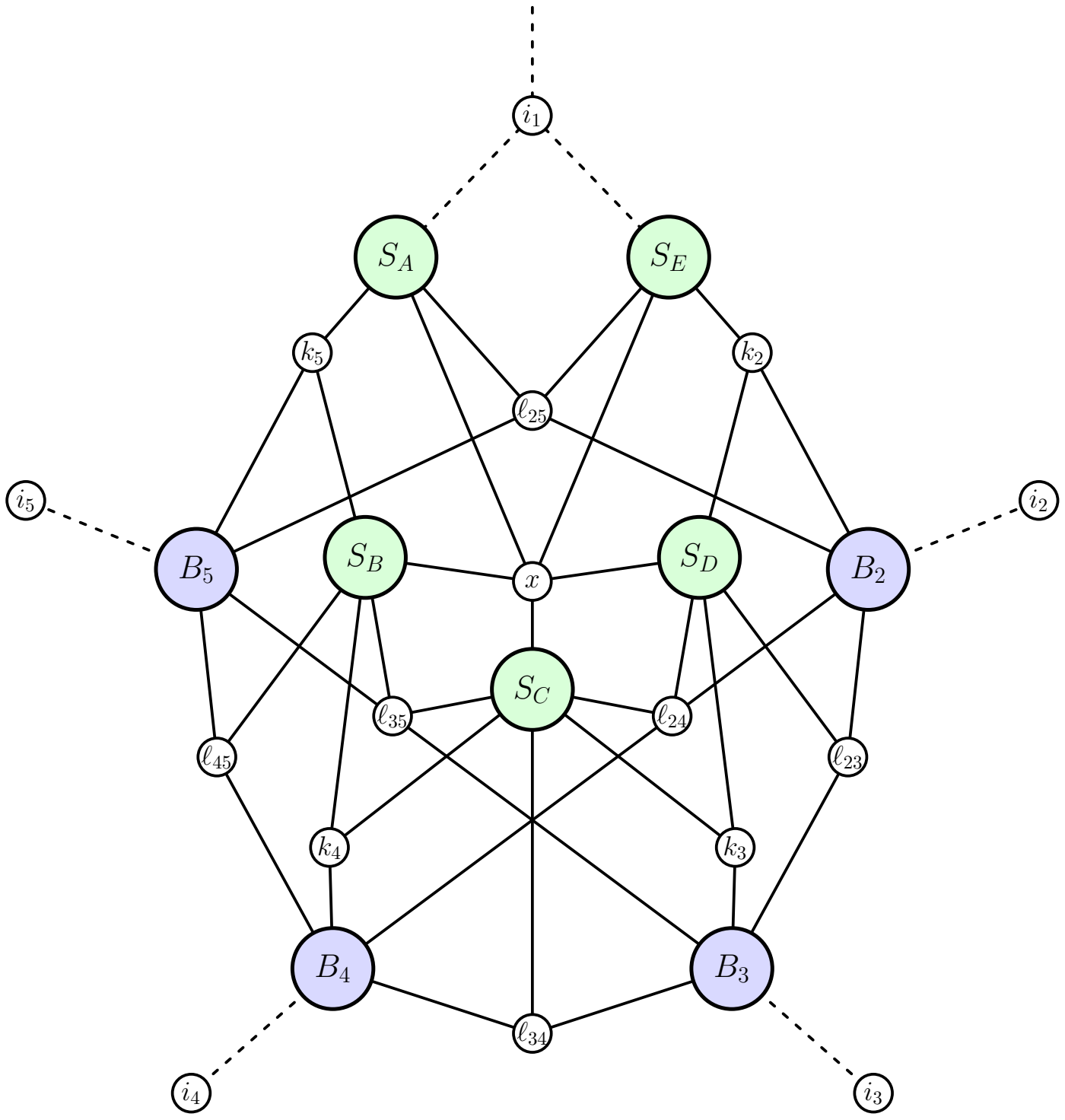
\begin{figure}[htbp]
  \centering
  \resizebox{0.53\linewidth}{!}{\begin{tikzpicture}[
    line cap=round, line join=round, line width=1.5pt,
    every node/.style={font=\LARGE}
]
\coordinate (i1)  at ( 0,       12.62965);
\coordinate (i2)  at ( 9.38396,  5.5);
\coordinate (i3)  at ( 6.31869, -5.47757);
\coordinate (i4)  at (-6.31869, -5.47757);
\coordinate (i5)  at (-9.38396,  5.5);
\coordinate (k2)  at ( 4.07504,  8.23715);
\coordinate (k3)  at ( 3.75903, -0.92707);
\coordinate (k4)  at (-3.75903, -0.92707);
\coordinate (k5)  at (-4.07504,  8.23715);
\coordinate (l23) at ( 5.84468,  0.74777);
\coordinate (l24) at ( 2.58980,  1.50619);
\coordinate (l25) at ( 0,        7.16502);
\coordinate (l34) at ( 0,       -4.37155);
\coordinate (l35) at (-2.58980,  1.50619);
\coordinate (l45) at (-5.84468,  0.74777);
\coordinate (x)   at ( 0,        4);

\coordinate (SA) at (-2.52660, 10.00679);
\coordinate (SB) at (-3.09542,  4.44506);
\coordinate (SC) at ( 0,        2);
\coordinate (SD) at ( 3.09542,  4.44506);
\coordinate (SE) at ( 2.52660, 10.00679);
\coordinate (B2) at ( 6.22389,  4.22385);
\coordinate (B3) at ( 3.69583, -3.17072);
\coordinate (B4) at (-3.69583, -3.17072);
\coordinate (B5) at (-6.22389,  4.22385);

\draw[loosely dashed] (i1) edge (SA) edge (SE) edge (0,14.65210);
\foreach \n in {2,...,5}
    \draw[loosely dashed] (B\n) -- (i\n);

\draw (SA) edge (k5) edge (l25) edge (x);
\draw (SB) edge (k5) edge (k4) edge (l45) edge (l35) edge (x);
\draw (SC) edge (k4) edge (k3) edge (l35) edge (l34) edge (l24) edge (x);
\draw (SD) edge (k3) edge (k2) edge (l24) edge (l23) edge (x);
\draw (SE) edge (k2) edge (l25) edge (x);
\draw (B2) edge (k2) edge (l23) edge (l24) edge (l25);
\draw (B3) edge (k3) edge (l23) edge (l34) edge (l35);
\draw (B4) edge (k4) edge (l24) edge (l34) edge (l45);
\draw (B5) edge (k5) edge (l25) edge (l35) edge (l45);

\foreach \n in {1,...,5}
    \draw[fill=white] (i\n) circle (3.5mm) node {\Large $i_\n$};
\foreach \n in {2,...,5}
    \draw[fill=white] (k\n) circle (3.5mm) node {\Large $k_\n$};
\foreach \n in {23,24,25,34,35,45}
    \draw[fill=white] (l\n) circle (3.5mm) node {\Large $\ell_{\n}$};
\draw[fill=white] (x) circle (3.5mm) node {\Large $x$};

\foreach \n in {A,B,C,D,E}
    \draw[line width=2pt, fill=green!15] (S\n) circle (7.5mm) node {$S_\n$};
\foreach \n in {2,...,5}
    \draw[line width=2pt, fill=blue!15] (B\n) circle (7.5mm) node {$B_\n$};
\end{tikzpicture}}
  \caption{Index dependencies of the vertex in \Cref{eq:network}. The large
    circles represent Wigner tensors (green) and boosters (blue). Each small
    circle connects the tensors that share an index. Dashed lines indicate the
    five boundary intertwiners.}
  \label{fig:tensor-network}
\end{figure}

In a matrix product, the summed index connects two matrices. In
\Cref{fig:tensor-network}, every summed index connects at least three tensors.
Such a connection is called a \emph{hyperedge}. For example, $k_5$ occurs in
$S_A$, $S_B$ and $B_5$. Multiplying any two of them leaves $k_5$ as an index
of the product, since we still need it to select the corresponding entry of
the third tensor.

To see how this affects the cost of the contraction, consider three tensors
sharing an index $r$. Their \emph{ternary contraction} over $r$ is
\begin{equation}
  T(a,b,c)=\sum_r U(a,r)V(b,r)W(c,r).
  \label{eq:ternary-contraction}
\end{equation}
One possibility is to \emph{fuse} the multiplication and the sum. For each
output entry we read the three inputs at the same $r$, multiply them and
immediately add the result to the running sum. This avoids writing and reading
an intermediate tensor. Evaluating each output entry independently, however,
repeats the multiplication $U(a,r)V(b,r)$ for every $c$.

Alternatively, we can store the partial product
\begin{equation}
  P(a,b,r)=(U\odot V)(a,b,r)=U(a,r)V(b,r).
  \label{eq:matched-product}
\end{equation}
Here $\odot$ matches the shared indices of two tensors and retains all their
indices without summation. If $c$ takes $m$ values, the direct evaluation uses
$2m$ multiplications at fixed $(a,b,r)$. Storing $P$ requires one
multiplication to form the entry and $m$ more to combine it with $W$. This
saves $m-1$ multiplications, at the cost of storing and retrieving $P$.

Once $P$ is available, we can carry out the remaining sum by matrix
multiplication. We group $a$ and $b$ into a single row index $\mu=(a,b)$ and
write
\[
  T_{\mu c}=\sum_r P_{\mu r}W_{cr}.
\]
This \emph{index fusion} groups entries without changing their number or the
arithmetic count. If the entries already have the required order in memory, we
can read the tensor directly as a matrix. Otherwise, rearranging the entries
can incur additional memory traffic.

A \emph{contraction tree} records the order of these operations. Its leaves
are the input tensors, and each internal node combines the results of its
children.

We initially explored paths generated by \texttt{cotengra}~\cite{Gray2021} for
CPU execution with TBLIS~\cite{Matthews2018}, and by
cuTensorNet~\cite{CuTensorNet} for the GPU. Both optimizers produced
\emph{binary} trees, with two inputs per node. TBLIS likewise provides
two-input tensor multiplication. These trees accommodate hyperedges by
retaining the shared index $r$ in the first product, as in
\Cref{eq:matched-product}. They cannot represent the fused sum in
\Cref{eq:ternary-contraction} as a single node.

Because all eleven summed indices are hyperedges, we designed our own trees to
allow both binary and ternary nodes. Consider again the sum over $k_5$. For a
single vertex component the CPU stores $S_A\odot B_5$ and reuses it for every
$k_4$, since only $S_B$ depends on $k_4$ in this contraction. For the full
tensor, the same intermediate would acquire an additional index $i_5$ from
$B_5$. Here the CPU fuses the three-input product and the sum over $k_5$,
visiting only the values allowed by all three tensors.

We expect this freedom to choose between fusion and reuse to give a better
balance between arithmetic and memory traffic than the binary paths we
explored. Finding a tree of minimum arithmetic cost is NP-hard in
general~\cite{Xu2023Contraction}. We have not established global optimality
for the vertex.

A separate choice concerns how much of the network to hold in memory at once.
Fixing one index selects a \emph{slice} of each tensor carrying that index,
just as fixing the row index of a matrix selects one row. At finite $\Dl$ we
can evaluate the network independently for each value of a summed index and
add the contributions. For the recoupling spin $x$ this gives
\begin{equation}
  A_{\bm i}(\Dl)=\sum_x A_{\bm i}^{[x]}(\Dl),
  \qquad
  A_{\bm i}^{[x]}(\Dl)
  =\sum_{\bm\ell,\bm k}
  S_A S_B S_C S_D S_E\,B_2 B_3 B_4 B_5 .
  \label{eq:vertex-slicing}
\end{equation}
The inner sum runs over the assignments compatible with $x$. Square brackets
in a superscript indicate the indices held fixed.

Slicing leaves the number of summands unchanged. Processing one slice at a
time limits temporary storage, and independent slices can also run in
parallel. The choice of index matters because slicing can introduce redundant
work. For instance, $S_A$, $S_B$ and $B_5$ are all independent of $\ell_{23}$.
If we sliced over $\ell_{23}$, we would repeat the same sum over $k_5$ in each
slice unless we stored its result for reuse.

The spin $x$ is particularly convenient in this respect. It occurs in all five
Wigner tensors, so fixing it removes one index from each of them and allows us
to restrict the remaining ranges by the triangle inequalities. The four
booster blocks are independent of $x$ and can be reused across all slices. We
therefore take $x$ as the outer sum in the contraction trees below.

\subsection{Fixed intertwiners and the two outer reductions}
\label{sec:contract-fixed}

For a single component we fix the five boundary intertwiners $\bm i$ and work
within one slice of \Cref{eq:vertex-slicing}. We suppress $x$ in the arguments
of the intermediate tensors.

\begin{figure}[htbp]
  \centering
  \resizebox{0.67\linewidth}{!}{\begin{tikzpicture}[
    line cap=round, line join=round, >=Stealth,
    every node/.style={font=\Huge},
    tensor/.style={circle, draw, line width=2pt, minimum size=2.8cm, inner sep=0pt},
    wigner/.style={tensor, fill=green!15},
    booster/.style={tensor, fill=blue!15},
    intermediate/.style={tensor, fill=black!15},
    sum box/.style={draw, rounded corners=3mm, line width=2pt, fill=white,
                    minimum width=4cm, minimum height=2cm, inner sep=0pt}
]
    \draw[rounded corners=1cm, line width=1pt, loosely dashed, gray, fill=gray!10]
        (-12,-2) rectangle (12,14);
    \draw[rounded corners=1cm, line width=1pt] (-16,-2.5) rectangle (16,26);
    \node[anchor=west, fill=white, inner xsep=4pt] at (-12,26)
        {\textbf{Shared outer slice:} $x$};
    \node at (0,13) {\textbf{Central Block}};
    \node at (0,12) {$\bm q=(\ell_{24},\ell_{34},\ell_{35})$};

    \node[wigner]       (SA)     at (-14,24) {$S_A$};
    \node[booster]      (B5)     at (-10,24) {$B_5$};
    \node[wigner]       (SB)     at ( -6,24) {$S_B$};
    \node[wigner]       (SD)     at (  6,24) {$S_D$};
    \node[booster]      (B2)     at ( 10,24) {$B_2$};
    \node[wigner]       (SE)     at ( 14,24) {$S_E$};

    \node[sum box]      (sumK5)  at (-10,20) {$\sum_{k_5}$};
    \node[sum box]      (sumK2)  at ( 10,20) {$\sum_{k_2}$};
    \node[intermediate] (T1)     at (-10,16) {$T_1$};
    \node[booster]      (B4)     at ( -2,16) {$B_4$};
    \node[booster]      (B3)     at (  2,16) {$B_3$};
    \node[intermediate] (T2)     at ( 10,16) {$T_2$};

    \node[sum box]      (sumL45) at ( -6,12) {$\sum_{\ell_{45}}$};
    \node[sum box]      (sumL23) at (  6,12) {$\sum_{\ell_{23}}$};
    \node[intermediate] (L)      at ( -6, 8) {$L^{[\bm q]}$};
    \node[wigner]       (C)      at (  0, 8) {$\mathsf C^{[\bm q]}$};
    \node[intermediate] (R)      at (  6, 8) {$R^{[\bm q]}$};
    \node[sum box]      (sumKKL) at (  0, 4) {$\sum_{k_3,k_4,\ell_{25}}$};
    \node[intermediate] (z)      at (  0, 0) {$z^{[\bm q]}/\mathsf Z^{[\bm q]}$};
    \node[sum box]      (sumQ)   at (  0,-4) {$\sum_{x,\bm q}$};
    \node[tensor]       (A)      at (  0,-8) {$A/\mathsf A^{[i_1]}$};

    \foreach \source/\target in {
        SA/sumK5, B5/sumK5, SB/sumK5, sumK5/T1,
        SD/sumK2, B2/sumK2, SE/sumK2, sumK2/T2,
        T1/sumL45, B4/sumL45, sumL45/L,
        T2/sumL23, B3/sumL23, sumL23/R,
        L/sumKKL, C/sumKKL, R/sumKKL, sumKKL/z, z/sumQ, sumQ/A}
        \draw[->, line width=2pt] (\source) -- (\target);
\end{tikzpicture}}
  \caption{Contraction tree for fixed and open intertwiner indices. Each
    central block $\bm q$ reuses $T_1$ and $T_2$ and contributes a scalar $z$
    for one component or a matrix $\mathsf Z$ for the output slice at fixed
    $i_1$.}
  \label{fig:contraction-general}
  \label{fig:contraction-single}
\end{figure}
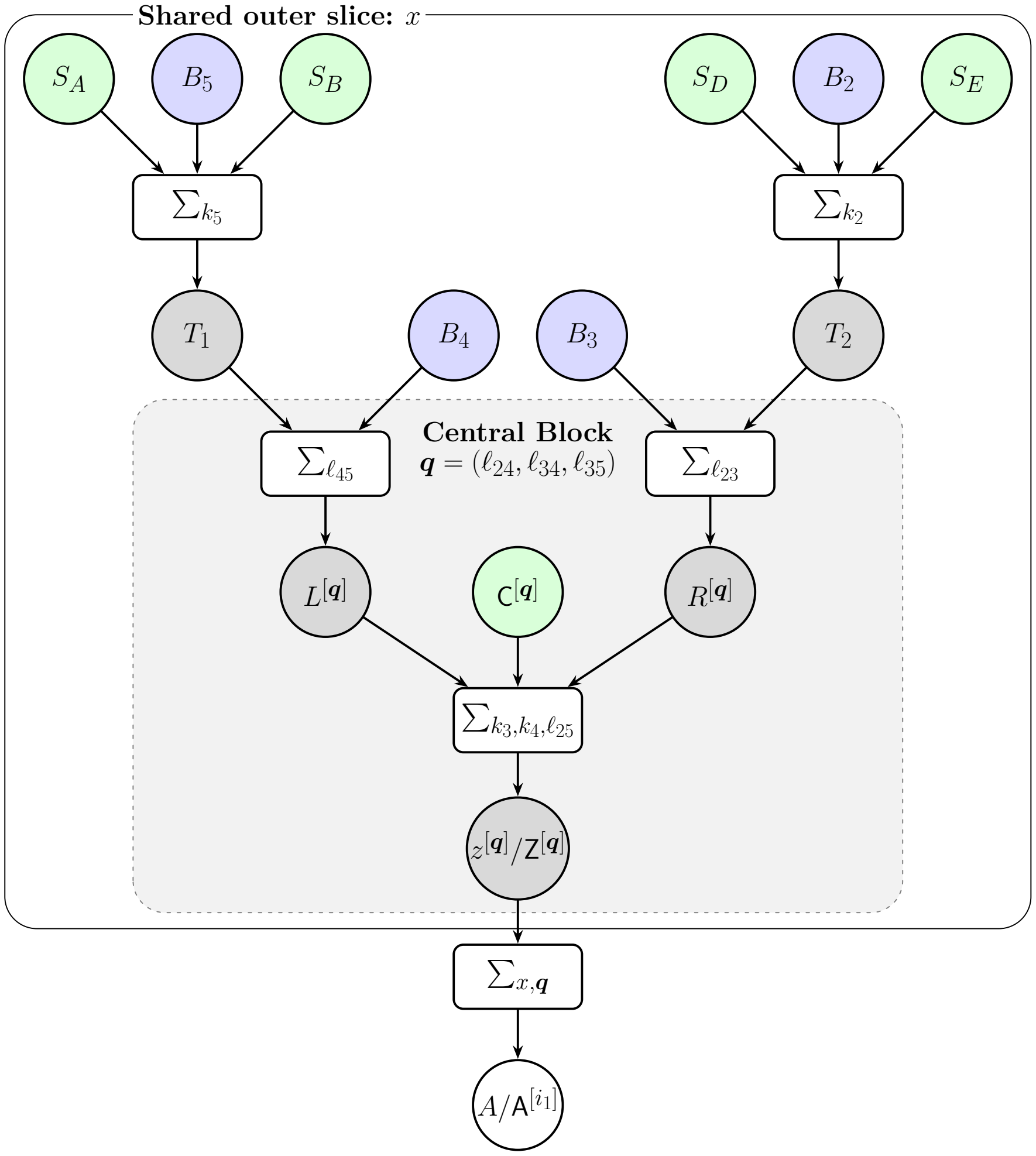

We present the dedicated contraction tree in \Cref{fig:contraction-general}.
The two outer branches begin with independent ternary contractions. On the
left, summing over $k_5$ gives a vector in $k_4$ for each choice of
$(\ell_{35},\ell_{45},\ell_{25})$,
\begin{equation}
  \begin{split}
    T_1(k_4,\ell_{35},\ell_{45},\ell_{25})
    ={}&\sum_{k_5}
    S_A(x,i_1,k_5,\ell_{25})\,
    S_B(x,k_5,k_4,\ell_{35},\ell_{45})\\
    &\times B_5(i_5,k_5,\ell_{25},\ell_{35},\ell_{45}).
  \end{split}
  \label{eq:fixed-T1}
\end{equation}
On the right, summing over $k_2$ gives a vector in $k_3$,
\begin{equation}
  \begin{split}
    T_2(k_3,\ell_{23},\ell_{24},\ell_{25})
    ={}&\sum_{k_2}
    S_D(x,k_3,k_2,\ell_{23},\ell_{24})\,
    S_E(x,i_1,k_2,\ell_{25})\\
    &\times B_2(i_2,k_2,\ell_{23},\ell_{24},\ell_{25}).
  \end{split}
  \label{eq:fixed-T2}
\end{equation}

The reuse illustrated above for the booster at tetrahedron~5 extends to the
whole left branch. Neither $S_A$ nor $S_B$ depends on
$(\ell_{23},\ell_{24},\ell_{34})$, so we can reuse the vector $T_1$ for every
choice of these three spins. Similarly, $T_2$ is independent of
$(\ell_{34},\ell_{35},\ell_{45})$.

To evaluate \Cref{eq:fixed-T1}, we form the partial product of
\Cref{eq:matched-product} at fixed $\bm s_5=(\ell_{35},\ell_{45})$ and then
apply $S_B$,
\begin{align}
  P_5^{[\bm s_5]}(k_5,\ell_{25})
  &= S_A(x,i_1,k_5,\ell_{25})
     B_5(i_5,k_5,\ell_{25},\ell_{35},\ell_{45}),
  \label{eq:fixed-P5}\\
  T_1^{[\bm s_5]}(k_4,\ell_{25})
  &= \sum_{k_5}S_B(x,k_5,k_4,\ell_{35},\ell_{45})
     P_5^{[\bm s_5]}(k_5,\ell_{25}).
  \label{eq:fixed-T1-from-P5}
\end{align}
The second line is a matrix multiplication with one column for each
$\ell_{25}$. Writing $n_a$ for the number of values of an index $a$ in the
current calculation, the intermediate matrix $P_5$ has only
$n_{k_5}n_{\ell_{25}}$ entries. On the other branch, forming
$P_2=S_E\odot B_2$ at fixed $(\ell_{23},\ell_{24})$ serves every $k_3$.

Three tensors remain to be included, namely $B_4$, $B_3$ and $S_C$. The last
one links the two branches. Fixing its three virtual-spins
$\bm q=(\ell_{24},\ell_{34},\ell_{35})$ selects the real matrix
\begin{equation}
  \mathsf C^{[\bm q]}(k_3,k_4)
  = S_C(x,k_3,k_4,\ell_{24},\ell_{34},\ell_{35}).
  \label{eq:Cblock}
\end{equation}
Of the remaining virtual-spins, $\ell_{45}$ now occurs only in $T_1$ and
$B_4$, and $\ell_{23}$ only in $T_2$ and $B_3$. We can therefore sum each of
them on its own branch before applying the central matrix. Denoting the
resulting left and right arrays by $L$ and $R$, we have
\begin{align}
  L^{[\bm q]}(k_4,\ell_{25})
  &=\sum_{\ell_{45}}
  B_4(i_4,k_4,\ell_{45},\ell_{24},\ell_{34})
  T_1(k_4,\ell_{35},\ell_{45},\ell_{25}),
  \label{eq:fixed-L}\\
  R^{[\bm q]}(k_3,\ell_{25})
  &=\sum_{\ell_{23}}
  B_3(i_3,k_3,\ell_{34},\ell_{35},\ell_{23})
  T_2(k_3,\ell_{23},\ell_{24},\ell_{25}).
  \label{eq:fixed-R}
\end{align}
The last virtual-spin, $\ell_{25}$, is common to the two branches. For each of
its values we take the corresponding columns of $R$ and $L$ and form their
bilinear product with $\mathsf C$. Summing over the matched columns and then
over $\bm q$ completes the slice,
\begin{align}
  z^{[x,\bm q]}
  &=\sum_{k_3,k_4,\ell_{25}}
  R^{[\bm q]}(k_3,\ell_{25})\,
  \mathsf C^{[\bm q]}(k_3,k_4)\,
  L^{[\bm q]}(k_4,\ell_{25}),
  \label{eq:central-scalar}\\
  A_{\bm i}^{[x]}(\Dl)&=\sum_{\bm q}z^{[x,\bm q]}.
  \label{eq:fixed-accumulation}
\end{align}

The CPU can evaluate \Cref{eq:central-scalar} by first forming either
$\mathsf C L$ or $\mathsf C^T R$. These arrays have $n_{k_3}$ and $n_{k_4}$ rows,
respectively, and the same number of columns. We choose the smaller array and
take a dot product with the opposite branch. For some small
reflection-symmetric blocks the code sums $\ell_{25}$ first.
OpenMP~\cite{DagumMenon1998} first distributes the independent slices of the
two branches among threads. Once $T_1$ and $T_2$ are available, the threads
share the work over the central tuples $\bm q$.

\subsection{Admissible supports and memory}
\label{sec:contraction-supports}

Fixing $x$ can further restrict the virtual-spins and intertwiners. For
instance, $S_A$ and $S_E$ both impose the triangle $(i_1,\ell_{25},x)$, so we
need only the intersection of $\mathcal T(i_1,x)$ with the interval for
$\ell_{25}$ in \Cref{eq:virtual-spin-truncation}.

For the central matrix, the two triangles containing $k_3$ determine its
possible rows, and those containing $k_4$ determine its possible columns.
Reading them from \Cref{tab:sixj} gives
\begin{equation}
  \begin{aligned}
    \mathcal K_3(x,\bm q)
    &=
    \mathcal T(x,\ell_{24})
    \cap\mathcal T(\ell_{34},\ell_{35}),\\
    \mathcal K_4(x,\bm q)
    &=
    \mathcal T(x,\ell_{35})
    \cap\mathcal T(\ell_{24},\ell_{34}).
  \end{aligned}
  \label{eq:central-supports}
\end{equation}
At $x=0$, for instance, the first interval in each intersection reduces to a
single spin. This forces $k_3=\ell_{24}$ and $k_4=\ell_{35}$, so the central
matrix has at most one entry. Other tensors can restrict the ranges further.
We store each allowed interval or rectangle densely, together with its
starting indices. These restrictions follow entirely from selection rules.

A symmetry of the central $6j$ symbol saves additional storage. Exchanging the
top and bottom entries in its first two columns interchanges $k_3$ and $k_4$
and swaps $\ell_{24}$ and $\ell_{35}$. The bare symbol is invariant. Restoring
the sign in \Cref{eq:weighted} gives
\begin{equation}
  \begin{split}
    &S_C(x,k_3,k_4,\ell_{24},\ell_{34},\ell_{35})=
    (-1)^{k_4-k_3+\ell_{24}-\ell_{35}}
    S_C(x,k_4,k_3,\ell_{35},\ell_{34},\ell_{24}).
  \end{split}
  \label{eq:sjC-weighted-symmetry}
\end{equation}
When both blocks are needed, we store one and recover the other by
transposition and the indicated sign. This identity holds for arbitrary
boundary spins.

At fixed boundary spins, increasing $\Dl$ leaves the size of the final vertex
tensor unchanged. The memory needed to construct it can nevertheless grow
rapidly. For example, storing the central Wigner tensor $S_C$ over its full
rectangular ranges in double precision requires
\[
  8\,n_x n_{k_3}n_{k_4}(\Dl+1)^3\quad\text{bytes}.
\]
Each of the three virtual-spins in $\bm q$ contributes a factor of $\Dl+1$.
The ranges of $x$, $k_3$ and $k_4$ can also grow with $\Dl$.

To reduce memory use, \nextfoam~\cite{Gozzini2021} can divide the full tensor
into batches of $i_1$. Smaller batches reduce the size of the intermediate
$15j$ tensors and can narrow the range of $x$. Each batch still requires the
full central Wigner table over that range, together with temporary arrays for
each worker thread. Even a single batch can therefore exhaust the available
RAM and cause the calculation to fail, although the output itself fits easily
in memory. We encountered this limit on our $64\,\mathrm{GB}$ workstation
(\Cref{sec:benchmark-performance}).

In \foam, the memory budget can be set by the user or determined
automatically. After accounting for the inputs, output and temporary arrays,
the planner chooses how many values of $x$ to process at once. For example,
processing one $x$ slice at a time removes the factor $n_x$ from the storage
estimate for $S_C$. If a single slice is still too large for the evaluation of
one vertex component, the planner can split it into smaller blocks of $\bm q$.
For the full tensor, the CPU can also process boundary intertwiners in
batches, generate the corresponding booster blocks on demand and write the
result to disk as it is computed.

This allows us to evaluate a vertex even when the intermediate tensors would
exceed RAM. Only the smallest supported block, the data kept in memory across
blocks and the associated workspace need to fit at once. Smaller blocks can
increase data transfers and force us to repeat some contractions, but they
preserve every term at the requested truncation $\Dl$.

\subsection{Full vertex tensors}
\label{sec:contract-full}

Suppose we want all components $A_{i_1i_2i_3i_4i_5}(\Dl)$. Evaluating the
preceding contraction separately for each component would repeat $T_1$
whenever $i_2$, $i_3$ or $i_4$ changes. Of the five boundary indices, only
$i_1$ and $i_5$ occur on this branch. Similarly, $T_2$ depends only on $i_1$
and $i_2$.

For a fixed $i_1$, we therefore retain $i_5$ in $T_1$ and $i_2$ in $T_2$.
Attaching $B_4$ brings in $i_4$ on the left, and attaching $B_3$ brings in
$i_3$ on the right. Grouping the boundary indices into $\alpha=(i_2,i_3)$ and
$\beta=(i_4,i_5)$, we obtain a matrix for each value of $\ell_{25}$ on each
branch,
\[
  R_{\ell_{25}}^{[\bm q]}(k_3,\alpha),
  \qquad
  L_{\ell_{25}}^{[\bm q]}(k_4,\beta).
\]
The central matrix is independent of both $\alpha$ and $\beta$. The bilinear
product of two columns in \Cref{eq:central-scalar} now extends to all pairs of
columns through a matrix product,
\begin{equation}
  \mathsf Z^{[x,\bm q]}
  =\sum_{\ell_{25}}
  \bigl(R_{\ell_{25}}^{[\bm q]}\bigr)^T
  \mathsf C^{[\bm q]}
  L_{\ell_{25}}^{[\bm q]}.
  \label{eq:full-central}
\end{equation}
The row $\alpha$ and column $\beta$ of the result identify a single vertex
component. Summing over $\bm q$ and $x$ gives the complete output slice at
fixed $i_1$,
\begin{equation}
  \begin{aligned}
    \mathsf A^{[i_1]}(\alpha,\beta)
    &=A_{i_1i_2i_3i_4i_5}(\Dl),\\
    \mathsf A^{[i_1]}
    &=\sum_x\sum_{\bm q}\mathsf Z^{[x,\bm q]}.
  \end{aligned}
  \label{eq:full-accumulation}
\end{equation}

On the CPU we first form $D_R=\mathsf C^T R$. A row of $D_R$ and the
corresponding row of $L$ carry the same labels $(x,\bm q,\ell_{25},k_4)$.
Their outer product contributes to every entry of $\mathsf A^{[i_1]}$. We
stack a batch of matching rows into two matrices. Multiplying the transpose of
the first by the second adds all these outer products at once, with the batch
size limiting the temporary storage.

On the GPU we can also share products between different values of $i_1$. In
the first branch, for example, $P_5=S_A\odot B_5$ depends on $i_1$ through
$S_A$. Multiplying $S_B$ by $B_5$ first gives a larger array, since it carries
$k_4$, but the entire batch of $i_1$ values can use it. Applying the same
argument to the other branch gives $W_1=S_B\odot B_5$ and $W_2=S_D\odot B_2$.
We form these products as we generate the Wigner entries on the device, then
use cuTENSOR~\cite{cuTENSOR} to evaluate
\begin{equation}
  T_1=\sum_{k_5}\bigl(S_A\odot W_1\bigr),
  \qquad
  T_2=\sum_{k_2}\bigl(W_2\odot S_E\bigr).
  \label{eq:gpu-initial-reductions}
\end{equation}

The dimensions of the output now enter the choice of how to associate the
three matrices in \Cref{eq:full-central}. Applying $\mathsf C$ to $L$ first
requires one matrix product with $n_\beta$ columns, followed by multiplication
by $R^T$. Starting with $\mathsf C^T R$ involves $n_\alpha$ columns. Counting
a multiplication and an addition as two operations, the respective costs
including the final product are
\begin{equation}
  \begin{aligned}
    F_L&\simeq
    2n_{\ell_{25}}n_{k_3}
    \bigl(n_{k_4}n_\beta+n_\alpha n_\beta\bigr),\\
    F_R&\simeq
    2n_{\ell_{25}}n_{k_4}
    \bigl(n_{k_3}n_\alpha+n_\alpha n_\beta\bigr).
  \end{aligned}
  \label{eq:association-cost}
\end{equation}
For each block the GPU chooses the smaller estimate and uses batched cuBLAS
products to update the output. With several GPUs, we assign disjoint ranges of
$i_1$ to the devices. Each returns complete slices of the output tensor.

A further reduction is possible for reflection-symmetric data. The node
permutation $(2\,5)(3\,4)$ exchanges $\ell_{24}\leftrightarrow\ell_{35}$ and
$\ell_{23}\leftrightarrow\ell_{45}$, leaving $\ell_{25}$ and $\ell_{34}$
fixed. It reverses the order of $(i_2,i_3,i_4,i_5)$. When the boundary spins,
pairings and phases admit this reflection, one contraction supplies both
contributions. For general boundary data only the local symmetry in
\Cref{eq:sjC-weighted-symmetry} is guaranteed.

\subsection{Direct coherent amplitudes}
\label{sec:contract-coherent}

For a single coherent amplitude, every output index of the full tensor is
ultimately summed against a vector $C_a$. Consider $i_2$ in \Cref{eq:network}.
It occurs only in $B_2$, so we can perform the sum over $i_2$ as soon as this
booster is available. At fixed virtual-spins this replaces a matrix in
$(i_2,k_2)$ by a single complex vector in $k_2$. The same argument applies at
tetrahedra~3, 4 and~5, giving
\begin{equation}
  \widetilde B_a(k_a,\bm\ell_a)
  =\sum_{i_a}C_a(i_a) B_a(i_a,k_a,\bm\ell_a),
  \qquad a=2,\ldots,5.
  \label{eq:Bprojection}
\end{equation}
We derived \Cref{eq:Bprojection} independently of Asante and
Steinhaus~\cite{Asante:2024eft}, who published the same projection during the
development of \foam. We perform the projection during booster assembly and
retain only the complex vectors. All dimension factors are already included in
\Cref{eq:weighted}, and the coefficients enter without conjugation as in
\Cref{eq:coherent}.

The remaining index $i_1$ occurs in \emph{both} $S_A$ and $S_E$. The same
value of $i_1$ must appear in their product. Projecting the two symbols
separately would introduce two independent sums. The CPU keeps the two
branches separate until the central contraction, carrying $i_1$ along both
branches. The GPU brings the two symbols together at the outset and sums over
$i_1$ first.

\subsubsection{Keeping the two branches separate on the CPU}

For each $i_1$, replacing $B_a$ by $\widetilde B_a$ in
\Cref{eq:fixed-T1,eq:fixed-T2,eq:fixed-L,eq:fixed-R} gives a complex
contribution $\widetilde z^{[x,\bm q]}(i_1)$ in \Cref{eq:central-scalar}.
Summing these contributions leaves a vector $g$ at the gauge-fixed
tetrahedron. Its contraction with the last boundary vector gives the
amplitude,
\begin{equation}
  g_{i_1}=\sum_{x,\bm q}\widetilde z^{[x,\bm q]}(i_1),
  \qquad A_{\mathrm{coh}}(\Dl)=\sum_{i_1} C_1(i_1)g_{i_1}.
  \label{eq:coherent-cpu-tree}
\end{equation}
At fixed $x$ the real tensors $S_B$, $S_C$ and $S_D$ and their admissible
ranges are common to a batch of $i_1$ values. Each member of the batch has its
own $T_1$ and $T_2$, since $S_A$ and $S_E$ still depend on $i_1$. The reuse
across virtual-spins in \Cref{sec:contract-fixed} applies to each member
separately.

\begin{figure}[tbp]
  \centering
  \resizebox{0.48\linewidth}{!}{\begin{tikzpicture}[
    line cap=round, line join=round, >=Stealth,
    every node/.style={font=\Huge},
    tensor/.style={circle, draw, line width=2pt, minimum size=2.8cm, inner sep=0pt},
    wigner/.style={tensor, fill=green!15},
    booster/.style={tensor, fill=blue!15},
    intermediate/.style={tensor, fill=black!15},
    sum box/.style={draw, rounded corners=3mm, line width=2pt, fill=white,
                    minimum width=4cm, minimum height=2cm, inner sep=0pt}
]
    \draw[rounded corners=1cm, line width=1pt] (-15,-3) rectangle (15,42);
    \node[anchor=west, fill=white, inner xsep=4pt] at (-12,42)
        {\textbf{Shared outer slice:} $x$};
    \foreach \halfwidth/\bottom/\top/\spin in {14.5/-2.5/34/24, 14/-2/18.5/34} {
        \path[rounded corners=1cm, fill=gray, fill opacity=.12]
            (-\halfwidth,\bottom) rectangle (\halfwidth,\top);
        \node[inner xsep=4pt] (label) at (0,\top) {Slice $[\ell_{\spin}]$};
        \draw[rounded corners=1cm, line width=1pt, loosely dashed, gray]
            (label.east) -- (\halfwidth,\top) -- (\halfwidth,\bottom)
            -- (-\halfwidth,\bottom) -- (-\halfwidth,\top) -- (label.west);
    }

    \node[wigner]       (SA)     at (-10,40) {$S_A$};
    \node[tensor]       (C1)     at ( -6,40) {$C_1$};
    \node[wigner]       (SE)     at ( -2,40) {$S_E$};
    \node[wigner]       (SD)     at (  2,40) {$S_D$};
    \node[booster]      (B2)     at ( 10,40) {$\widetilde{B}_2$};
    \node[sum box]      (sumI1)  at ( -6,36) {$\sum_{i_1}$};
    \node[sum box]      (had)    at (  6,36) {\scalebox{2}{$\odot$}};

    \node[intermediate] (K)      at ( -6,32) {$K$};
    \node[intermediate] (X1)     at (  6,32) {$X_1^{[\ell_{24}]}$};
    \node[sum box]      (sumK2)  at (  0,28) {$\sum_{k_2}$};
    \node[intermediate] (X2)     at (  0,24) {$X_2^{[\ell_{24}]}$};
    \node[booster]      (B3)     at (  8,24) {$\widetilde{B}_3$};
    \node[sum box]      (sumL23) at (  4,20) {$\sum_{\ell_{23}}$};

    \node[wigner]       (SC)     at ( -4,16) {$S_C$};
    \node[intermediate] (X3)     at (  4,16) {$X_3^{[\ell_{24},\ell_{34}]}$};
    \node[sum box]      (sumK3)  at (  0,12) {$\sum_{k_3}$};
    \node[booster]      (B4)     at (-12, 8) {$\widetilde{B}_4$};
    \node[booster]      (B5)     at ( -6, 8) {$\widetilde{B}_5$};
    \node[intermediate] (X4)     at (  0, 8) {$X_4^{[\ell_{24},\ell_{34}]}$};
    \node[wigner]       (SB)     at (  6, 8) {$S_B$};
    \node[sum box]      (sumF)   at (  0, 4)
        {\;$\sum_{k_4,k_5,\ell_{25},\ell_{35},\ell_{45}}$\;};
    \node[intermediate] (W)      at (  0, 0) {$W^{[\ell_{24},\ell_{34}]}$};
    \node[sum box]      (sumS)   at (0,-4.5) {$\sum_{x,\ell_{24},\ell_{34}}$};
    \node[tensor]       (A)      at (0,-8.5) {$A_{\text{coh}}$};

    \foreach \source/\target in {
        SA/sumI1, C1/sumI1, SE/sumI1, sumI1/K, SD/had, B2/had, had/X1,
        K/sumK2, X1/sumK2, sumK2/X2, X2/sumL23, B3/sumL23, sumL23/X3,
        X3/sumK3, SC/sumK3, sumK3/X4,
        B4/sumF, B5/sumF, X4/sumF, SB/sumF, sumF/W, W/sumS, sumS/A}
        \draw[->, line width=2pt] (\source) -- (\target);
\end{tikzpicture}}
  \caption{Coherent amplitude on the GPU at fixed $x$. The sum over $i_1$
    gives $K$ once for all $\ell_{24}$, and the sum over $k_2$ gives $X_2$
    once for all $\ell_{34}$ at fixed $\ell_{24}$. The final scalar
    $W^{[\ell_{24},\ell_{34}]}$ denotes $W_x(\ell_{24},\ell_{34})$ in
    \Cref{eq:GPUtail}.}
  \label{fig:contraction-coherent-gpu}
\end{figure}
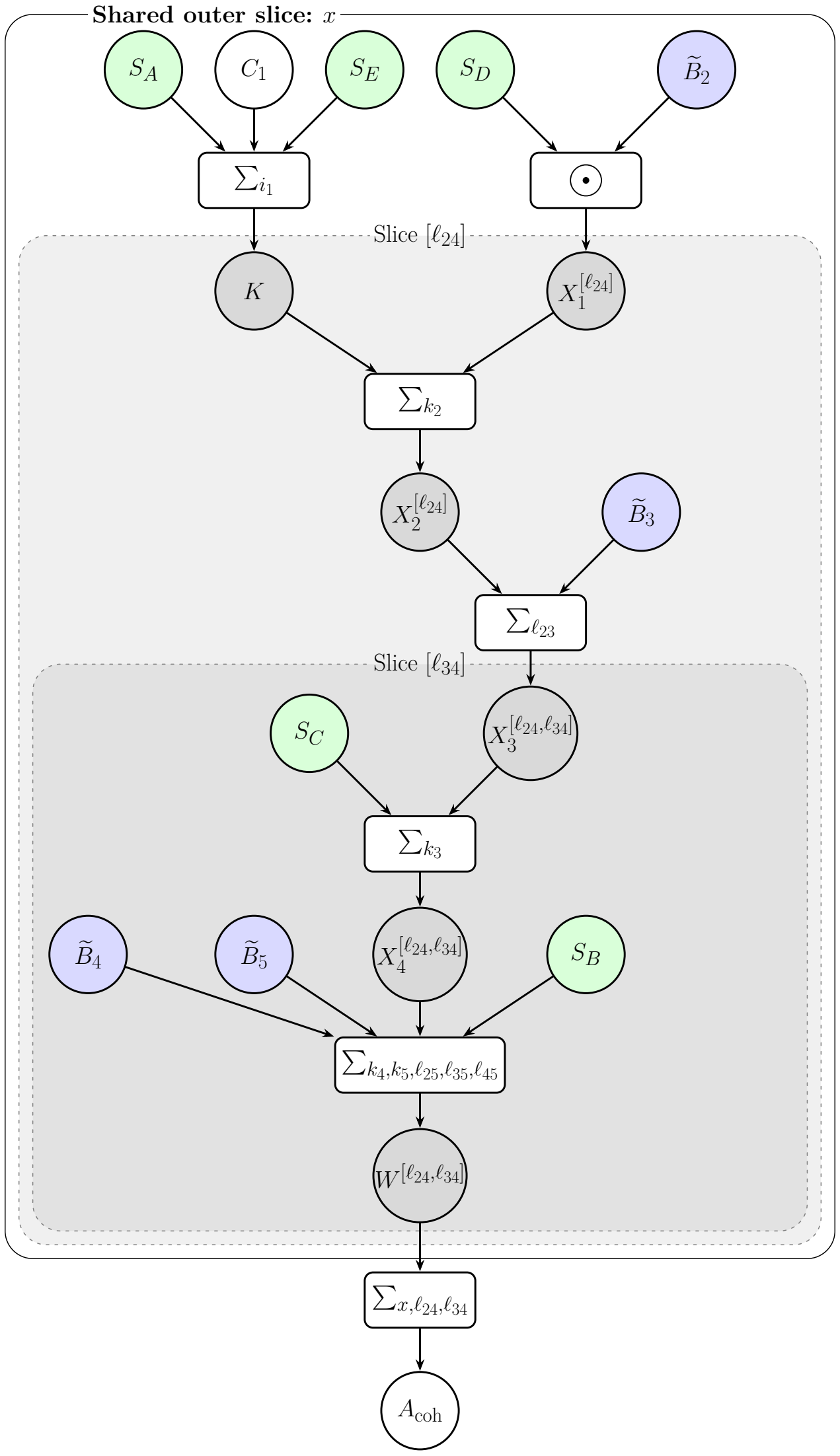

\subsubsection{Summing the last boundary index first on the GPU}

At fixed $x$, we contract $C_1$ directly with the two Wigner tensors that
carry $i_1$,
\begin{equation}
  K(k_5,k_2,\ell_{25})
  =\sum_{i_1}C_1(i_1)
    S_A(x,i_1,k_5,\ell_{25})
    S_E(x,i_1,k_2,\ell_{25}).
  \label{eq:GPUK}
\end{equation}
This step couples $k_5$ and $k_2$, which we previously summed on separate
branches. Its advantage is that $K$ depends on only one virtual-spin,
$\ell_{25}$. We reuse it for up to $(\Dl+1)^5$ choices of the other five
spins.

Starting from $K$, we contract the remaining tensors in the order shown in
\Cref{fig:contraction-coherent-gpu}. At fixed $\ell_{24}$ we combine $S_D$
with $\widetilde B_2$ and use $K$ to sum over $k_2$. We then fix $\ell_{34}$
and include the next booster and the central Wigner tensor. With all inputs
restricted to the indicated values, these steps read
\begin{equation}
  \begin{aligned}
    X_1^{[\ell_{24}]} &= S_D\odot\widetilde B_2,
    &X_2^{[\ell_{24}]} &= \sum_{k_2}K\odot X_1^{[\ell_{24}]},\\
    X_3^{[\ell_{24},\ell_{34}]}
    &= \sum_{\ell_{23}} X_2^{[\ell_{24}]}\odot\widetilde B_3,
    &X_4^{[\ell_{24},\ell_{34}]}
    &= \sum_{k_3} S_C\odot X_3^{[\ell_{24},\ell_{34}]} .
  \end{aligned}
  \label{eq:gpu-coherent-chain}
\end{equation}
After the sum over $k_2$, the free indices of $X_2$ are
$(k_5,k_3,\ell_{23},\ell_{25})$. We can thus retain $X_2$ while varying both
$\ell_{34}$ and $\ell_{35}$. Multiplication by $\widetilde B_3$ and summation
over $\ell_{23}$ replace $\ell_{23}$ by $\ell_{35}$ in $X_3$. Applying $S_C$
then replaces $k_3$ by $k_4$. Since $S_C$ is real, the same matrix acts on the
real and imaginary parts of $X_3$.

The final contraction combines four tensors in a single sum,
\begin{equation}
  W_x(\ell_{24},\ell_{34}) =
  \sum_{k_4,k_5,\ell_{25},\ell_{35},\ell_{45}}
  X_4^{[\ell_{24},\ell_{34}]}
  \widetilde B_5 S_B\widetilde B_4 ,
  \qquad
  A_{\mathrm{coh}}(\Dl)=\sum_{x,\ell_{24},\ell_{34}}W_x(\ell_{24},\ell_{34}).
  \label{eq:GPUtail}
\end{equation}
The GPU evaluates this final contraction by fusing the multiplication of the
four tensors with the accumulation of partial sums, avoiding the storage of
the full intermediate product. Subsequent parallel reductions combine these
partial sums. When multiple GPUs are available, independent $x$ slices are
distributed dynamically among them, and the host combines their contributions
in increasing order of $x$.
\subsubsection{Effect of truncating the boundary vector}

On the CPU, $i_1$ is the only boundary index carried along both branches all
the way through the central contraction. Omitting one value of $i_1$ saves the
construction of $T_1$ and $T_2$ and the subsequent contractions for every
admissible $x$. When $C_1$ is concentrated on a narrow range of intertwiners,
restricting the sum to this range can therefore substantially reduce the CPU
time. The GPU sums over $i_1$ in the first step (\Cref{eq:GPUK}), so at fixed
$x$ only the construction of $K$ and its inputs benefits directly.

We call the omission of small coefficients of $C_1$ \emph{pruning}. This
optional approximation can remove nonzero contributions that satisfy all the
triangle restrictions of \Cref{sec:contraction-supports}. For a relative
threshold $\tau$ we discard the labels
\[
  \mathcal P_\tau=\{i:|C_1(i)|<\tau\max_j|C_1(j)|\}.
\]
Setting $\tau=0$ retains every nonzero coefficient.

At fixed $\Dl$, \Cref{eq:coherent-cpu-tree} gives the change in the final
amplitude in exact arithmetic,
\begin{equation}
  A_{\mathrm{coh}}^{(0)}-A_{\mathrm{coh}}^{(\tau)}
  = \sum_{i\in\mathcal P_\tau} C_1(i)g_i .
  \label{eq:pruning-effect}
\end{equation}
A bound on $|C_1(i)|$ alone gives no relative error bound for the amplitude.
The components $g_i$ can vary with $i$, and the terms in the full sum can
nearly cancel~\cite[Sec.~4.2]{Dona2019}. Saving $g$ from an unpruned CPU
calculation lets us evaluate \Cref{eq:pruning-effect} at several thresholds
without repeating the contractions.

\subsection{Computational complexity and comparison with \nextfoam}
\label{sec:contraction-complexity}

With $d=\Dl+1$ values per virtual-spin, there are $d^6$ choices of $\bm\ell$.
For each choice, \nextfoam\ sums over $x$ to form the $15j$ tensor and then
contracts the four boosters~\cite[Sec.~3.1]{Gozzini2021}. In \foam\ we fix $x$
and sum over $\ell_{45}$ and $\ell_{23}$ independently before joining the two
branches.

\Cref{tab:contraction-complexity} compares the two orders in a dense model
with $m$ values for $x$, each $k_a$ and each unfixed $i_a$. We count scalar
multiplications from the prepared $6j$ symbols, boosters and coherent
coefficients to the requested output, including the boundary projections.
Appendix~\ref{app:output-costs} gives the derivation.

\begin{table}[htbp]
  \centering
  \begin{tabular}{@{}lcc@{}}
    \toprule
    Requested output & \nextfoam & \foam\ CPU\\
    \midrule
    One fixed-intertwiner amplitude & $O(m^5d^6)$ & $O(m^3d^4+m^2d^5)$\\
    Full vertex tensor              & $O(m^6d^6)$ & $O(m^7d^4+m^5d^5)$\\
    One coherent amplitude          & $O(m^6d^6)$ & $O(m^4d^4+m^3d^5)$\\
    \bottomrule
  \end{tabular}
  \caption{Leading multiplication counts for CPU vertex assembly in the dense
    model. For one coherent amplitude the reference calculation projects the
    full tensor~\cite[Listing~3]{Gozzini2021}, while \foam\ contracts the
    boundary vectors during assembly.}
  \label{tab:contraction-complexity}
\end{table}
At fixed $m$, the highest power of $d$ falls from six to five for all three
outputs. At fixed $d$, the power of $m$ falls by two for both scalar
amplitudes and rises by one for the full tensor, since each $x$ slice
contributes to every tensor entry.

Even at fixed boundary spins, the ranges of $x$ and $k_a$ can grow with $\Dl$.
In practice, both libraries use triangle inequalities to narrow the sums. The
restrictions apply to each choice of $\bm\ell$ in \nextfoam\ and to each block
within an $x$ slice in \foam\ (\Cref{sec:contraction-supports}). For example,
at $j=10$ and $\Dl=12$, the coherent CPU contraction in \foam\ requires $81\%$
fewer scalar multiplications with these local supports than with the full
index ranges in every block.

\FloatBarrier

\section{Numerical accuracy and performance}
\label{sec:performance}

\subsection{Accuracy at fixed virtual-spin truncation}
\label{sec:benchmark-accuracy}

At a given truncation $\Dl$, we measure the numerical error
$E_{\Dl}=|A_v(\bm j,\bm i;\Dl)-R_{\Dl}|$ against an independent reference $R_{\Dl}$. Both
\foam\ and the reference calculation use the same 64-bit floating-point (FP64)
value of $\gamma$. To put this error in perspective, we compare it with the
change $|R_{\Dl}-R_{\Dl-1}|$ due to the last virtual shell.

\subsubsection{Large spins and high truncation levels}

We first consider $j_{ab}=200$ on all ten links, $i_a=0$ at all five nodes and
$\gamma=1.2$. At $\Dl=50$ we find
\[
  \frac{E_{50}}{|R_{50}|}=
  \begin{cases}
    4.22\times10^{-13} & (\eta=0),\\
    8.68\times10^{-13} & (\eta=1),
  \end{cases}
  \qquad
  \frac{|R_{50}-R_{49}|}{|R_{50}|}\simeq 7.4\times10^{-4}
  \quad\text{for both maps}.
\]
For these boundary data, the last shell contributes about nine orders of
magnitude more than the numerical discrepancy at $\Dl=50$. Its size alone
gives no bound on the sum of the omitted shells.

For this test we computed the reference boosters with MPFR~\cite{Fousse2007}.
Two calculations at 832 and 1088 bits, with different integration radii $R$
and quadrature orders, gave identical tables after rounding once to FP64.
Since $i_1=0$, we evaluated two of the five $6j$ symbols analytically and used
a separate two-sided recurrence for the other three. Both the recurrence and
the contraction used extended precision (64-bit significand), with compensated
outer sums.

We also tested 30 choices of $(j,i_1,i,\gamma)$ with $j_{ab}=j$ and
$i_2=\cdots=i_5=i$ for both simplicity maps in \Cref{eq:ymap}. For each of
these 60 sequences we evaluated every truncation from zero to a prescribed
$\Dl_{\max}$. Examples include $(j,\Dl_{\max})=(200,1),(50,10),(20,14)$ and
$(1,24)$. For these 664 evaluations we constructed the polynomials in
\Cref{eq:coupling-polynomial-factorization} in exact rational arithmetic and
integrated the reference boosters by composite Gauss--Legendre quadrature in
MPFR. We used 128-bit floating-point arithmetic (FP128) for the $6j$ symbols
from WIGXJPF~\cite{Johansson2016} and for the compensated summation of the
vertex.

Across the 664 evaluations, the median relative error was $1.10\times10^{-13}$
and the maximum was $1.27\times10^{-10}$.

\subsubsection{Cancellation near zeros}

\begin{figure}[htbp]
  \centering
  \input{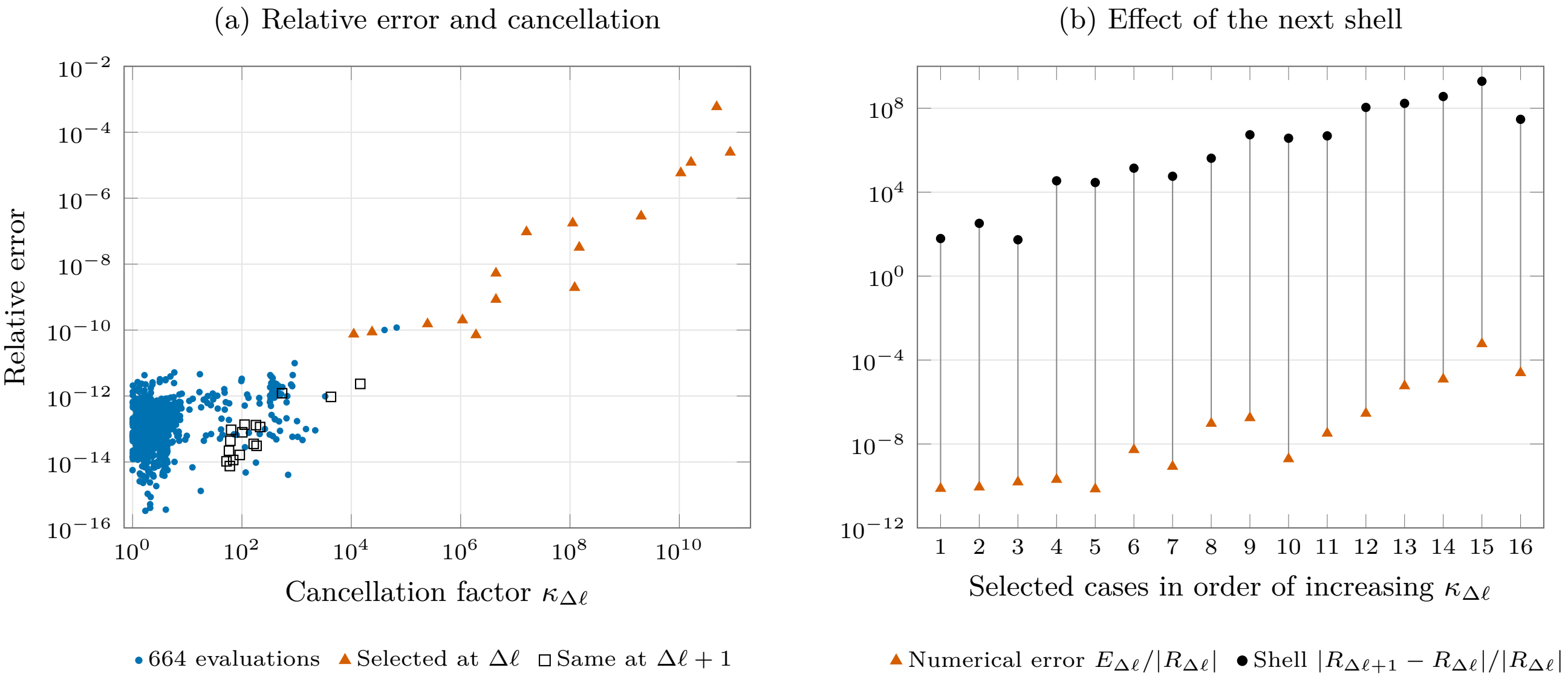}
  \caption{Cancellation in fixed-intertwiner amplitudes. (a) Relative errors
    from the cancellation study for the 664 evaluations and the 16 cases
    selected near zeros, the latter evaluated before and after adding one
    shell. (b) Each line joins the numerical error to the contribution of the
    next shell, both divided by $|R_{\Dl}|$.}
  \label{fig:benchmark-accuracy}
\end{figure}

To study cancellation, we use an earlier evaluation of the same 664 amplitudes
in which we also recorded the sizes of the individual summands
(\Cref{fig:benchmark-accuracy}). At all 604 steps between successive
truncations, $E_{\Dl}$ was less than $1.17\times10^{-9}$ times the magnitude
of the shell just added. Only two amplitudes have relative errors above
$10^{-11}$. They also exhibit the strongest cancellation in the sample. We
measure it by
\begin{equation}
  \kappa_{\Dl} =
  \frac{\sum_{\bm\ell,\bm k,x}|a_{\bm\ell,\bm k,x}|}{|R_{\Dl}|}\qquad(R_{\Dl}\ne0),
  \label{eq:benchmark-conditioning}
\end{equation}
where $a_{\bm\ell,\bm k,x}$ are the individual summands of \Cref{eq:network}.
In these two cases $\kappa_{\Dl}$ exceeds $40\,000$. Relative to the sum of
absolute terms, both errors are below $2.5\times10^{-15}$.

We also tuned $\gamma$ to bring 16 amplitudes close to zero at $\Dl=0$ or $1$.
The largest relative error, $5.91\times10^{-4}$, corresponds to an absolute
error of only $9.87\times10^{-32}$. Adding one shell changes that amplitude by
$3.25\times10^{-19}$, moving it away from the selected zero. In all 16 cases
the error was less than $2.84\times10^{-12}$ times the magnitude of the next
shell.

\subsubsection{Booster functions and recoupling coefficients}

We checked $2\,694$ booster coefficients against MPFR references for boundary
spins up to 100 and lifts up to 32. Cancellation can make a booster much
smaller than its individual contributions. Writing $\widehat B^{\rm
ref}_{ik}=\sum_\nu\int f_\nu(\rho)\,\dd\rho$, we measure their combined
magnitude before cancellation by $L_B=\sum_\nu\int |f_\nu(\rho)|\,\dd\rho$.
For coefficients within $10^{-12}L_B$ of zero we report absolute errors, since
relative errors become misleading or undefined.

\begin{table}[htbp]
  \centering
  \small
  \begin{tabular}{@{}lrlr@{}}
    \toprule
    Quantity & Cases & Error measure & Maximum \\
    \midrule
    Boosters with $|\widehat B^{\rm ref}_{ik}|>10^{-12}L_B$
    & $2\,074$ & Relative & $9.07\times10^{-7}$ \\
    Boosters with $|\widehat B^{\rm ref}_{ik}|\leq10^{-12}L_B$
    & $620$ & Absolute & $2.20\times10^{-18}$ \\
    $6j$ symbols & $13\,749\,057$ & Absolute, weighted by $\sqrt{d_q d_c}$ & $5.30\times10^{-15}$ \\
    Weighted $15j$ symbols & $5\,763$ & Absolute & $2.95\times10^{-17}$ \\
    \bottomrule
  \end{tabular}
  \caption{Component tests. The labels $q,c$ follow \Cref{eq:sixj-sequence}.
    We multiply the $15j$ symbol by $\sqrt{d_{i_1}\prod_{a=2}^5d_{k_a}}$ and
    use WIGXJPF in FP128 for the reference recoupling coefficients.}
  \label{tab:benchmark-stages}
\end{table}

All 27 relative booster errors above $10^{-8}$ occur at $\gamma=10^{-6}$ for
odd total lift, where the coefficients vanish as $\gamma\to0$. Their absolute
errors never exceed $1.67\times10^{-17}$. For $\gamma\geq0.01$ the largest
relative error in the first row of \Cref{tab:benchmark-stages} is
$3.89\times10^{-11}$.

\subsubsection{Full tensors and coherent amplitudes}
\label{sec:output-validation}

We also checked both maps at $\gamma=1.2$, $j_{ab}\leq3/2$ and $\Dl\leq2$
against an independent evaluation of the rapidity
integral~\eqref{eq:booster-rapidity} and direct magnetic sums. The largest
relative Frobenius error across 16 tensors was $4.63\times10^{-14}$. For 46
nonzero coherent amplitudes, the complex error without pruning was at most
$2.08\times10^{-14}$ times the sum of the absolute terms in
\Cref{eq:coherent}. The four other amplitudes vanished exactly, as predicted.
Pruning at $\tau=10^{-8}$ changed the nonzero CPU amplitudes by at most
$1.87\times10^{-10}$ relative to their unpruned values.

We compared CPU and GPU results without pruning at 48 points for regular
Euclidean data, varying $j$ up to 18 at $\Dl=5$ and $\Dl$ up to 12 at $j=10$.
The largest relative difference was $3.57\times10^{-15}$. In four separate
tests designed to produce strong cancellation, the difference reached
$9.39\times10^{-7}$ relative to the CPU amplitude on one or two GPUs, yet
never exceeded $3.90\times10^{-17}$ times the sum of the absolute terms.

\FloatBarrier

\subsection{Performance}
\label{sec:benchmark-performance}

\subsubsection{Workstation benchmarks}

The archived workstation sweeps compare the three outputs of
\Cref{tab:contraction-complexity} using \foam\ and
\nextfoam~\cite{Gozzini2021}. Both libraries ran on an AMD Ryzen~9 9950X3D2
Dual Edition workstation (16 cores, 32 hardware threads, 192\,MB L3 cache),
with 64\,GB DDR5 RAM and an NVIDIA V100 32\,GB GPU. The reference uses all 32
hardware threads on the same machine. We set $\gamma=1.2$ and take all ten
boundary spins equal, $j_{ab}=j$; the fixed-intertwiner runs use the label
$i_a=2j$.

Reported \foam\ times are medians of seven evaluations for fixed-intertwiner
and coherent amplitudes, and three or seven for full tensors. Each evaluation
uses a fresh process and scratch directory; GPU startup warmup is excluded.
The \nextfoam\ fixed-intertwiner and full-tensor records use one or five
repetitions, with incremental booster reuse in the sweep over $\Dl$.

\begin{figure}[htbp]
  \centering
  \begin{tikzpicture}
\begin{groupplot}[benchmark axis,group style={group size=3 by 2,horizontal sep=.045\textwidth,vertical sep=1.9cm},
ymin=0.0008,ymax=150000,ytick={0.001,0.1,10,1000,100000}]

\nextgroupplot[xmode=log,ymode=log,title={(a) Fixed intertwiners},
  xmin=5,xmax=30,
  xtick={5,10,20,30},xticklabels={5,10,20,30},
  xlabel={$j\quad(\Dl=5)$},ylabel={Computation time (s)}]
\addplot[bench next] coordinates {
  (5,1.5162) (5.5,1.9082)
  (6,2.452) (6.5,2.885)
  (7,3.675) (7.5,4.2502)
  (8,5.354) (8.5,6.154)
  (9,7.68) (9.5,8.761)
  (10,11.309) (10.5,12.883)
  (11,15.784) (11.5,17.605)
  (12,21.559) (12.5,24.16)
  (13,29.172) (13.5,32.473)
  (14,38.661) (14.5,42.508)
  (15,51.517) (15.5,56.392)
  (16,66.68) (16.5,72.984)
  (17,86.049) (17.5,93.664)
  (18,108.686) (18.5,116.704)
  (19,135.78) (19.5,145.104)
  (20,166.334) (20.5,179.424)
  (21,207.401) (21.5,222.798)
  (22,253.922) (22.5,272.763)
  (23,313.948) (23.5,334.244)
  (24,380.675) (24.5,401.213)
  (25,451.562) (25.5,480.538)
  (26,537.291) (26.5,565.95)
  (27,632.839) (27.5,662.847)
  (28,741.634) (28.5,794.025)
  (29,873.035) (29.5,929.045)
  (30,1016.412)
};
\addplot[bench cpu] coordinates {
  (5,0.004634328) (5.5,0.003847669)
  (6,0.004451878) (6.5,0.004757977)
  (7,0.005462526) (7.5,0.005759875)
  (8,0.006300264) (8.5,0.006532382)
  (9,0.00741494) (9.5,0.008536017)
  (10,0.008512577) (10.5,0.010597052)
  (11,0.009783574) (11.5,0.010527262)
  (12,0.01115988) (12.5,0.011654969)
  (13,0.012648087) (13.5,0.013272275)
  (14,0.014255512) (14.5,0.015517119)
  (15,0.015810138) (15.5,0.016276327)
  (16,0.019227469) (16.5,0.018327771)
  (17,0.019147789) (17.5,0.019539868)
  (18,0.021550162) (18.5,0.025482422)
  (19,0.024232616) (19.5,0.023998726)
  (20,0.026515389) (20.5,0.026828619)
  (21,0.028982113) (21.5,0.028199215)
  (22,0.032837393) (22.5,0.035903295)
  (23,0.035166137) (23.5,0.034845757)
  (24,0.03766576) (24.5,0.039286355)
  (25,0.041088611) (25.5,0.041850208)
  (26,0.046039678) (26.5,0.062597444)
  (27,0.067314421) (27.5,0.049724178)
  (28,0.05281012) (28.5,0.053067059)
  (29,0.056660549) (29.5,0.056254061)
  (30,0.059901991)
};

\nextgroupplot[xmode=log,ymode=log,title={(b) Full vertex tensor},
  xmin=5,xmax=18,
  xtick={5,10,15,18},xticklabels={5,10,15,18},
  xlabel={$j\quad(\Dl=5)$}]
\addplot[bench next] coordinates {
  (5,6.894) (5.5,9.851)
  (6,22.828) (6.5,46.935)
  (7,88.841) (7.5,138.653)
  (8,213.365) (8.5,294.013)
  (9,402.081) (9.5,526.36)
  (10,702.121) (10.5,867.529)
  (11,1093.891) (11.5,1272.206)
  (12,1599.087) (12.5,1939.824)
  (13,2412.127) (13.5,2977.251)
  (14,3475.814) (14.5,5142.164)
  (15,5093.23) (15.5,5561.64)
  (16,7008.744) (16.5,7951.593)
  (17,9729.704) (17.5,10711.662)
};
\addplot[bench cpu] coordinates {
  (5,0.090721166) (5.5,0.121635828)
  (6,0.204950976) (6.5,0.258428042)
  (7,0.399442035) (7.5,0.623343237)
  (8,0.820935405) (8.5,1.17122003)
  (9,1.511204565) (9.5,1.973173582)
  (10,2.948151608) (10.5,4.059311291)
  (11,5.352087833) (11.5,7.416364336)
  (12,10.038824699) (12.5,12.805418844)
  (13,16.137434251) (13.5,20.790790653)
  (14,24.510331871) (14.5,29.844559036)
  (15,38.5529972) (15.5,53.662103684)
  (16,57.419150335) (16.5,70.743736003)
  (17,82.870675942) (17.5,98.959174317)
};
\addplot[bench gpu] coordinates {
  (5,0.081374279) (5.5,0.116105954)
  (6,0.148921718) (6.5,0.200375525)
  (7,0.253404824) (7.5,0.312195417)
  (8,0.580631202) (8.5,0.756260289)
  (9,0.905485588) (9.5,1.203612894)
  (10,1.440408946) (10.5,1.879489394)
  (11,2.518104661) (11.5,2.88729668)
  (12,4.207804806) (12.5,5.311047101)
  (13,6.556410692) (13.5,8.202552147)
  (14,9.963463393) (14.5,12.304388204)
  (15,15.20116068) (15.5,16.518023527)
  (16,22.986492272) (16.5,27.441011041)
  (17,32.569619198) (17.5,38.199459657)
};

\nextgroupplot[xmode=log,ymode=log,title={(c) Coherent amplitude},
  xmin=5,xmax=18,
  xtick={5,10,15,18},xticklabels={5,10,15,18},
  xlabel={$j\quad(\Dl=5)$}]
\addplot[bench next] coordinates {
  (5,7.123709) (5.5,9.922496)
  (6,22.959987) (6.5,47.041258)
  (7,88.978786) (7.5,138.749149)
  (8,213.591075) (8.5,294.215636)
  (9,402.172665) (9.5,526.512888)
  (10,702.252294) (10.5,867.61558)
  (11,1094.060807) (11.5,1272.450012)
  (12,1599.280372) (12.5,1939.979067)
  (13,2412.248707) (13.5,2977.381935)
  (14,3476.191147) (14.5,5142.269553)
  (15,5093.363313) (15.5,5561.924759)
  (16,7008.911476) (16.5,7951.728783)
  (17,9729.88134) (17.5,10711.884881)
  (18,nan)
};
\addplot[bench cpu] coordinates {
  (5,0.010375187) (5.5,0.012389889)
  (6,0.015265832) (6.5,0.018080533)
  (7,0.019680054) (7.5,0.021695606)
  (8,0.024770918) (8.5,0.02784332)
  (9,0.031298703) (9.5,0.034839166)
  (10,0.04096352) (10.5,0.045876074)
  (11,0.050786327) (11.5,0.056965832)
  (12,0.063571276) (12.5,0.070998721)
  (13,0.076144215) (13.5,0.084141111)
  (14,0.091884016) (14.5,0.099171401)
  (15,0.108678169) (15.5,0.117286075)
  (16,0.126736142) (16.5,0.136570719)
  (17,0.15123811) (17.5,0.166709991)
  (18,0.174499446)
};
\addplot[bench gpu] coordinates {
  (5,0.023531278) (5.5,0.026178711)
  (6,0.029094002) (6.5,0.030848096)
  (7,0.033380219) (7.5,0.035274083)
  (8,0.038829242) (8.5,0.041961083)
  (9,0.045111232) (9.5,0.050346546)
  (10,0.054780373) (10.5,0.061056094)
  (11,0.063135477) (11.5,0.068204592)
  (12,0.069124329) (12.5,0.072585539)
  (13,0.074114084) (13.5,0.083003687)
  (14,0.088468591) (14.5,0.091491151)
  (15,0.096183056) (15.5,0.100218234)
  (16,0.108068782) (16.5,0.113189056)
  (17,0.116047008) (17.5,0.135610309)
  (18,0.129893506)
};

\nextgroupplot[xmode=log,ymode=log,title={(d) Fixed intertwiners},
  xmin=6,xmax=28,
  xtick={6,10,20,28},xticklabels={6,10,20,28},
  xlabel={$\Dl+1\quad(j=10)$},ylabel={Computation time (s)}]
\addplot[bench next] coordinates {
  (6,8.629) (7,18.938)
  (8,39.458) (9,75.839)
  (10,138.332) (11,240.407)
  (12,394.621) (13,622.4)
  (14,951.926) (15,1405.009)
  (16,2028.263) (17,2862.008)
  (18,3948.816) (19,5302.116)
  (20,7062.547) (21,9240.716)
  (22,11953.473) (23,15300.586)
  (24,19366.009) (25,24684.801)
  (26,30138.524) (27,36445.959)
  (28,44436.529)
};
\addplot[bench cpu] coordinates {
  (6,0.008563987) (7,0.010542882)
  (8,0.013179845) (9,0.016692866)
  (10,0.022045561) (11,0.027696046)
  (12,0.035272936) (13,0.043957854)
  (14,0.053902427) (15,0.067108202)
  (16,0.080953995) (17,0.094963608)
  (18,0.115889682) (19,0.138582062)
  (20,0.163593885) (21,0.193313347)
  (22,0.228221515) (23,0.268478197)
  (24,0.304805481) (25,0.354116925)
  (26,0.409876515) (27,0.445228692)
  (28,0.50646741)
};

\nextgroupplot[xmode=log,ymode=log,title={(e) Full vertex tensor},
  xmin=6,xmax=13,
  xtick={6,8,10,13},xticklabels={6,8,10,13},
  xlabel={$\Dl+1\quad(j=10)$}]
\addplot[bench next] coordinates {
  (6,701.369) (7,1737.944)
  (8,3795.211) (9,7581.226)
  (10,13984.859) (11,24410.741)
  (12,40430.75) (13,64330.658)
};
\addplot[bench cpu] coordinates {
  (6,2.938492769) (7,5.998359342)
  (8,10.504222625) (9,18.950537158)
  (10,29.994402017) (11,47.659046577)
  (12,75.671620027) (13,109.749642889)
};
\addplot[bench gpu] coordinates {
  (6,1.405074843) (7,2.87884088)
  (8,5.477644974) (9,9.622052097)
  (10,15.906689264) (11,24.866327013)
  (12,37.783252396) (13,64.378646929)
};

\nextgroupplot[xmode=log,ymode=log,title={(f) Coherent amplitude},
  xmin=6,xmax=13,
  xtick={6,8,10,13},xticklabels={6,8,10,13},
  xlabel={$\Dl+1\quad(j=10)$},
  legend to name=bench-combined-legend,legend columns=3,
  legend style={font=\footnotesize,draw=none}]
\addplot[bench next] coordinates {
  (6,701.539642) (7,1738.107898)
  (8,3795.30911) (9,7581.336432)
  (10,13984.964886) (11,24410.966715)
  (12,40430.91398) (13,64330.762281)
};
\addlegendentry{\nextfoam\qquad\mbox{}}
\addplot[bench cpu] coordinates {
  (6,0.041086129) (7,0.059606533)
  (8,0.074779424) (9,0.117425915)
  (10,0.170300454) (11,0.24764484)
  (12,0.319489112) (13,0.445248503)
};
\addlegendentry{\foam\ CPU\qquad\mbox{}}
\addplot[bench gpu] coordinates {
  (6,0.054648634) (7,0.06917739)
  (8,0.085928499) (9,0.106013298)
  (10,0.139974845) (11,0.177314822)
  (12,0.222029656) (13,0.323372469)
};
\addlegendentry{\foam\ V100}
\end{groupplot}
\node[anchor=north] at ([yshift=-1.05cm]group c2r2.south) {\pgfplotslegendfromname{bench-combined-legend}};
\end{tikzpicture}
  \caption{Measured computation times on logarithmic axes. The upper row
    varies $j$ at $\Dl=5$. The lower row varies the number of retained shells
    $\Dl+1$ at $j=10$. For a coherent amplitude, \nextfoam\ builds the full
    tensor before projection and \foam\ evaluates the amplitude directly.}
  \label{fig:benchmark-scaling}
\end{figure}
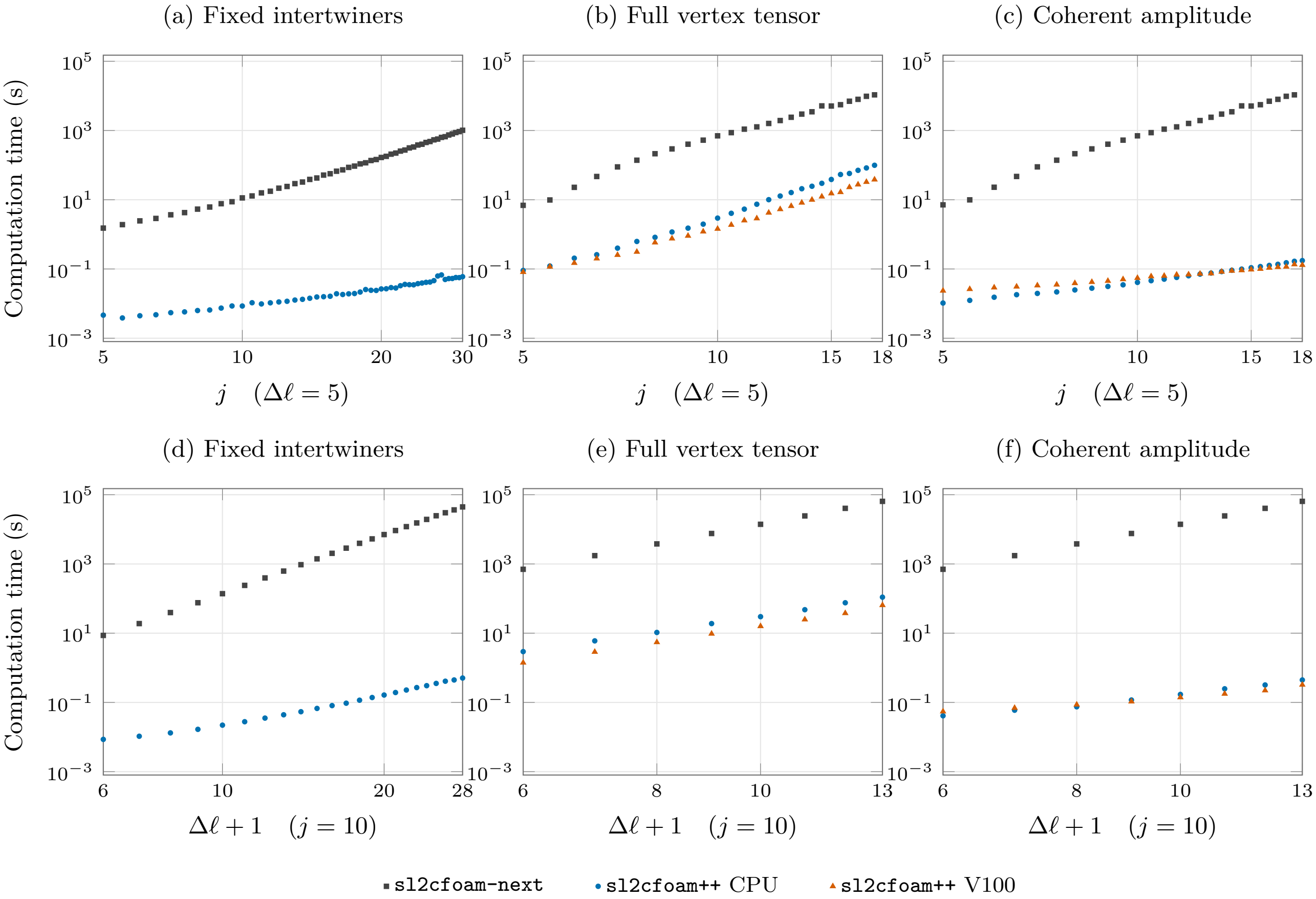

\Cref{tab:benchmark-speedups} gives the times at the largest common
truncations. \Cref{fig:benchmark-scaling} compares the times for
fixed-intertwiner amplitudes, full vertex tensors and coherent amplitudes as
$j$ increases at $\Dl=5$, or $\Dl$ increases at $j=10$.

\begin{table}[htbp]
  \centering
  \small
  \setlength{\tabcolsep}{4pt}
  \begin{tabular}{lrrrrrr}
    \toprule
    & & \multicolumn{3}{c}{Computation time} & \multicolumn{2}{c}{Speedup}\\
    \cmidrule(lr){3-5}\cmidrule(lr){6-7}
    Output & $\Dl$ & \nextfoam & \shortstack{\foam\\CPU} & \shortstack{\foam\\V100} & CPU & V100\\
    \midrule
    Fixed intertwiners & 27 & $12.3\,\mathrm{h}$ & $0.506\,\mathrm{s}$ & --- & $88\,000$ & ---\\
    Full vertex tensor & 12 & $17.8\,\mathrm{h}$ & $110\,\mathrm{s}$ & $64.4\,\mathrm{s}$ & $600$ & $1\,000$\\
    Coherent amplitude & 12 & $17.8\,\mathrm{h}$ & $0.445\,\mathrm{s}$ & $0.323\,\mathrm{s}$ & $140\,000$ & $200\,000$\\
    \bottomrule
  \end{tabular}
  \caption{Recorded computation times and approximate speedups of \foam\ over
    \nextfoam\ at $j=10$ and the largest measured virtual-spin truncation
    $\Dl$ for each output. CPU and V100 refer to the \foam\ backends. Their
    total times are medians.}
  \label{tab:benchmark-speedups}
\end{table}

At $j=10$ and $\Dl=12$, adding the projection time to the recorded full-tensor
time gives about $17.9$ hours for one coherent amplitude with \nextfoam.
Direct evaluation with \foam\ takes $0.445\,\mathrm{s}$ on the CPU and
$0.323\,\mathrm{s}$ on the V100 after initialization. The corresponding
speedups of about $140\,000$ and $200\,000$ include the cost of building the
reference tensor. For many boundary states at the same spins and truncation,
this cost can be shared across projections.

At $\Dl=5$, the CPU speedup of \foam\ over \nextfoam\ generally increases with
$j$ for fixed-intertwiner and coherent amplitudes, but decreases at large $j$
for the full tensor. At $j=10$, the speedup increases at every step in $\Dl$
for all three outputs. These trends agree qualitatively with the dense
operation counts in \Cref{sec:contraction-complexity}.

\begin{table}[htbp]
  \centering
  \small
  \setlength{\tabcolsep}{4pt}
  \begin{tabular}{lr lrrr}
    \toprule
    Output & $\Dl$ & Library & $6j$ tensors & $B_4$ tensors & Contraction\\
    \midrule
    Fixed intertwiners & 27 & \nextfoam & $44.7\,\mathrm{s}$ & $253\,\mathrm{s}$ & $12.3\,\mathrm{h}$\\
    & & \foam\ CPU & $139\,\mathrm{ms}$ & $54.3\,\mathrm{ms}$ & $309\,\mathrm{ms}$\\
    \addlinespace
    Full vertex tensor & 12 & \nextfoam & $1.24\,\mathrm{s}$ & $71.9\,\mathrm{s}$ & $17.9\,\mathrm{h}$\\
    & & \foam\ CPU & $49.2\,\mathrm{ms}$ & $23.7\,\mathrm{ms}$ & $110\,\mathrm{s}$\\
    \addlinespace
    Coherent amplitude & 12 & \nextfoam & $1.24\,\mathrm{s}$ & $71.9\,\mathrm{s}$ & $17.9\,\mathrm{h}$\\
    & & \foam\ CPU & $8.71\,\mathrm{ms}$ & $23.7\,\mathrm{ms}$ & $406\,\mathrm{ms}$\\
    \bottomrule
  \end{tabular}
  \caption{Recorded CPU stage times at $j=10$, for the workloads of
    \Cref{tab:benchmark-speedups}. The coherent reference includes full-tensor
    assembly followed by boundary contraction. Coherent-coefficient
    construction and other setup costs are not listed. Stage times need not
    sum to the separately aggregated totals in \Cref{tab:benchmark-speedups}.}
  \label{tab:benchmark-block-speedups}
\end{table}

The remaining bottleneck depends on the requested output. For the \foam\ CPU
measurements in \Cref{tab:benchmark-block-speedups}, contraction accounts for
approximately $62\%$, $93\%$, and more than $99.9\%$ of the sum of the three
reported stage times for fixed intertwiners, coherent amplitudes, and full
tensors, respectively. Wigner-tensor construction remains significant for
fixed intertwiners, whereas further improvements to full-tensor evaluation
would primarily need to target the contraction stage.

The two contraction orders can require different input coefficients. In a
separate test we timed the generation of identical sets of coefficients on one
pinned workstation thread at $j=10$, $\gamma=1.2$ and $\rho=\gamma j$. We used
\foam\ and \nextfoam\ at normal accuracy with file I/O disabled. After
checking all signed entries we timed seven pairs of runs, alternating the
order. For the $11\,592$ entries of the 27 booster matrices at tetrahedron~2
with $\Dl=2$, the median speedup was $396.8$ (interquartile range
$395.8$--$398.9$). For $\widehat S_C$ we compared complete sequences with
pointwise WIGXJPF~1.13 calls~\cite{Johansson2016}, as used by \nextfoam\ in
this configuration. The speedups were $54.0$ ($52.6$--$54.5$) for $155\,763$
symbols at $\Dl=2$ and $70.4$ ($70.1$--$73.1$) for $881\,243$ symbols at
$\Dl=4$.

At $j=10$ the full vertex tensor contains $21^5$ double-precision entries and
occupies only $31.2\,\mathrm{MiB}$ for any $\Dl$. As we increased $\Dl$, the
intermediate arrays of \nextfoam\ exhausted the workstation's
$64\,\mathrm{GB}$ of RAM, bringing the full-tensor comparison to an end. The
last completed point was $\Dl=12$. This also limited the coherent comparison,
since \nextfoam\ first builds the full tensor. The single-component comparison
reached $\Dl=27$. In \foam, the slicing strategy of
\Cref{sec:contraction-supports} allows us to reduce the memory required by the
intermediate tensors at fixed $\Dl$.

\subsubsection{Controlled comparison of contraction orders}
\label{sec:controlled-benchmark}

We compared three ways of computing a coherent amplitude in \foam. The first
projects the full vertex tensor onto the boundary state. The two direct
methods start from the same four projected boosters and five Wigner tensors.
One contracts each admissible $\bm\ell$ separately, while the other reuses
partial contractions across configurations (Appendix~\ref{sec:reuse-cost}).

\begin{table}[htbp]
  \centering
  \small
  \begin{tabular}{@{}lcc@{}}
    \toprule
    CPU calculation & Total time (s) & Peak memory (GiB)\\
    \midrule
    Full tensor, then projection & $1\,507.1\pm2.2$ & $1.487$\\
    Direct, separate configurations & $46.72\pm0.23$ & $0.132$\\
    Direct, with reuse & $1.1699\pm0.0011$ & $0.154$\\
    \bottomrule
  \end{tabular}
  \caption{One coherent amplitude at $j=15$ and $\Dl=8$ on an AMD EPYC~7551
    node of Athene with 32 OpenMP threads. Total times include input
    generation and give the median $\pm$ median absolute deviation over three
    runs in fresh processes with varying execution order. Peak memory is the
    median peak resident set size.}
  \label{tab:controlled-benchmark}
\end{table}

We used regular Euclidean boundary data with $\gamma=1.2$, $\rho=\gamma j$ and
no pruning ($\tau=0$). At all three spins $j=5,10,15$, separate contractions
were faster at $\Dl=2$, while reuse was faster at $\Dl=4,6,8$. At the largest
point (\Cref{tab:controlled-benchmark}), the median speedup from reuse was
$39.7$ over the three paired runs. At all twelve points, both direct methods
agreed with the full projection to within $8.83\times10^{-16}$ in relative
error.

\subsubsection{CPU and GPU performance}
\label{sec:benchmark-cpu-gpu}

We compare the CPU and GPU backends of \foam\ on one node of FAU's Athene
cluster with two AMD EPYC~74F3 processors (48 physical cores, 96 hardware
threads), 128\,GB RAM, and two NVIDIA A100 80\,GB PCIe GPUs used together. All
ten boundary spins equal $j$, with $\gamma=1.2$ and $\rho=\gamma j$. The CPU
calculations use 48 threads for the full tensor and 96 for the coherent
amplitude. Reported times are medians of three to five independent
evaluations, with both backend medians exceeding five seconds.

The eight full-tensor timing pairs cover $18\leq j\leq24$ at $\Dl=5$ and
$12\leq\Dl\leq18$ at $j=10$. The seven coherent pairs cover $20\leq j\leq35$
at $\Dl=24$ and $24\leq\Dl\leq32$ at $j=20$, including separate evaluations of
the shared point $(j,\Dl)=(20,24)$. Across these measurements, the two A100s
accelerate full-tensor evaluation by $16.1$--$23.5$ and direct coherent
evaluation by $6.14$--$10.2$ relative to the CPU backend on the same node.
\Cref{tab:benchmark-athene-times} lists the timings at the largest values of
$j$ and $\Dl$ in their respective sweeps.

\begin{table}[htbp]
  \centering
  \small
  \begin{tabular}{lccccc}
    \toprule
    Output & $j$ & $\Dl$ & CPU (s) & Two A100s (s) & Speedup \\
    \midrule
    Full tensor & 24 & 5 & 855.5 & 36.44 & $23.48\times$ \\
    Full tensor & 10 & 18 & 1134.3 & 48.45 & $23.41\times$ \\
    Coherent amplitude & 35 & 24 & 239.8 & 23.51 & $10.20\times$ \\
    Coherent amplitude & 20 & 32 & 183.5 & 29.89 & $6.14\times$ \\
    \bottomrule
  \end{tabular}
  \caption{\foam\ CPU and two-A100 timings on Athene for the largest measured
    point in each sweep. Times are in seconds; the speedup is
    $t_{\mathrm{CPU}}/t_{\mathrm{GPU}}$.}
  \label{tab:benchmark-athene-times}
\end{table}

The GPU advantage increases with $j$ in both spin sweeps. For the coherent
amplitude at $j=20$, increasing the virtual-spin truncation $\Dl$ decreases
the speedup from approximately $7.0$ at $\Dl=24$ to $6.1$ at $\Dl=32$. Both
backends already incorporate the boundary coefficients during assembly. These
ratios therefore measure the additional effect of changing hardware and
contraction schedule within \foam.

\section{Second-order corrections to coherent vertex asymptotics}
\label{sec:physics}

The direct contraction of coherent amplitudes lets us follow the approach to
the semiclassical regime at larger spins and higher virtual-spin truncations.
For the Lorentzian four-simplex at $\gamma=2$, Gozzini reached $\lambda=30$ at
$\Dl=8$ with \nextfoam~\cite[Sec.~4.1, Fig.~4]{Gozzini2021}. With \foam\ we
reach $\lambda=80$ at $\Dl=40$ for the same geometry, increasing the largest
boundary spin from 150 to 400.

This range allows us to test the first two corrections to the leading
oscillation. We compute both corrections from the stationary-phase expansion
of the untruncated vertex. Increasing $\lambda$ probes this expansion in
inverse powers of the spin, while increasing $\Dl$ includes more virtual
shells in the numerical amplitude.

\subsection{Boundary data and order conventions}

We use the Euclidean and Lorentzian four-simplex boundary geometries of
Ref.~\cite{Dona2019}, with fixed normals and the unnormalized coherent
intertwiners of \Cref{eq:coherent}. The regular Euclidean geometry has
$j_{ab}=\lambda/2$ on all ten faces. For the Lorentzian geometry, whose five
tetrahedra are spacelike, $j_{1a}=5\lambda$ for $a=2,\ldots,5$ and
$j_{ab}=2\lambda$ for $1<a<b$. Both calculations concern the Lorentzian EPRL
model. The numerical curves below use $\rho_{ab}=\gamma(j_{ab}+1)$ ($\eta=1$),
at $\gamma=1.2$ and $2$, overriding the default prescription. The
stationary-phase coefficients are calculated for both $\eta=0$ and $1$.

For $W_{\Dl}(\lambda)= A_{\mathrm{coh}}(\lambda\bm j^{(0)},\bm n;\Dl)$, define
the rephased complex amplitude and its real projection by
\begin{equation}
  Z_{\Dl}(\lambda)=\lambda^{12}e^{-\ii(\alpha+\beta\lambda)}
  W_{\Dl}(\lambda),\qquad
  F_{\Dl}(\lambda)=\operatorname{Re} Z_{\Dl}(\lambda).
  \label{eq:large-spin-display}
\end{equation}

The affine phase is calibrated once from the numerical complex phases of the
unshifted-map reference for each geometry and $\gamma$. It is then held fixed
for both maps, every truncation level, and every expansion order. This display
calibration is separate from the saddle calculation of the amplitudes,
interference phases, and correction coefficients. Using the same phase for the
shifted map, we find that the RMS of $\operatorname{Im}Z_{\Dl}/|Z_{\Dl}|$ over
all nonzero measured amplitudes is below $7.4\times10^{-7}$ in each of the
four cases (Appendix~\ref{app:phase-calibration}).

After combining the two geometric orientations, the expansion is
\begin{equation}
  F_\infty(\lambda)\sim
  \mathcal A P(\lambda)\operatorname{Re}\!\left[
  e^{\ii\theta(\lambda)}
  \left(1+\frac{\kappa_1}{\lambda}
           +\frac{\kappa_2}{\lambda^2}+\cdots\right)\right],
  \qquad \theta(\lambda)=\omega\lambda+\delta_\eta .
  \label{eq:large-spin-expansion}
\end{equation}
Here $\mathcal A>0$ is the leading oscillation amplitude. For these geometries
$\mathcal A$ and $\omega$ are unchanged by the map shift, whereas
$\delta_\eta$ and the complex $\kappa_r$ can change. The leading power
$\lambda^{-12}$ and the Regge frequencies follow from the stationary-phase
analysis~\cite{Barrett2010,Dona2019}:
\begin{equation}
  \omega_E=5\arccos(-1/4),\qquad
  \omega_L=\gamma\left[
  20\operatorname{arcosh}\frac{5}{\sqrt{22}}
  -12\operatorname{arcosh}\frac{13}{11}\right].
  \label{eq:large-spin-frequencies}
\end{equation}
For integer $\lambda$, we absorb the Euclidean boundary parity phase into
\Cref{eq:large-spin-display} and use the signed display frequency
$\omega=\omega_E-3\pi$~\cite{Dona2019}. The Lorentzian curves use $\omega_L$.

Following Ref.~\cite{Han2020NLO}, we write the face-dimension factor as
\begin{equation}
  P(\lambda)=\prod_{a<b}\left(1+\frac{1}{2\lambda j_{ab}^{(0)}}\right),
  \qquad
  P_E=(1+\lambda^{-1})^{10},\quad
  P_L=\left(1+\frac{1}{10\lambda}\right)^4
      \left(1+\frac{1}{4\lambda}\right)^6 .
  \label{eq:large-spin-dimensions}
\end{equation}
We set $P=1$ at strict leading order (LO) and retain $P(\lambda)$ exactly in
the predictions through next-to-leading (NLO) and next-to-next-to-leading
order (NNLO). \Cref{eq:nnlo-full-series} gives the coefficients when $P$ is
also expanded.

We extend the stationary-phase calculation of Ref.~\cite{Han2020NLO} to
relative order $\lambda^{-2}$ using derivatives of the action through sixth
order and of the log-density through fourth order. Appendix~\ref{app:nnlo}
gives the derivation and all eight sets of coefficients.

\subsection{Effect of the simplicity prescription}

The finite representation-label shift has a different effect from changing the
leading Regge action. Writing the integrand as $u_\eta(x)e^{\lambda S_0(x)}$,
the prescription $\rho_{ab}=\gamma(\lambda j_{ab}^{(0)}+\eta)$ gives
\begin{equation}
  u_\eta=u_0e^{\eta T},\qquad
  T=\ii\gamma\sum_{a<b}
  \log\frac{\lVert Z_{ba}\rVert^2}{\lVert Z_{ab}\rVert^2},
  \qquad Z_{ab}=g_a^\dagger z_{ab},\quad
  Z_{ba}=g_b^\dagger z_{ab}.
  \label{eq:large-spin-map-insertion}
\end{equation}
Although $\rho/j$ changes only by $O(\lambda^{-1})$, the insertion
$e^{\eta T}$ is of order one. The leading stationary equations, Hessian, and power
$\lambda^{-12}$ are unchanged. At the Lorentzian saddles
$T(x_\pm)=\pm\ii\chi$, with
\begin{equation}
  \chi=\gamma\left[
  4\operatorname{arcosh}\frac{5}{\sqrt{22}}
  -6\operatorname{arcosh}\frac{13}{11}\right],\qquad
  \delta_\eta=\delta_0+\eta\chi \pmod{2\pi}.
  \label{eq:large-spin-map-phase}
\end{equation}
At $\gamma=2$, $\chi\simeq-4.240019666$. The two saddle phases shift in
opposite directions, changing their relative phase by $2\chi$ while preserving
$\omega_L$. This interference offset survives at large spins and cannot be
removed by a common boundary phase.

At the regular Euclidean $\mathrm{SU}(2)$ saddles, $T=0$ and $\dd T=0$, so the
leading terms coincide. Higher derivatives of $T$ change the inverse-spin
corrections. For example, at $\gamma=2$, $\kappa_{1,1}-\kappa_{1,0}=-19.2$ and
$|\kappa_2|$ increases from approximately $2.07$ to $249.00$. The leading
Hessian is the same in both cases, so its spectrum alone cannot explain the
size of the second correction.

Comparing the two geometries also requires a common spin scale. At $\gamma=2$
and $\eta=1$, $|\kappa_2|$ is $249.00$ for Euclidean data and $5.887$ for
Lorentzian data. The mean boundary spin $\bar j=\lambda\bar j_0$ has $\bar
j_0=1/2$ and $3.2$, respectively. Writing $\kappa_2/\lambda^2=\bar
j_0^{\,2}\kappa_2/\bar j^{\,2}$ brings the two coefficient magnitudes to
$62.25$ and $60.28$. Their contributions still depend on the phase in
\Cref{eq:large-spin-expansion}.

\subsection{Comparison with amplitudes at finite truncation}

\begin{figure}[htbp]
  \centering
  \resizebox{\linewidth}{!}{\input{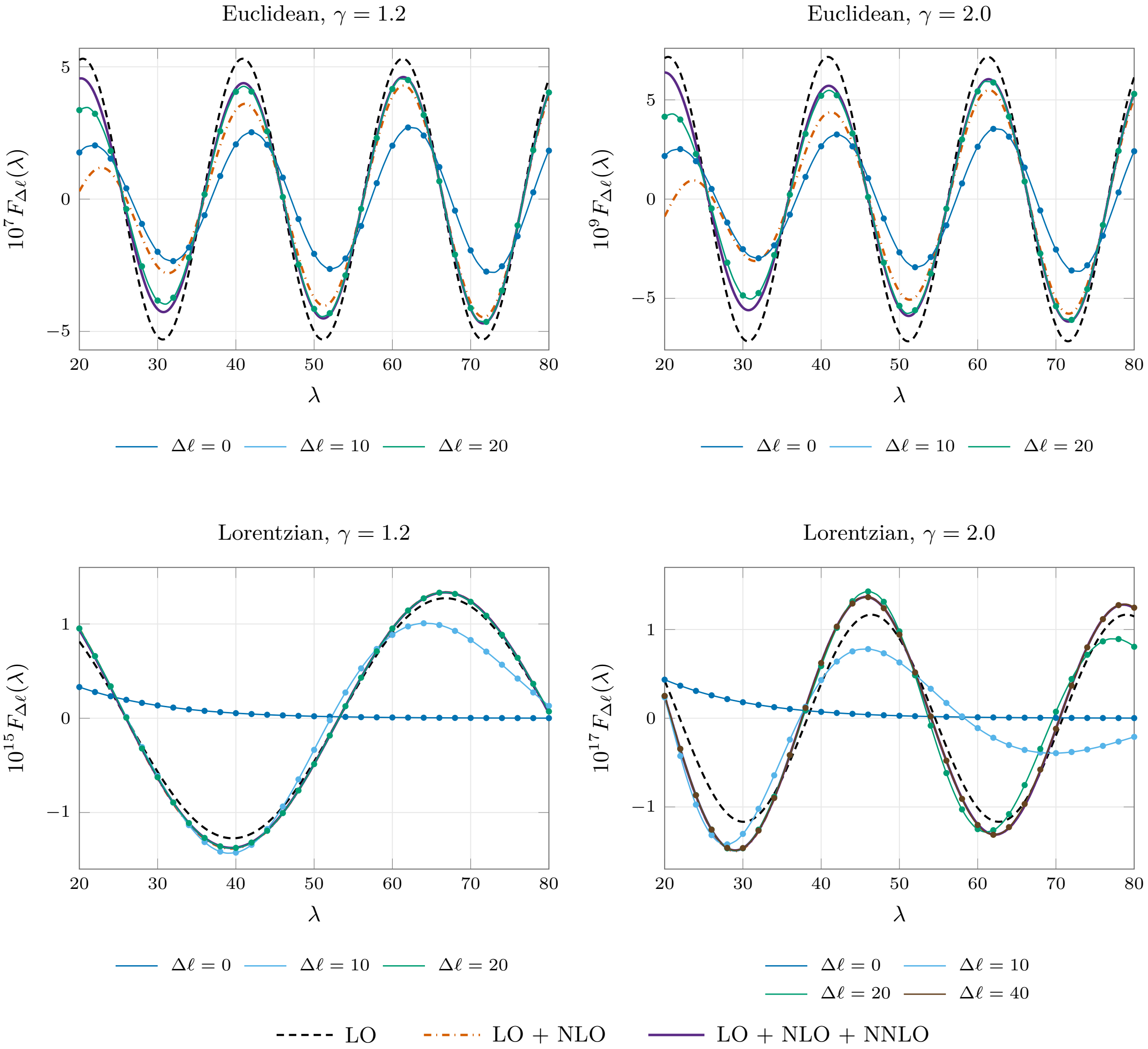}}
  \caption{Rescaled coherent amplitudes $F_{\Dl}(\lambda)$ for
    $\rho=\gamma(j+1)$. The theoretical curves show the leading term and the
    cumulative predictions through first and second order. Dots mark alternate
    numerical values along the interpolated curves.}
  \label{fig:large-spin-asymptotics}
\end{figure}

\Cref{fig:large-spin-asymptotics} shows how the dependence on $\Dl$ differs
between the two boundary geometries. For the regular Euclidean geometry, the
critical group elements lie in $\mathrm{SU}(2)$, and the lowest shell already
captures the leading power and oscillation frequency. For the Lorentzian
geometry, the critical points involve boosts that mix different
$\mathrm{SU}(2)$ sectors, so additional shells are needed to reproduce the
oscillation~\cite[Sec.~6.1]{Dona2019}.

We compare each prediction $F_{\mathrm{th}}$ with the numerical amplitude over
an interval $I$ of integer spin scales using the normalized root-mean-square
(RMS) discrepancy
\begin{equation}
  \varepsilon_{\mathrm{RMS}}(I)=
  \frac{1}{\mathcal A}
  \left[\frac{1}{|I|}\sum_{\lambda\in I}
  \bigl(F_{\Dl}(\lambda)-F_{\mathrm{th}}(\lambda)\bigr)^2\right]^{1/2}.
  \label{eq:large-spin-rms}
\end{equation}
The leading amplitude $\mathcal A$ provides a common scale for all three
orders, even where the oscillation crosses zero.

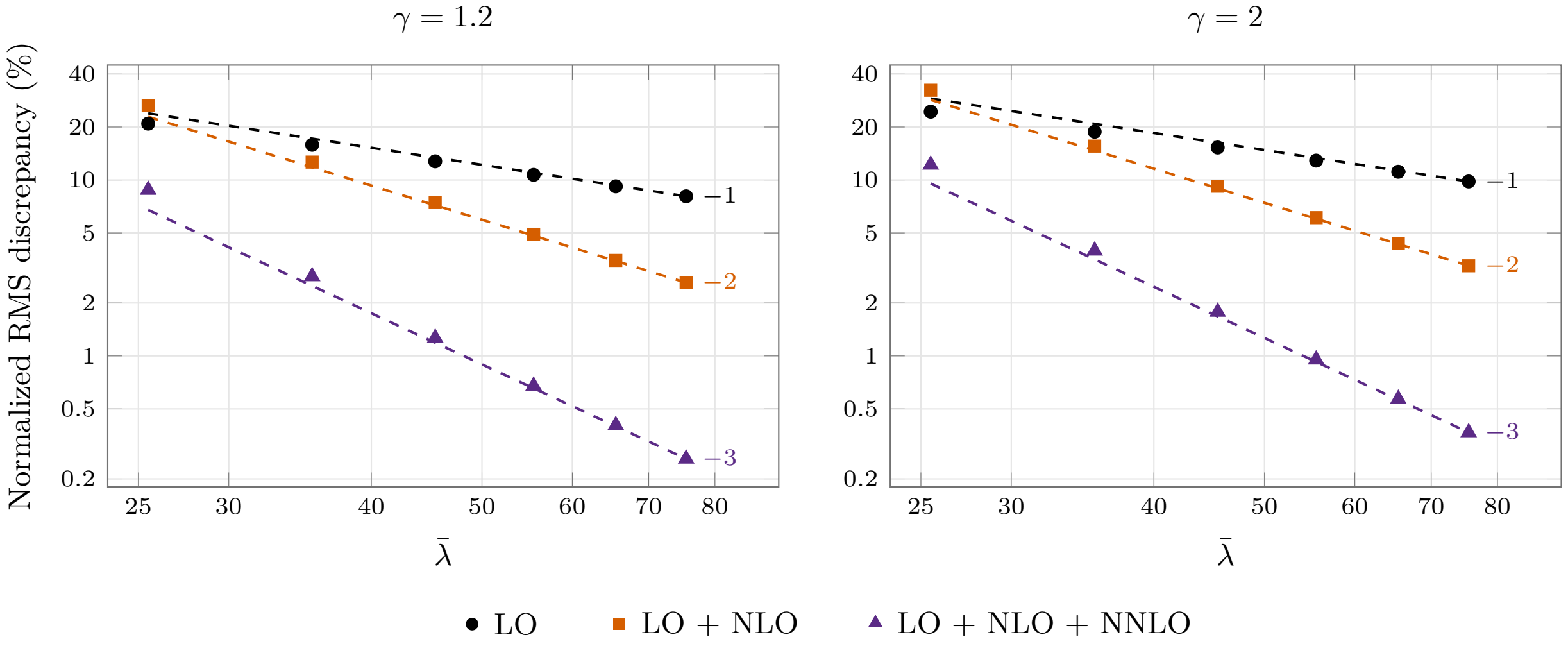
\begin{figure}[htbp]
  \centering
  \begingroup
\definecolor{rmsOne}{HTML}{D55E00}
\definecolor{rmsTwo}{HTML}{5B2A86}
\begin{tikzpicture}
\begin{groupplot}[
 group style={group size=2 by 1,horizontal sep=1.15cm},
 width=.398\textwidth,height=4.35cm,scale only axis,
 xmode=log,ymode=log,log basis x=10,log basis y=10,
 xmin=23.5,xmax=91,ymin=.18,ymax=45,
 xtick={25,30,40,50,60,70,80},xticklabels={25,30,40,50,60,70,80},
 ytick={.2,.5,1,2,5,10,20,40},yticklabels={0.2,0.5,1,2,5,10,20,40},
 xlabel={$\bar\lambda$},title style={font=\small},
 tick label style={font=\scriptsize},label style={font=\small},
 axis line style={black!55},tick style={black!55},grid=major,
 major grid style={black!10},minor tick num=0,minor xtick={},minor ytick={},
 scaled ticks=false,
 ]
\nextgroupplot[title={$\gamma=1.2$},ylabel={Normalized RMS discrepancy (\%)}]
 \addplot[black,dashed,line width=.75pt,no marks] coordinates {(25.5,23.91741872) (75.5,8.07806858)}
   node[pos=1,anchor=west,xshift=1pt,font=\scriptsize] {$-1$};
 \addplot[rmsOne,dashed,line width=.75pt,no marks] coordinates {(25.5,22.86060778) (75.5,2.60779969)}
   node[pos=1,anchor=west,xshift=1pt,font=\scriptsize] {$-2$};
 \addplot[rmsTwo,dashed,line width=.75pt,no marks] coordinates {(25.5,6.75238355) (75.5,0.26015776)}
   node[pos=1,anchor=west,xshift=1pt,font=\scriptsize] {$-3$};
 \addplot[black,only marks,mark=*,mark size=1.85pt] coordinates {
   (25.5,20.90674249) (35.5,15.84612971) (45.5,12.76689322) (55.5,10.69374561) (65.5,9.20247500) (75.5,8.07806858)};
 \addplot[rmsOne,only marks,mark=square*,mark size=1.72pt] coordinates {
   (25.5,26.48839732) (35.5,12.63887536) (45.5,7.44072889) (55.5,4.91300721) (65.5,3.48964789) (75.5,2.60779969)};
 \addplot[rmsTwo,only marks,mark=triangle*,mark size=2.45pt] coordinates {
   (25.5,8.77454777) (35.5,2.83102972) (45.5,1.26682806) (55.5,0.67620142) (65.5,0.40354054) (75.5,0.26015776)};
\nextgroupplot[title={$\gamma=2$}]
 \addplot[black,dashed,line width=.75pt,no marks] coordinates {(25.5,29.02429035) (75.5,9.80290601)}
   node[pos=1,anchor=west,xshift=1pt,font=\scriptsize] {$-1$};
 \addplot[rmsOne,dashed,line width=.75pt,no marks] coordinates {(25.5,28.51994761) (75.5,3.25338291)}
   node[pos=1,anchor=west,xshift=1pt,font=\scriptsize] {$-2$};
 \addplot[rmsTwo,dashed,line width=.75pt,no marks] coordinates {(25.5,9.53790228) (75.5,0.36747902)}
   node[pos=1,anchor=west,xshift=1pt,font=\scriptsize] {$-3$};
 \addplot[black,only marks,mark=*,mark size=1.85pt] coordinates {
   (25.5,24.43492166) (35.5,18.81685227) (45.5,15.29656923) (55.5,12.88672589) (65.5,11.13432605) (75.5,9.80290601)};
 \addplot[rmsOne,only marks,mark=square*,mark size=1.72pt] coordinates {
   (25.5,32.36242400) (35.5,15.57886208) (45.5,9.21712288) (55.5,6.10530677) (65.5,4.34625238) (75.5,3.25338291)};
 \addplot[rmsTwo,only marks,mark=triangle*,mark size=2.45pt] coordinates {
   (25.5,12.19867839) (35.5,3.96243298) (45.5,1.77967976) (55.5,0.95235769) (65.5,0.56933125) (75.5,0.36747902)};
\end{groupplot}
\path (group c1r1.south west) -- (group c2r1.south east)
 node[midway,below=1.05cm] {\begin{tikzpicture}[baseline=-.5ex]
  \fill (0,0) circle[radius=1.85pt];
  \node[anchor=west,font=\small] at(.1,0){LO};
  \fill[rmsOne] (1.52,0) ++(-1.72pt,-1.72pt) rectangle ++(3.44pt,3.44pt);
  \node[anchor=west,font=\small] at(1.62,0){LO + NLO};
  \fill[rmsTwo] (4.16,0) ++(90:2.8pt) -- ++(-60:4.20pt) -- ++(180:4.20pt) -- cycle;
  \node[anchor=west,font=\small] at(4.26,0){LO + NLO + NNLO};
 \end{tikzpicture}};
\end{tikzpicture}
\endgroup
  \caption{Euclidean RMS discrepancies at $\Dl=20$ on logarithmic axes. Each
    marker represents a ten-point interval from $21$--$30$ to $71$--$80$,
    plotted at its midpoint $\bar\lambda$. Dashed lines show the predicted
    slopes $-1$, $-2$ and $-3$, each normalized to the last marker of its
    series. No exponents are fitted.}
  \label{fig:large-spin-rms}
\end{figure}

For the untruncated vertex, \Cref{eq:large-spin-expansion} predicts residuals
of order $\lambda^{-p}$, with $p=1,2,3$ at LO, through NLO and through NNLO,
respectively. At finite $\Dl$ the omitted virtual shells can mask this decay.
In \Cref{fig:large-spin-rms} we group the Euclidean data into intervals of ten
consecutive values of $\lambda$, corresponding to approximately one period of
the squared oscillation, $\pi/|\omega|\simeq10.2$.

In the first interval the NLO correction increases the discrepancy at both
values of $\gamma$. At larger spins the three orders separate and follow the
predicted slopes. To quantify this agreement, we multiply each residual by
$\lambda^p$ before taking the RMS. Across the four intervals covering
$41\leq\lambda\leq80$, the largest rescaled RMS exceeds the smallest by less
than $7\%$ for each order and each $\gamma$.

Over the six largest spin scales, the second correction reduces the Euclidean
discrepancy by roughly a factor of ten (\Cref{tab:large-spin-rms}). At
$\gamma=2$, increasing $\Dl$ from $20$ to $32$ changes the Euclidean amplitude
by less than $10^{-6}\mathcal A$ in RMS.

\begin{table}[tp]
  \centering
  \small
  \begin{tabular}{@{}lccccc@{}}
    \toprule
    Geometry & $\gamma$ & $\Dl$ & LO & LO + NLO & LO + NLO + NNLO \\
    \midrule
    Euclidean & $1.2$ & $20$ & $5.994\%$ & $1.788\%$ & $0.169\%$ \\
    & $2$ & $20$ & $7.208\%$ & $2.227\%$ & $0.238\%$ \\
    \addlinespace[2pt]
    Lorentzian & $1.2$ & $20$ & $1.668\%$ & $0.694\%$ & $0.679\%$ \\
    & $2$ & $40$ & $11.068\%$ & $0.403\%$ & $0.448\%$ \\
    \bottomrule
  \end{tabular}
  \caption{Normalized RMS discrepancy over $75\leq\lambda\leq80$ for
    $\rho=\gamma(j+1)$. Each row uses the six amplitudes computed at the
    highest $\Dl$ shown in the corresponding panel of
    \Cref{fig:large-spin-asymptotics}.}
  \label{tab:large-spin-rms}
\end{table}

For the Lorentzian geometry at $\gamma=2$, increasing $\Dl$ from $20$ to $40$
reduces the discrepancy through NNLO from $29.24\%$ to $0.45\%$. Yet the RMS
change from $\Dl=36$ to $40$ is still about $19$ times the RMS size of the
second correction itself. The Lorentzian data therefore do not resolve this
correction.

\FloatBarrier

\section{The two-vertex self-energy divergence}
\label{sec:self-energy}

An EPRL vertex couples five quantum tetrahedra. It can describe a transition
in which one tetrahedron splits into four. Gluing a second vertex along these
four tetrahedra allows them to recombine into one. By analogy with quantum
field theory, this $1\to4\to1$ contribution to the propagation of a quantum
tetrahedron is called the
\emph{self-energy}~\cite{Riello2013SelfEnergy,FrisoniGozziniVidotto2022}.

The gluing creates six internal faces whose spins can grow without bound even
at fixed boundary data~\cite{Dona2018Infrared}. For small boundary spins,
earlier numerical studies found approximately linear growth of the self-energy
with the largest allowed internal spin
$K$~\cite{Frisoni2021SelfEnergy,FrisoniGozziniVidotto2022,DonaFrisoni2023MonteCarlo}.
We test this behavior at larger $K$ by measuring the increase in the amplitude
when $K$ rises by half a unit. Linear growth gives constant increments.

\subsection{From the vertex tensor to the self-energy}

At each vertex, tetrahedron~$1$ lies on the boundary and tetrahedra
$2,\ldots,5$ are shared. We set $j_{1a}=\tfrac12$ and $i_1=0$ at both ends and
use $\gamma=0.1$ with $\rho=\gamma j$. Let $\bm
j_{\mathrm{int}}=(j_{ab})_{ab\in\calE}$ denote the internal spins. Up to
constant boundary-face factors, the self-energy at virtual-spin truncation
$\Dl$ is
\begin{equation}
  W(K,\Dl)=
  \sum_{\substack{\bm j_{\mathrm{int}}\ \mathrm{admissible}\\
                  \max_{ab\in\calE}j_{ab}\leq K}}
  \left(\prod_{ab\in\calE}d_{j_{ab}}\right)
  \sum_{i_2,\ldots,i_5}
  \left|A_v\bigl(\bm j,(0,i_2,i_3,i_4,i_5);\Dl\bigr)\right|^2 .
  \label{eq:self-energy}
\end{equation}
Opposite orientations give complex conjugate amplitudes, and the normalization
in \Cref{eq:vertex} gives unit weight to each shared intertwiner. For fixed
$\bm j_{\mathrm{int}}$, we arrange the $i_1=0$ slice of the vertex tensor in
\Cref{eq:full-accumulation} as a matrix $\mathsf A_{\Dl}^{[0]}$ with row index
$(i_2,i_3)$ and column index $(i_4,i_5)$. Coupling $\tfrac12$ to an internal
spin $j$ leaves at most two channels, $j\pm\tfrac12$, so the matrix has at
most four rows and four columns.

The intertwiner sum in \Cref{eq:self-energy} is the squared Frobenius norm of
this matrix. Raising the spin bound by half a unit adds only configurations
with maximum spin $K$, giving the increment
\begin{equation}
  B_K(\Dl)=W(K,\Dl)-W(K-\tfrac12,\Dl)
  =
  \sum_{\substack{\bm j_{\mathrm{int}}\ \mathrm{admissible}\\
                  \max_{ab\in\calE}j_{ab}=K}}
  \left(\prod_{ab\in\calE}d_{j_{ab}}\right)
  \bigl\|\mathsf A_{\Dl}^{[0]}(\bm j_{\mathrm{int}})\bigr\|_{\mathrm F}^2 .
  \label{eq:self-energy-increment}
\end{equation}

At $\Dl=128$, the domain in \Cref{eq:virtual-spin-truncation} contains
$129^6\simeq4.61\times10^{12}$ candidate virtual-spin assignments per
internal-spin configuration before imposing admissibility. We group them into
shells indexed by $n=\max_{ab\in\calE}(\ell_{ab}-j_{ab})$. Adding each shell
to the matrix before taking its squared norm preserves interference between
shells and yields every intermediate truncation in one pass.

At $K=48$ alone, the sum in \Cref{eq:self-energy-increment} runs over nearly a
billion admissible internal-spin configurations. We therefore estimate $B_K$
by sampling. At $K=12,24$ we first evaluated all symmetry classes at $\Dl=0$.
At $K=36,48$ we evaluated six and eight uniform random samples, respectively,
of $8\,192$ configurations each at $\Dl=8$. Since the ranking can change as
$\Dl$ grows, we prioritized large early contributions and sampled the rest at
random, including those initially equal to zero.

At each stage we corrected the sum predicted from earlier evaluations by
weighting each sampled prediction error by the inverse selection
probability~\cite{HorvitzThompson1952}. For the estimate $\widehat B_K$ we
propagate sampling uncertainty through all stages and retain the covariance
between truncations.

Raising $\Dl$ from $96$ to $128$ increases $\widehat B_K$ by $3.8\%$ at $K=12$
and $20.8\%$ at $K=48$. Raising $\Dl$ by the same factor from $2K$ to $8K/3$
gives nearly equal increases of $20.4$--$20.8\%$ across all four spins. We
therefore compare increments at fixed $c=\Dl/K$, using the largest common
value $c=128/48=8/3$ in \Cref{tab:self-energy-samples}.

\begin{table}[htbp]
  \centering
  \begin{tabular}{cccccc}
    \toprule
    $K$ & Labelled assignments & $n_{64}$ & $n_{128}$
        & $\Dl=8K/3$ & $10^6\,\widehat B_K(8K/3)$ \\
    \midrule
    12 & $1\,265\,964$   & 888 & 16 & 32  & $3.523\pm0.084$ \\
    24 & $33\,238\,776$  & $1\,160$ & 22 & 64  & $3.608\pm0.103$ \\
    36 & $235\,896\,804$ & $1\,152$ & 26 & 96  & $3.514\pm0.132$ \\
    48 & $960\,725\,616$ & $2\,048$ & 34 & 128 & $3.460\pm0.128$ \\
    \bottomrule
  \end{tabular}
  \caption{Admissible assignments with maximum spin $K$ and estimated
    increments at the largest common ratio $\Dl/K$. The sample size $n_d$
    counts symmetry representatives at $K=12,24$ and labelled assignments at
    $K=36,48$ evaluated through $\Dl=d$. Uncertainties are one estimated
    sampling standard error.}
  \label{tab:self-energy-samples}
\end{table}

At $K=12,24$ we completed all $2\,048$ selected configurations through
$\Dl=64$. Among the configurations left out of the original continuation, we
randomly selected 6 of 52 at $K=12$ and 12 of 223 at $K=24$. We evaluated
these 18 configurations through $\Dl=128$.

\subsection{Growth with the internal spin}

The four normalized increments $\widehat B_K(cK)/\widehat B_K(2K)$ agree
within $2.1\%$ at each of the 21 values $c=1,13/12,\ldots,8/3$. This suggests
$B_K(cK)\simeq a_K f(c)$ over this range. At fixed $c$ the common factor
cancels in ratios between spins. This test gives no bound on the remaining
tail.

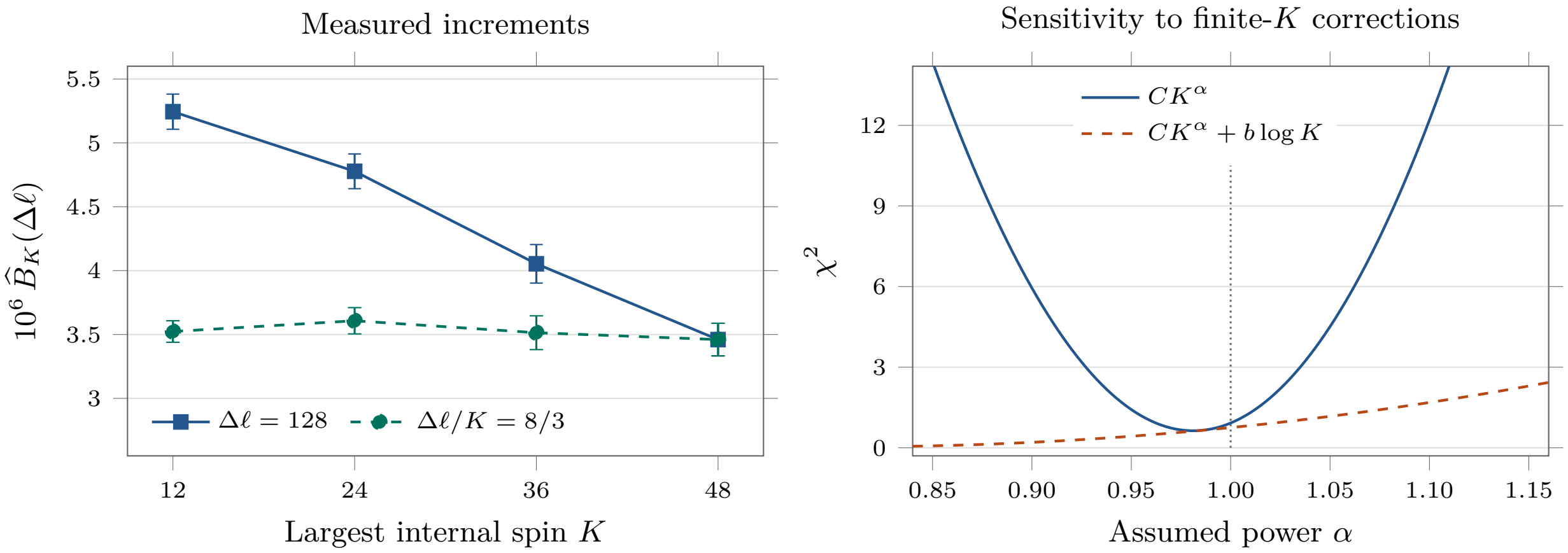
\begin{figure}[htbp]
  \centering
  \begin{tikzpicture}
\definecolor{measured}{HTML}{22568D}
\definecolor{matched}{HTML}{00745F}
\definecolor{logterm}{HTML}{B84815}
\begin{groupplot}[
 group style={group size=2 by 1,horizontal sep=1.55cm},
 width=.38\textwidth,height=4.05cm,scale only axis,
 tick label style={font=\scriptsize},label style={font=\small},
 title style={font=\small},axis line style={black!60},
 tick style={black!60},tick align=outside,ymajorgrids,
 major grid style={black!12},scaled ticks=false,
 legend cell align=left,
 legend style={font=\scriptsize,draw=none,fill=none,inner sep=1pt,
  /tikz/every even column/.append style={column sep=1.5mm}}]
\nextgroupplot[title={Measured increments},xlabel={Largest internal spin $K$},
 ylabel={$10^6\,\widehat B_K(\Dl)$},xmin=9,xmax=51,xtick={12,24,36,48},
 ymin=2.55,ymax=5.6,ytick={3,3.5,4,4.5,5,5.5},
 legend pos=south west,legend columns=2]
\addplot[measured,thick,mark=square*,mark size=1.9pt,
 error bars/.cd,y dir=both,y explicit,error bar style={solid,semithick}] coordinates {
   (12,5.2442003) +- (0,0.1377623)
   (24,4.7774205) +- (0,0.1360767)
   (36,4.0534401) +- (0,0.1507755)
   (48,3.4603487) +- (0,0.1276452)
};
\addlegendentry{$\Dl=128$}
\addplot[matched,thick,dashed,mark=*,mark size=2pt,
 error bars/.cd,y dir=both,y explicit,error bar style={solid,semithick}] coordinates {
   (12,3.5234271) +- (0,0.0841779)
   (24,3.6075797) +- (0,0.1027770)
   (36,3.5140819) +- (0,0.1322377)
   (48,3.4603487) +- (0,0.1276452)
};
\addlegendentry{$\Dl/K=8/3$}
\nextgroupplot[title={Sensitivity to finite-$K$ corrections},
 xlabel={Assumed power $\alpha$},ylabel={$\chi^2$},
 xmin=.84,xmax=1.16,xtick={.85,.90,.95,1,1.05,1.10,1.15},
 xticklabel style={/pgf/number format/fixed,/pgf/number format/fixed zerofill,/pgf/number format/precision=2},
 ymin=-.3,ymax=14.2,ytick={0,3,6,9,12},
 legend style={at={(.46,.985)},anchor=north,fill=white,inner sep=2pt}]
\addplot[forget plot,black!55,densely dotted,semithick] coordinates {(1,0) (1,10.5)};
\addplot[measured,thick,no marks] coordinates {
   (0.8400,16.500701)
   (0.8425,15.952659)
   (0.8450,15.413854)
   (0.8475,14.884310)
   (0.8500,14.364055)
   (0.8525,13.853112)
   (0.8550,13.351506)
   (0.8575,12.859262)
   (0.8600,12.376404)
   (0.8625,11.902956)
   (0.8650,11.438942)
   (0.8675,10.984384)
   (0.8700,10.539307)
   (0.8725,10.103733)
   (0.8750,9.677683)
   (0.8775,9.261181)
   (0.8800,8.854249)
   (0.8825,8.456907)
   (0.8850,8.069177)
   (0.8875,7.691080)
   (0.8900,7.322636)
   (0.8925,6.963867)
   (0.8950,6.614791)
   (0.8975,6.275429)
   (0.9000,5.945800)
   (0.9025,5.625922)
   (0.9050,5.315816)
   (0.9075,5.015498)
   (0.9100,4.724987)
   (0.9125,4.444301)
   (0.9150,4.173458)
   (0.9175,3.912473)
   (0.9200,3.661365)
   (0.9225,3.420149)
   (0.9250,3.188842)
   (0.9275,2.967459)
   (0.9300,2.756016)
   (0.9325,2.554528)
   (0.9350,2.363009)
   (0.9375,2.181474)
   (0.9400,2.009936)
   (0.9425,1.848411)
   (0.9450,1.696910)
   (0.9475,1.555448)
   (0.9500,1.424035)
   (0.9525,1.302686)
   (0.9550,1.191412)
   (0.9575,1.090224)
   (0.9600,0.999134)
   (0.9625,0.918152)
   (0.9650,0.847290)
   (0.9675,0.786557)
   (0.9700,0.735963)
   (0.9725,0.695517)
   (0.9750,0.665229)
   (0.9775,0.645108)
   (0.9800,0.635161)
   (0.9825,0.635397)
   (0.9850,0.645823)
   (0.9875,0.666447)
   (0.9900,0.697276)
   (0.9925,0.738316)
   (0.9950,0.789573)
   (0.9975,0.851054)
   (1.0000,0.922763)
   (1.0025,1.004706)
   (1.0050,1.096887)
   (1.0075,1.199311)
   (1.0100,1.311982)
   (1.0125,1.434903)
   (1.0150,1.568077)
   (1.0175,1.711509)
   (1.0200,1.865198)
   (1.0225,2.029149)
   (1.0250,2.203363)
   (1.0275,2.387841)
   (1.0300,2.582584)
   (1.0325,2.787593)
   (1.0350,3.002867)
   (1.0375,3.228408)
   (1.0400,3.464214)
   (1.0425,3.710284)
   (1.0450,3.966618)
   (1.0475,4.233213)
   (1.0500,4.510068)
   (1.0525,4.797180)
   (1.0550,5.094547)
   (1.0575,5.402165)
   (1.0600,5.720031)
   (1.0625,6.048141)
   (1.0650,6.386491)
   (1.0675,6.735076)
   (1.0700,7.093891)
   (1.0725,7.462931)
   (1.0750,7.842190)
   (1.0775,8.231662)
   (1.0800,8.631340)
   (1.0825,9.041219)
   (1.0850,9.461289)
   (1.0875,9.891545)
   (1.0900,10.331977)
   (1.0925,10.782579)
   (1.0950,11.243340)
   (1.0975,11.714252)
   (1.1000,12.195305)
   (1.1025,12.686490)
   (1.1050,13.187797)
   (1.1075,13.699214)
   (1.1100,14.220732)
   (1.1125,14.752338)
   (1.1150,15.294022)
   (1.1175,15.845771)
   (1.1200,16.407573)
   (1.1225,16.979415)
   (1.1250,17.561285)
   (1.1275,18.153168)
   (1.1300,18.755051)
   (1.1325,19.366921)
   (1.1350,19.988762)
   (1.1375,20.620559)
   (1.1400,21.262298)
   (1.1425,21.913963)
   (1.1450,22.575538)
   (1.1475,23.247007)
   (1.1500,23.928354)
   (1.1525,24.619561)
   (1.1550,25.320611)
   (1.1575,26.031486)
   (1.1600,26.752170)
};
\addlegendentry{$C K^\alpha$}
\addplot[logterm,thick,dashed,no marks] coordinates {
   (0.8400,0.057081)
   (0.8425,0.060521)
   (0.8450,0.064193)
   (0.8475,0.068097)
   (0.8500,0.072234)
   (0.8525,0.076604)
   (0.8550,0.081206)
   (0.8575,0.086042)
   (0.8600,0.091111)
   (0.8625,0.096413)
   (0.8650,0.101950)
   (0.8675,0.107720)
   (0.8700,0.113724)
   (0.8725,0.119962)
   (0.8750,0.126435)
   (0.8775,0.133142)
   (0.8800,0.140084)
   (0.8825,0.147261)
   (0.8850,0.154673)
   (0.8875,0.162321)
   (0.8900,0.170203)
   (0.8925,0.178322)
   (0.8950,0.186676)
   (0.8975,0.195266)
   (0.9000,0.204092)
   (0.9025,0.213155)
   (0.9050,0.222454)
   (0.9075,0.231989)
   (0.9100,0.241761)
   (0.9125,0.251770)
   (0.9150,0.262016)
   (0.9175,0.272499)
   (0.9200,0.283220)
   (0.9225,0.294178)
   (0.9250,0.305374)
   (0.9275,0.316807)
   (0.9300,0.328478)
   (0.9325,0.340388)
   (0.9350,0.352535)
   (0.9375,0.364921)
   (0.9400,0.377545)
   (0.9425,0.390408)
   (0.9450,0.403510)
   (0.9475,0.416850)
   (0.9500,0.430430)
   (0.9525,0.444249)
   (0.9550,0.458306)
   (0.9575,0.472604)
   (0.9600,0.487140)
   (0.9625,0.501917)
   (0.9650,0.516933)
   (0.9675,0.532189)
   (0.9700,0.547684)
   (0.9725,0.563420)
   (0.9750,0.579397)
   (0.9775,0.595613)
   (0.9800,0.612070)
   (0.9825,0.628767)
   (0.9850,0.645705)
   (0.9875,0.662884)
   (0.9900,0.680303)
   (0.9925,0.697964)
   (0.9950,0.715865)
   (0.9975,0.734008)
   (1.0000,0.752392)
   (1.0025,0.771017)
   (1.0050,0.789883)
   (1.0075,0.808991)
   (1.0100,0.828341)
   (1.0125,0.847932)
   (1.0150,0.867765)
   (1.0175,0.887840)
   (1.0200,0.908157)
   (1.0225,0.928716)
   (1.0250,0.949517)
   (1.0275,0.970560)
   (1.0300,0.991845)
   (1.0325,1.013373)
   (1.0350,1.035143)
   (1.0375,1.057155)
   (1.0400,1.079410)
   (1.0425,1.101908)
   (1.0450,1.124648)
   (1.0475,1.147631)
   (1.0500,1.170856)
   (1.0525,1.194325)
   (1.0550,1.218036)
   (1.0575,1.241991)
   (1.0600,1.266188)
   (1.0625,1.290628)
   (1.0650,1.315312)
   (1.0675,1.340238)
   (1.0700,1.365408)
   (1.0725,1.390821)
   (1.0750,1.416478)
   (1.0775,1.442377)
   (1.0800,1.468521)
   (1.0825,1.494907)
   (1.0850,1.521537)
   (1.0875,1.548410)
   (1.0900,1.575527)
   (1.0925,1.602888)
   (1.0950,1.630492)
   (1.0975,1.658339)
   (1.1000,1.686431)
   (1.1025,1.714766)
   (1.1050,1.743344)
   (1.1075,1.772166)
   (1.1100,1.801232)
   (1.1125,1.830542)
   (1.1150,1.860096)
   (1.1175,1.889893)
   (1.1200,1.919934)
   (1.1225,1.950219)
   (1.1250,1.980747)
   (1.1275,2.011520)
   (1.1300,2.042536)
   (1.1325,2.073796)
   (1.1350,2.105300)
   (1.1375,2.137048)
   (1.1400,2.169039)
   (1.1425,2.201274)
   (1.1450,2.233754)
   (1.1475,2.266476)
   (1.1500,2.299443)
   (1.1525,2.332654)
   (1.1550,2.366108)
   (1.1575,2.399806)
   (1.1600,2.433747)
};
\addlegendentry{$C K^\alpha+b\log K$}
\end{groupplot}
\end{tikzpicture}
  \caption{Left, measured increments with one sampling standard error. Both
    curves use the same measurement at $K=48$. Right, fits to the four Levin
    extrapolations. At each assumed power $\alpha$ we refit the coefficient of
    $K^\alpha$ alone or together with that of an additional $\log K$ term in
    $W$. Smaller $\chi^2$ indicates closer agreement.}
  \label{fig:self-energy-scaling}
\end{figure}

At fixed $\Dl=128$, the estimated increment falls by $34\%$ between $K=12$ and
$48$ (\Cref{fig:self-energy-scaling}, left). With $\Dl=8K/3$ in both terms of
\Cref{eq:self-energy-increment}, the four increments are consistent with a
constant ($\chi^2=0.88$ for three degrees of freedom).

We estimate $B_K(\infty)$ at each $K$ by applying Levin's third-order
$u$-transform~\cite{Levin1973} to the five estimates at
$\Dl=112,116,120,124,128$. We chose this method after comparing forecasts of
the increment 40 shells ahead. With inputs ending at $\Dl=48,52,\ldots,88$,
the largest relative forecast error was below $0.305\%$ across 44 overlapping
tests. These tests leave the infinite tail uncertain. At $K=48$ the
extrapolation adds $55.8\%$ to the last measured increment.

Assuming $W(K,\infty)=W_0+C K^\alpha$ over the sampled range, we fit the four
independent extrapolations to the exact increment
\begin{equation}
  B_K(\infty)=C\bigl[K^\alpha-(K-\tfrac12)^\alpha\bigr].
  \label{eq:self-energy-power}
\end{equation}
We propagate the sampling covariance through the transform to first order and
weight the fit by the inverse variances. Minimizing $\chi^2$ over $C$ at each
$\alpha$ gives
\begin{equation}
  \widehat\alpha_{\mathrm{eff}}=0.981,\qquad
  \text{approximate 95\% sampling interval }[0.912,\,1.050].
  \label{eq:self-energy-levin-power}
\end{equation}
This interval ($\Delta\chi^2=3.84$) is conditional on the chosen extrapolation
and power law. Fixing $\alpha=1$ gives $\chi^2=0.92$ for three degrees of
freedom. Changing the extrapolation shifts the fitted power. Aitken's
$\Delta^2$~\cite{Aitken1927} with spacing four gives $0.921$, while a 17-point
Richardson extrapolation~\cite{RichardsonGaunt1927} gives $1.041$.

Even with the Levin estimates fixed, adding an illustrative correction
$b\log K$ to $W$ accommodates $\alpha=0.9$, $1$ and $1.1$ with $\chi^2=0.20$, $0.75$
and $1.69$, respectively, for two degrees of freedom
(\Cref{fig:self-energy-scaling}, right). The four sampled integer maxima are
consistent with linear growth. The unmeasured virtual-spin tail and possible
finite-$K$ corrections prevent us from constraining the asymptotic exponent as
tightly as \Cref{eq:self-energy-levin-power} might suggest.

\FloatBarrier

\section{Conclusions and outlook}
\label{sec:future-prospects}

In our benchmarks, \foam\ accelerates the evaluation of the Lorentzian EPRL
vertex close to five orders of magnitude in direct comparison with \nextfoam.
The largest gain is for a single coherent amplitude though. At $j=10$ and
$\Dl=12$, combining the full-tensor and projection times for one boundary
state with \nextfoam\ gives about $17.9$ hours. On the same CPU,
\foam\ computed the full tensor in $110$ seconds and evaluated the coherent
amplitude directly in $0.445$ seconds (\Cref{tab:benchmark-speedups}). On
Athene, two A100 GPUs accelerated full-tensor evaluation by factors of $16.1$
to $23.5$ over the CPU backend of \foam\ on the same node
(\Cref{sec:benchmark-cpu-gpu}).

The key is to share work across the many terms of the vertex amplitude. We use
real recurrences and a common Gauss rule to evaluate whole blocks of boosters,
generate Wigner symbols in sequences and reuse partial tensor contractions
across virtual-spin configurations. For coherent amplitudes we contract the
boundary vectors early, avoiding the full tensor. These gains in speed come
with high numerical accuracy even at large spins. At $j=200$, $i_a=0$ and
$\Dl=50$, the fixed-intertwiner amplitude agrees with independent references
at the same truncation to a relative error below $10^{-12}$ for both
simplicity maps (\Cref{sec:benchmark-accuracy}).

We can now follow the approach to the semiclassical limit in enough detail to
resolve the first two corrections for the regular Euclidean geometry. The
residuals in the rescaled amplitude follow the predicted $\lambda^{-1}$,
$\lambda^{-2}$ and $\lambda^{-3}$ decay at successive orders. Over
$75\leq\lambda\leq80$, the second correction reduces the normalized RMS
discrepancy by about a factor of ten, bringing it below $0.24\%$ at both
values of $\gamma$. For the Lorentzian geometry at $\gamma=2$, we extend the
calculation from $\lambda=30$ and $\Dl=8$~\cite{Gozzini2021} to $\lambda=80$
and $\Dl=40$, reaching boundary spins of $400$. Over the same six spin scales,
the normalized RMS discrepancy is $0.403\%$ through NLO and $0.448\%$ through
NNLO (\Cref{tab:large-spin-rms}). Both predictions agree with the numerical
amplitudes to within half a percent in RMS. The change from $\Dl=36$ to $40$
is still about $19$ times the size of the NNLO correction in RMS, so the
Lorentzian data do not resolve that correction.

For the two-vertex self-energy, we sampled internal spins up to $K=48$ and
followed the virtual-spin sum through $\Dl=128$. At $\Dl/K=8/3$, the four
measured increments are consistent with a constant. This direct test and the
extrapolation of the virtual-spin sum both support approximately linear growth
over the sampled range (\Cref{sec:self-energy}).

A promising next step is to bypass the booster decomposition altogether. The
six virtual-spin sums in \Cref{eq:vertex} arise when we resolve Lorentzian
representations into their \SU\ components (\Cref{eq:virtual-resolution}). The
original EPRL construction offers a way to keep the recoupling entirely within
\SL~\cite[Eq.~(40)]{EPRL2008}. It contracts a Lorentzian $15j$ symbol with
five fusion coefficients, one per tetrahedron. Each coefficient gives the
overlap of a boundary \SU\ intertwiner, embedded by the simplicity map of
\Cref{eq:ymap}, with a Lorentzian intertwiner. At fixed spins, we could thus
reuse the same $15j$ values for every choice of boundary intertwiners.

We propose to evaluate the Lorentzian $15j$ by following the recoupling steps
that lead to \Cref{eq:15j}. In the \SU\ case, five $6j$ symbols share one
auxiliary spin $x$. In the proposed reduction, five \SL\ $6j$ symbols would
share a principal-series representation. The sum over $x$ would become a sum
over the discrete label of this representation and an integral over its
continuous label. The integral and Mellin--Barnes representations of Derkachov
and Spiridonov~\cite{DerkachovSpiridonov2019} provide a starting point for
computing the individual $6j$ symbols.

This formulation would remove the virtual-spin truncation $\Dl$. The next
steps are to establish the normalization and spectral measure of the
recoupling formula and to control the unbounded integrals over intermediate
representations. A direct Lorentzian calculation would provide an independent
check of the booster expansion and allow us to compare the two methods at
matched accuracy. For the self-energy, it would let us study the growth with
$K$ without extrapolating the virtual-spin sum.

\section*{Code and data availability}
\addcontentsline{toc}{section}{Code and data availability}

The \foam\ source code is available on
\href{https://github.com/JMartinon/sl2cfoamxx}{GitHub} and archived on
Zenodo~\cite{MartinonSoftware}. The
\href{https://github.com/JMartinon/sl2cfoamxx/tree/v1.2.1/.paper}{\texttt{.paper}}
directory contains the data and scripts needed to reproduce all figures and
tables in this article. The repository also provides installation
instructions, documentation, and usage examples for each supported language.

\section*{Acknowledgments}
\addcontentsline{toc}{section}{Acknowledgments}

The author thanks Jonathan Engle, Muxin Han, Pietro Donà and Wojciech Kamiński
for insightful discussions, and Todd Wegner, Francesco Gozzini and Waleed
Sherif for discussions on numerical methods. The author also thanks Håkan
T.~Johansson for discussions on the computation of Wigner symbols, and Joris
Van der Jeugt for discussions on the reducibility of Kampé de Fériet
functions. The author acknowledges Research Computing at Florida Atlantic
University for providing access to the Athene high-performance computing
cluster used in this work. This work is supported by the National Science
Foundation under Grant No.~2409018.

\appendix
\setlength{\jot}{6pt}

\section{Reduced coefficients in Collet's exponential representation}
\label{app:collet}

The published descriptions of \texttt{sl2cfoam} and \nextfoam\ give Collet's
finite-exponential representation but refer to an unpublished manuscript for
the explicit $Y$ coefficients~\cite{DonaSarno2018,Gozzini2021}. To make the
representation self-contained, we first reproduce Collet's original
coefficient formulas in our notation~\cite{Collet}. We then derive a closed
form in the sector $k=j$. These expressions are useful for comparison with
rapidity-based methods; they are not the production booster algorithm of
\foam.

\subsection{Collet's original coefficients}
\label{app:collet-original}

We first retain a general principal-series label $k$ and take
\begin{equation}
  \begin{gathered}
    \rho\in\mathbb R\setminus\{0\},\qquad
    k\in\tfrac12\mathbb Z,\qquad
    j,\ell\in |k|+\mathbb Z_{\geq0},\\
    p=-\min\{j,\ell\},-\min\{j,\ell\}+1,\ldots,\min\{j,\ell\}.
  \end{gathered}
  \label{eq:collet-general-domain}
\end{equation}
Introduce the positive normalization
\begin{equation}
  \begin{split}
    \mathcal N_{kj\ell p}
    ={}&\sqrt{d_jd_\ell}
    \sqrt{(j+k)!(j-k)!(j+p)!(j-p)!}\\
    &\times\sqrt{(\ell+k)!(\ell-k)!(\ell+p)!(\ell-p)!}.
  \end{split}
  \label{eq:collet-original-normalization}
\end{equation}
The original coefficient is
\begin{equation}
  \begin{split}
    Y_m^{\rho,k,j,\ell,p}
    ={}&\mathcal N_{kj\ell p}
    \sum_{s_1=0}^{\min\{\ell-\max\{|k|,|p|\},
                       \,j+\ell-|k-p|-m\}}\\
    &\quad\times
    \sum_{s_2=0}^{\min\{j-\max\{|k|,|p|\},\,m\}}
    N_{s_2,s_1}^{k,j,\ell,p}\,
    f_{s_2}^{k,j,p}\,f_{s_1}^{k,\ell,p}\,
    \alpha_{s_2,s_1;m-s_2}^{\rho,k,j,\ell,p}.
  \end{split}
  \label{eq:collet-original-Y}
\end{equation}
for $m=0,\ldots,j+\ell-|k-p|$, where the auxiliary factors are
\begin{align}
  f_s^{k,u,p}
  &=
  \frac{1}
  {s!(s+|k-p|)!
   \bigl(u-s+\tfrac12|k+p|-\tfrac12|k-p|\bigr)!
   \bigl(u-s-\tfrac12|k+p|-\tfrac12|k-p|\bigr)!},
  \label{eq:collet-original-f}\\
  N_{s_2,s_1}^{k,j,\ell,p}
  &=
  (-1)^{s_2-s_1}
  (j+\ell-|k-p|-s_1-s_2)!
  (|k-p|+s_1+s_2)!,
  \label{eq:collet-original-N}\\
  \alpha_{s_2,s_1;t}^{\rho,k,j,\ell,p}
  &=
  \frac{(-1)^t}
  {t!(j+\ell-|k-p|-s_1-s_2-t)!}
  \prod_{h=0}^{|k-p|+s_1+s_2}
  \frac{1}{\ell-h-t-\ii\rho}.
  \label{eq:collet-original-alpha}
\end{align}
Here $u$ stands for either $j$ or $\ell$, and all sums and products advance in
integer steps. These are Collet's original formulas, Eqs.~(34)--(37) of his
draft, with only the notation changed. The \nextfoam\ coefficient routine
evaluates this finite combinatorial expression. It does not use the closed
forms derived below.

\subsection{Specialization and phase convention}

For the EPRL matrix elements, we specialize to
\begin{equation}
  k=j,\qquad
  \ell-j\in\mathbb Z_{\geq0},\qquad
  p=-j,-j+1,\ldots,j,\qquad
  \rho\in\mathbb R\setminus\{0\},
  \label{eq:collet-domain}
\end{equation}
and define the coefficients of the two exponential branches by
\begin{equation}
  Y_m^{(-)}
  =
  Y_m^{\rho,j,j,\ell,p},
  \qquad
  Y_n^{(+)}
  =
  (-1)^{j-\ell}
  \overline{Y_n^{\rho,j,\ell,j,-p}}.
  \label{eq:collet-branches}
\end{equation}
Their ranges are $0\leq m\leq\ell+p$ and $0\leq n\leq\ell-p$, respectively,
with integer steps.

Collet's coefficients above use R{\"u}hl's convention. The conversion to the
boost matrices used in this paper is ~\cite[Eq.~(A.12)]{Speziale2017}
\begin{equation}
  \mathcal U^\rho_{j\ell}
  =
  e^{\ii\pi(\ell-j)/2}
  \frac{\Gamma(1+j+\ii\rho)}
       {|\Gamma(1+j+\ii\rho)|}
  \frac{\Gamma(1+\ell-\ii\rho)}
       {|\Gamma(1+\ell-\ii\rho)|}.
  \label{eq:collet-phase}
\end{equation}
It multiplies the complete exponential expression as in
\Cref{eq:collet-exponentials}; it is not included in $Y^{(-)}$ or $Y^{(+)}$.
The hypergeometric formula in Ref.~\cite[Eq.~(25)]{Speziale2017} instead
displays the discrete phase $e^{\ii\pi(j-\ell)/2}$: converting the integral
representation to that form introduces an additional $(-1)^{j-\ell}$, as
explained in footnote~17 of that reference. Keeping this distinction explicit
preserves the same boost-matrix convention in both representations.

Introduce the common real normalization
\begin{equation}
  \mathcal A_{j\ell p}
  =
  \sqrt{d_jd_\ell}
  \sqrt{
  \frac{(2j)!(\ell+j)!(\ell-p)!(\ell+p)!}
       {(\ell-j)!(j-p)!(j+p)!}
  }.
  \label{eq:collet-normalization}
\end{equation}
All factorial arguments here are nonnegative integers, including for
half-integer spins. We use $(z)_q=\Gamma(z+q)/\Gamma(z)$ for the rising
Pochhammer symbol.

\subsection{Reduction in the simple sector}

We now derive the reduction of Collet's coefficients. With $k=j$ and
$|p|\leq j$, the absolute values in \Cref{eq:collet-original-Y} become $|k+p|=j+p$ and
$|k-p|=j-p$. The second summation therefore contains only $s_2=0$, and the
upper summation bound restricts the first to $0\leq
s_1\leq\min\{\ell-j,\ell+p-m\}$. This collapse also occurs in the EPRL calls
of \nextfoam; the additional step taken here is to evaluate the remaining
finite sum analytically.

Set
\begin{equation}
  q=\ell-j,\qquad
  b_m=\ell+p-m,\qquad
  z_m=q+p-m-\ii\rho.
  \label{eq:collet-shortcuts}
\end{equation}
Using
\[
  \prod_{h=0}^{N}\frac{1}{\alpha-h}
  =
  \frac{\Gamma(\alpha-N)}{\Gamma(\alpha+1)},
\]
the resulting single sum is
\begin{equation}
  Y_m^{(-)}
  =
  \frac{(-1)^m\mathcal A_{j\ell p}\,q!}
       {m!\,\Gamma(1+\ell-m-\ii\rho)}
  \sum_{s=0}^{\min\{q,b_m\}}
  \frac{(-1)^s\Gamma(z_m-s)}
       {s!(q-s)!(b_m-s)!}.
  \label{eq:collet-single-sum}
\end{equation}
Expressing the shifted factorials and Gamma functions in terms of Pochhammer
symbols gives
\begin{equation}
  Y_m^{(-)}
  =
  \frac{(-1)^m\mathcal A_{j\ell p}\Gamma(z_m)}
       {m!\,b_m!\,\Gamma(1+\ell-m-\ii\rho)}
  {}_2F_1\!\left(
  \begin{matrix}-q,-b_m\\1-z_m\end{matrix};1
  \right).
  \label{eq:collet-terminating-hypergeometric}
\end{equation}

The Chu--Vandermonde identity~\cite{AndrewsAskeyRoy1999} evaluates this
terminating series:
\begin{equation}
  {}_2F_1\!\left(
  \begin{matrix}-q,-b_m\\1-z_m\end{matrix};1
  \right)
  =
  \frac{(1-z_m+b_m)_q}{(1-z_m)_q}
  =
  \frac{(1+j+\ii\rho)_q}{(1-z_m)_q}.
  \label{eq:collet-vandermonde}
\end{equation}
The identities
\begin{equation}
  \frac{\Gamma(z)}{(1-z)_q}
  =
  (-1)^q\Gamma(z-q),
  \qquad
  (a)_N=(-1)^N(1-a-N)_N,
  \label{eq:collet-reversal}
\end{equation}
then remove the remaining shifts without introducing trigonometric phase
ambiguities. The coefficient becomes
\begin{equation}
  Y_m^{(-)}
  =
  \frac{(-1)^{1+j+m-p}\mathcal A_{j\ell p}}
       {m!(\ell+p-m)!}
  (1+j+\ii\rho)_{\ell-j}
  \frac{\Gamma(m-\ell+\ii\rho)}
       {\Gamma(m-p+1+\ii\rho)}.
  \label{eq:ColletYFinal}
\end{equation}

Applying the corresponding reduction with the two \SU\ spins interchanged,
replacing $p$ by $-p$, and taking the conjugation specified in
\Cref{eq:collet-branches} gives
\begin{equation}
  Y_n^{(+)}
  =
  \frac{(-1)^{j-\ell+n}\mathcal A_{j\ell p}}
       {n!(\ell-p-n)!}
  (1+j+\ii\rho)_{\ell-j}
  \frac{\Gamma(-n-p+\ii\rho)}
       {\Gamma(1+\ell-n+\ii\rho)}.
  \label{eq:ColletYFinalPlus}
\end{equation}
Both phase exponents are integers on the domain \Cref{eq:collet-domain}. The
reduction only requires $k=j$, not $\rho=\gamma j$; it therefore applies to
both simplicity prescriptions.

This simplification does not remove cancellation in the complete boost matrix
element. As $r\to0$, the numerator of \Cref{eq:collet-exponentials} must
vanish at least as $r^{j+\ell+1}$ to compensate its denominator. Consequently,
terms from the two branches may be much larger than their combined result. A
compact coefficient formula reduces the arithmetic needed to construct those
terms, but does not by itself make their subsequent summation well
conditioned.

The expressions above are stated for $\rho\ne0$. At $\rho=0$, separate
coefficients can have poles even though the complete boost matrix element is
regular. Such cases must be treated by taking the limit of the combined
expression, rather than evaluating divergent branch coefficients
independently.

\section{Recurrences for the reduced Lorentzian coefficients}
\label{app:recurrences}

This appendix gives Anderson's general, minimal-boundary, and
exceptional-diagonal relations in our normalization, together with their real
implementation~\cite{Anderson1970}. The complex quantity $Z$ in
\Cref{eq:stored-Z} is retained as an auxiliary variable for the conversion
from Anderson's convention. The numerical table contains the real coefficients
$\mathcal F$ defined by \Cref{eq:real-coupling-table}.

We consider fixed representations $(\rho_1,\nu_1)$, $(\rho_2,\nu_2)$, and
$(\rho,\nu)$, with $\nu_1,\nu_2,\nu\geq0$. For the booster calculation,
$\nu_1$ and $\nu_2$ are the two boundary spins of the pair. The use of
nonnegative $\nu$ is justified by the spectral symmetry described in
\Cref{sec:boosters}.

\subsection{Normalization and conversion from Anderson's convention}

Anderson's continuous parameter occurs in the generator coefficient
\begin{equation}
  R_{\mathrm A}^{\nu,\rho_{\mathrm A}}(s)
  =
  -\frac{2\ii}{s}
  \sqrt{(s^2-\nu^2)
        \left(s^2+\frac{\rho_{\mathrm A}^2}{4}\right)}.
  \label{eq:anderson-generator}
\end{equation}
With $\rho_{\mathrm A}=2\rho$, define
\begin{equation}
  \begin{aligned}
    Q_1(s)&=\sqrt{(s^2-\nu_1^2)(s^2+\rho_1^2)},\\
    Q_2(s)&=\sqrt{(s^2-\nu_2^2)(s^2+\rho_2^2)},\\
    Q(s)&=\sqrt{(s^2-\nu^2)(s^2+\rho^2)}.
  \end{aligned}
  \label{eq:rec-factors}
\end{equation}
Thus $R_{\mathrm A}(s)=-2\ii Q(s)/s$, with the analogous expressions for the
external representations.

The canonical-basis rephasing discussed in
Ref.~\cite[Appendix~B.2]{Speziale2017} gives, up to a factor depending only on
the representation labels,
\begin{equation}
  X_{\mathrm A}(J_1,J_2,J)
  \propto
  e^{-\ii\pi\Theta}
  X(J_1,J_2,J),
  \qquad
  \Theta=
  \frac{\nu+J-\nu_1-J_1-\nu_2-J_2}{2}.
  \label{eq:anderson-basis-phase}
\end{equation}
Combining this with \Cref{eq:X-kappa} yields
\begin{equation}
  X_{\mathrm A}(J_1,J_2,J)
  \propto
  (-1)^{\nu_1+\nu_2+J_1+J_2}
  \sqrt{d_{J_1}d_{J_2}d_J}\,
  \kappa(J_1,J_2,J).
  \label{eq:anderson-to-kappa}
\end{equation}
The proportionality factor is constant as $(J_1,J_2,J)$ vary. Consequently,
the auxiliary $Z$ in \Cref{eq:stored-Z} obeys the same homogeneous relations
as $X_{\mathrm A}$ after the continuous-label conversion. Neither the spectral
rescaling nor the representation-constant seed phase changes these relations.

More explicitly, if an update for $Z$ is
\[
  Z(\bm J_{\mathrm t})
  =
  \sum_{\bm J_{\mathrm p}}
  c_{\mathrm t\mathrm p}\,
  Z(\bm J_{\mathrm p}),
\]
then the corresponding recurrence for the unscaled coefficient is
\begin{equation}
  \begin{aligned}
    \kappa(\bm J_{\mathrm t})
    & =
    \sum_{\bm J_{\mathrm p}}
    c_{\mathrm t\mathrm p}\,
    (-1)^{(J_{1\mathrm p}-J_{1\mathrm t})+(J_{2\mathrm p}-J_{2\mathrm t})}
    \\
    &\quad\times
    \sqrt{\frac{d_{J_{1\mathrm p}}d_{J_{2\mathrm p}}d_{J_{\mathrm p}}}
                   {d_{J_{1\mathrm t}}d_{J_{2\mathrm t}}d_{J_{\mathrm t}}}}\,
    \kappa(\bm J_{\mathrm p}).
  \end{aligned}
  \label{eq:explicit-kappa-conversion}
\end{equation}

The spectral factor $\mathcal D_{12}^{-1/2}$ cancels because the Lorentzian
labels are fixed throughout the recurrence. The displayed sign and dimension
ratio give the conversion to a direct $\kappa$ implementation.

For the booster representations $(\nu_1,\nu_2)=(j_1,j_2)$, the real
transformation is
\[
  Z(\bm J)
  =
  e^{\ii\phi_0}\ii^{q(\bm J)}\mathcal F(\bm J),
  \qquad
  q(\bm J)
  =
  J_1+J_2+J-(\nu_1+\nu_2+J_0).
\]
An ordinary raising step increases $q$ by one. The central imaginary term
therefore becomes real, while each lowered-predecessor term acquires a minus
sign. The resulting general real stencil is \Cref{eq:recurrence-structure},
with exactly the coefficients listed below.

\subsection{Admissible domain and initial coefficient}

A cell $(J_1,J_2,J)$ is physical when
\begin{equation}
  \begin{gathered}
    J_1-\nu_1,\ J_2-\nu_2,\ J-\nu
    \in\mathbb Z_{\geq0},\\
    |J_1-J_2|\leq J\leq J_1+J_2,
    \qquad
    J_1+J_2+J\in\mathbb Z.
  \end{gathered}
  \label{eq:rec-domain}
\end{equation}
Nonphysical coefficients vanish. Upper bounds on the three spins specify the
finite table required for a given booster calculation.

The boundary coefficient entering the booster requires
\begin{equation}
  0\leq\nu\leq\nu_1+\nu_2.
  \label{eq:booster-representation-range}
\end{equation}
Within this range, the initial cell is
\begin{equation}
  \bm J_0=(\nu_1,\nu_2,J_0),
  \qquad
  J_0=\max\bigl\{\nu,|\nu_1-\nu_2|\bigr\}.
  \label{eq:initial-cell}
\end{equation}
Its value is given by \Cref{eq:min-main}, with the normalization in
\Cref{eq:min-prefactor} and the identification $(j_1,j_2)=(\nu_1,\nu_2)$. The
initial coefficient $\kappa_{\min}(J_0)$ retains the convention of
\Cref{eq:kappa}. With the normalization of \Cref{eq:stored-Z}, the auxiliary
initial value is
\begin{equation}
  Z(\bm J_0)
  =
  \sqrt{d_{\nu_1}d_{\nu_2}d_{J_0}}\,
  \frac{\kappa_{\min}(J_0)}
       {\sqrt{\mathcal D_{12}(\rho,\nu)}}.
  \label{eq:initial-Z}
\end{equation}
The stored initial value is $\mathcal F(\bm J_0)=|Z(\bm J_0)|$. Its separated
factors are not evaluated literally. The implementation uses the reflected
positive expression \Cref{eq:positive-real-seed}, which combines the
reciprocal Gamma factor and spectral normalization before logarithmic
evaluation. The sector $\nu>\nu_1+\nu_2$ would require a different initial
configuration for a general Lorentzian Clebsch--Gordan calculation. It does
not contribute here, because the corresponding boundary coefficient in the
booster is zero.

\subsection{The three general recurrence branches}

For compactness, let the predecessor cell be $\bm J=(u,v,w)$, and define
\begin{equation}
  S=u+v+w,
  \qquad
  a=w+u-v,
  \qquad
  b=w-u+v,
  \qquad
  c=u+v-w.
  \label{eq:rec-geometric-variables}
\end{equation}
Here $a,b,c$ are temporary geometric quantities, not tetrahedron labels. They
are nonnegative integers for an admissible predecessor triangle.

Let $\bm e_1=(1,0,0)$, $\bm e_2=(0,1,0)$, and $\bm e_3=(0,0,1)$. All three
branches have the common form
\begin{equation}
  \begin{split}
    L_r Z(\bm J+\bm e_r)
    ={}&
    \ii\alpha_r Z(\bm J)
    +\beta_r Z(\bm J-\bm e_3)\\
    &+\eta_r Z(\bm J-\bm e_1)
    +\delta_r Z(\bm J-\bm e_2),
    \qquad r=1,2,3.
  \end{split}
  \label{eq:recurrence-stencil}
\end{equation}
The five coefficients are real for physical arguments. Their explicit
expressions follow from Anderson's Eqs.~(19a)--(19c)~\cite{Anderson1970}.

\subsubsection{Raising the first external spin.}
For the target $(u+1,v,w)$,
\begin{align}
  L_1
  &=
  Q_1(u+1)
  \sqrt{\frac{(S+2)(S+1)(c+1)(a+1)}
  {(2u+1)(2u+3)}},
  \notag\\
  \alpha_1
  &=
  \sqrt{b(S+1)}
  \left[
  -\frac{(u+1)\nu\rho}{w}
  +\frac{(w-v)\nu_1\rho_1}{u}
  +\frac{(u+1)\nu_2\rho_2}{v}
  \right],
  \notag\\
  \beta_1
  &=
  \frac{u+1}{w}\sqrt{a(c+1)}\,Q(w),
  \notag\\
  \eta_1
  &=
  \frac{u+1}{u}
  \sqrt{\frac{cab(b+1)}{(2u+1)(2u-1)}}\,Q_1(u),
  \notag\\
  \delta_1
  &=
  -\frac{u+1}{v}
  \sqrt{\frac{2v+1}{2v-1}}
  \sqrt{(a+1)c}\,Q_2(v).
  \label{eq:first-coeffs}
\end{align}

\subsubsection{Raising the second external spin.}
For the target $(u,v+1,w)$,
\begin{align}
  L_2
  &=
  Q_2(v+1)
  \sqrt{\frac{(S+2)(S+1)(b+1)(c+1)}
  {(2v+1)(2v+3)}},
  \notag\\
  \alpha_2
  &=
  \sqrt{a(S+1)}
  \left[
  \frac{(v+1)\nu\rho}{w}
  -\frac{(v+1)\nu_1\rho_1}{u}
  -\frac{(w-u)\nu_2\rho_2}{v}
  \right],
  \notag\\
  \beta_2
  &=
  \frac{v+1}{w}\sqrt{b(c+1)}\,Q(w),
  \notag\\
  \eta_2
  &=
  -\frac{v+1}{u}
  \sqrt{\frac{2u+1}{2u-1}}
  \sqrt{(b+1)c}\,Q_1(u),
  \notag\\
  \delta_2
  &=
  \frac{v+1}{v}
  \sqrt{\frac{ca(a+1)b}{(2v+1)(2v-1)}}\,Q_2(v).
  \label{eq:second-coeffs}
\end{align}
The sign of the imaginary term is included in $\alpha_2$ as written; no
additional sign is applied to this branch.

\subsubsection{Raising the coupled spin.}
For the target $(u,v,w+1)$,
\begin{align}
  L_3
  &=
  \frac{Q(w+1)}{2w+1}
  \sqrt{(S+2)(S+1)(a+1)(b+1)},
  \notag\\
  \alpha_3
  &=
  \sqrt{(S+1)c}
  \left[
  \frac{\nu\rho(u-v)}{w}
  +(w+1)
  \left(\frac{\nu_2\rho_2}{v}
        -\frac{\nu_1\rho_1}{u}\right)
  \right],
  \notag\\
  \beta_3
  &=
  \frac{w+1}{w(2w+1)}
  \sqrt{abc(c+1)}\,Q(w),
  \notag\\
  \eta_3
  &=
  \frac{w+1}{u}
  \sqrt{\frac{2u+1}{2u-1}}
  \sqrt{a(b+1)}\,Q_1(u),
  \notag\\
  \delta_3
  &=
  \frac{w+1}{v}
  \sqrt{\frac{2v+1}{2v-1}}
  \sqrt{(a+1)b}\,Q_2(v).
  \label{eq:third-coeffs}
\end{align}

These formulas are evaluated only for a valid branch. A term whose predecessor
violates \Cref{eq:rec-domain} is omitted before its coefficient is evaluated.
In particular, an absent predecessor is not implemented by multiplying a
singular coefficient by zero. When a quotient such as $\nu_1\rho_1/u$ occurs
at $u=\nu_1=0$, its boundary value in the guarded expression is zero; the same
convention applies to the other axes.

\subsection{Minimal boundary families}

If $|\nu_1-\nu_2|\leq\nu\leq\nu_1+\nu_2$, the initial cell already has all
three spins at their representation minima.

If $\nu_1>\nu_2+\nu$, the minimal cells instead form the segment
\begin{equation}
  (\nu_1,\nu_2+n,\nu_1-\nu_2-n),
  \qquad
  n=0,\ldots,\nu_1-\nu_2-\nu.
  \label{eq:minimal-family-first}
\end{equation}
Define
\begin{equation}
  r_1(s)=\frac{2Q_1(s)}{s},
  \qquad
  r_2(s)=\frac{2Q_2(s)}{s},
  \qquad
  r(s)=\frac{2Q(s)}{s}.
  \label{eq:real-generator-factors}
\end{equation}
Their zero-spin boundary values are assigned zero when needed. For
$v+w=\nu_1$, the family is propagated by
\begin{equation}
  Z(\nu_1,v+1,w-1)
  =
  \frac{r(w)}{r_2(v+1)}
  \sqrt{\frac{(v+\frac32)w}
  {(w-\frac12)(v+1)}}\,
  Z(\nu_1,v,w).
  \label{eq:min-boundary-first}
\end{equation}

If $\nu_2>\nu_1+\nu$, the corresponding segment is
\begin{equation}
  (\nu_1+n,\nu_2,\nu_2-\nu_1-n),
  \qquad
  n=0,\ldots,\nu_2-\nu_1-\nu,
  \label{eq:minimal-family-second}
\end{equation}
with propagation
\begin{equation}
  Z(u+1,\nu_2,w-1)
  =
  \frac{r(w)}{r_1(u+1)}
  \sqrt{\frac{(u+\frac32)w}
  {(w-\frac12)(u+1)}}\,
  Z(u,\nu_2,w),
  \qquad u+w=\nu_2.
  \label{eq:min-boundary-second}
\end{equation}
These are the minimal-boundary relations following from Anderson's
Eqs.~(29)--(32), written along the direction starting at
\Cref{eq:initial-cell}. They are applied only while the target remains
physical. Equivalent reversed ratios can be used to describe the same
propagation.

Both transfers preserve $J_1+J_2+J$ and hence the phase level $q$. Their real
forms therefore follow by replacing $Z$ with $\mathcal F$ without changing the
displayed factors.

\subsection{Exceptional zero-spin diagonals}

When one spin vanishes and the other two coincide, lowering any single axis
destroys the triangle. The three general branches therefore cannot construct
these cells from their usual predecessors. Anderson's Eqs.~(25a)--(25c)
provide separate recurrences that advance the two equal spins simultaneously
~\cite{Anderson1970}.

Introduce the sequences
\begin{equation}
  \begin{array}{lll}
    z_s^{(0)}=Z(s,s,0),
    &\nu=0,
    &s_0^{(0)}=\max\{\nu_1,\nu_2\},\\
    z_s^{(1)}=Z(0,s,s),
    &\nu_1=0,
    &s_0^{(1)}=\max\{\nu_2,\nu\},\\
    z_s^{(2)}=Z(s,0,s),
    &\nu_2=0,
    &s_0^{(2)}=\max\{\nu_1,\nu\}.
  \end{array}
  \label{eq:diagonal-sequences}
\end{equation}
Only sequences satisfying the spin parities are present. Their initial values
are supplied by the seed or the minimal boundary families.

With real $r$ factors as in \Cref{eq:real-generator-factors}, all three
recurrences can be written
\begin{equation}
  \mathcal L_s^{(a)}z_{s+1}^{(a)}
  =
  \epsilon_a\mathcal H_s^{(a)}z_s^{(a)}
  -
  \mathcal P_s^{(a)}z_{s-1}^{(a)},
  \qquad
  \epsilon_0=-1,\quad
  \epsilon_1=\epsilon_2=1.
  \label{eq:diagonal-recurrence}
\end{equation}
Writing $f_s^{(a)}$ for the corresponding sequence of $\mathcal F$ values, a
diagonal step increases $q$ by two. The real recurrence is therefore
\begin{equation}
  \mathcal L_s^{(a)}f_{s+1}^{(a)}
  =
  -\epsilon_a\mathcal H_s^{(a)}f_s^{(a)}
  -\mathcal P_s^{(a)}f_{s-1}^{(a)}.
  \label{eq:real-diagonal-recurrence}
\end{equation}
The coefficient families $\mathcal L_s^{(a)},\mathcal H_s^{(a)},\mathcal
P_s^{(a)}$ are unchanged. The existing rules for absent predecessors and
zero-spin quotients also apply to this real form.

For the coupled-spin-zero sequence,
\begin{align}
  \mathcal L_s^{(0)}
  &=
  \frac{2(s+1)}
  {\sqrt{(2s+1)(2s+3)}}\,
  r_1(s+1)r_2(s+1),
  \notag\\
  \mathcal P_s^{(0)}
  &=
  \frac{2s}
  {\sqrt{(2s-1)(2s+1)}}\,
  r_1(s)r_2(s),
  \notag\\
  \mathcal H_s^{(0)}
  &=
  8s^2+8s+4-4\nu_1^2-4\nu_2^2
  +4\rho_1^2+4\rho_2^2-4\rho^2
  \notag\\
  &\hspace{1cm}
  -\frac{8\nu_1\rho_1\nu_2\rho_2}{s(s+1)}.
  \label{eq:diagonal-zero-coupled}
\end{align}

For the first-external-spin-zero sequence,
\begin{align}
  \mathcal L_s^{(1)}
  &=
  \frac{2(s+1)}{2s+1}\,
  r_2(s+1)r(s+1),
  \notag\\
  \mathcal P_s^{(1)}
  &=
  \frac{2s}{2s+1}\,
  r_2(s)r(s),
  \notag\\
  \mathcal H_s^{(1)}
  &=
  8s^2+8s+4-4\nu_2^2-4\nu^2
  -4\rho_1^2+4\rho_2^2+4\rho^2
  \notag\\
  &\hspace{1cm}
  -\frac{8\nu_2\rho_2\nu\rho}{s(s+1)}.
  \label{eq:diagonal-zero-first}
\end{align}

For the second-external-spin-zero sequence,
\begin{align}
  \mathcal L_s^{(2)}
  &=
  \frac{2(s+1)}{2s+1}\,
  r_1(s+1)r(s+1),
  \notag\\
  \mathcal P_s^{(2)}
  &=
  \frac{2s}{2s+1}\,
  r_1(s)r(s),
  \notag\\
  \mathcal H_s^{(2)}
  &=
  8s^2+8s+4-4\nu_1^2-4\nu^2
  +4\rho_1^2-4\rho_2^2+4\rho^2
  \notag\\
  &\hspace{1cm}
  -\frac{8\nu_1\rho_1\nu\rho}{s(s+1)}.
  \label{eq:diagonal-zero-second}
\end{align}

At the first step $s=s_0^{(a)}$, the predecessor $z_{s-1}^{(a)}$ is absent:
$\mathcal P_s^{(a)}$ is set to zero without evaluating its displayed
expression. This is essential for $s_0^{(0)}=\tfrac12$, where the formal
denominator $\sqrt{2s-1}$ vanishes. At $s=0$, the quotient in
$\mathcal H_s^{(a)}$ is also assigned its guarded value zero. The signs $\epsilon_a$
arise from $R_{\mathrm A}=-\ii r$ and the different signs in Anderson's three
exceptional relations.

\subsection{Traversal and spectral-node execution}

The computation initializes the positive real seed
\Cref{eq:positive-real-seed}, fills the required minimal boundary segment, and
prepares the exceptional diagonals using \Cref{eq:real-diagonal-recurrence}.
These cells are protected from subsequent updates.

The remaining physical targets $\bm t=(J_1,J_2,J)$ are visited in increasing
$J_1$, then increasing $J_2$, then increasing $J$, with unit steps. For each
target, all admissible general branches are retained. Branch $r$ is evaluated
at the center $\bm t-\bm e_r$, so every retained relation predicts the same
target.

A branch is used only when its leading coefficient is nonzero. Inadmissible
predecessor terms are omitted before evaluating their coefficients. All
predecessors required by the retained branches have already been visited in
this ordering. The separately prepared boundaries cover the cells for which
the general updates are unavailable.

Each weight in \Cref{eq:recurrence-weighted-combination} depends only on the
target spin and its representation. We precompute the external weights for
each spin pair and the coupled weight for each spin and spectral node.

At fixed external representations, $\nu$ and table bounds, we prepare the
predecessor addresses and all factors independent of $\rho$ once. The
remaining factors use affine functions of $\rho$, $Q(J;\rho,\nu)$, their
inverses and adjacent ratios.

A fused kernel computes the active predictions using one real table and writes
one target value. In the three-branch interior there are nine distinct
predecessor cells. Operations are evaluated over contiguous tiles of spectral
nodes while preserving the dependency order of the spin traversal.

Stacking the table in traversal order gives $F=AF+b$, including the seed and
boundary updates. Since $A$ is strictly lower triangular, a reverse sweep
solves $(I-A)^\top z=e_t$ for the coordinate vector of any target $t$. For a
computed table $\widehat F$ with residual $r=(I-A)\widehat F-b$ evaluated in
exact arithmetic,
\[
  |\widehat F_t-F_t|=|z^\top r|\leq \|z\|_1\|r\|_\infty.
\]
Taking $r_p=\operatorname{sgn}(z_p)$ attains equality, so $\|z\|_1$ is the
worst-case amplification factor at this target, with no assumption of
independent errors.

\section{Polynomial structure and construction of the adapted Gaussian rules}
\label{app:adapted-gaussian}

This appendix gives the normalization underlying the degree bound and the
numerical construction of the positive Gaussian rules. All spins are physical
spins, and products over spin labels advance in unit steps. The external
continuous labels are $\rho_a=\gamma(j_a+\eta)$, with $\eta\in\{0,1\}$. The
integration variable $\rho$ remains independent.

\subsection{Polynomial normalization and degree}

Consider either pair $(a,b)=(1,2)$ or $(3,4)$ at fixed $\nu$. Write
$s=(\ell_a,\ell_b,J)$ and $s_0=(j_a,j_b,J_{0,ab})$, where
$J_{0,ab}=\max\{|j_a-j_b|,\nu\}$. Introduce
\begin{align}
  \Delta(x,y,z)^2
  &=
  \frac{(x+y-z)!(x-y+z)!(-x+y+z)!}
       {(x+y+z+1)!},
  \notag\\
  A_s
  &=
  \frac{\sqrt{d_{\ell_a}d_{\ell_b}}}
       {\Delta(\ell_a,\ell_b,J)},
  \notag\\
  \mathcal L_a(\ell_a)
  &=
  \prod_{u=j_a+1}^{\ell_a}
  \sqrt{(u^2-j_a^2)(u^2+\rho_a^2)},
  \qquad
  U_\nu(J)=\frac{(J-\nu)!(J+\nu)!}{(2\nu)!},
  \notag\\
  c_s
  &=
  \frac{A_s}
  {\mathcal L_a(\ell_a)\mathcal L_b(\ell_b)\sqrt{U_\nu(J)}}.
  \label{eq:gauss-polynomial-normalization}
\end{align}
Empty products equal one. All these factors are independent of the integration
variable $\rho$.

Let $\mathcal Q_0^{ab}$ denote the seed normalization \Cref{eq:min-prefactor}
for the chosen pair, and put
\begin{equation}
  C_{ab,\nu}
  =
  \frac{
   \sqrt{d_{j_a}d_{j_b}d_{J_{0,ab}}}\,
   \mathcal Q_0^{ab}\sqrt{U_\nu(J_{0,ab})}
  }{
   \pi\sqrt2\,A_{s_0}
   |\Gamma(1+j_a+\ii\rho_a)
    \Gamma(1+j_b+\ii\rho_b)|
  }.
  \label{eq:gauss-polynomial-constant}
\end{equation}
The factorization is
\begin{equation}
  \mathcal F_s^{ab}(\nu,\rho)
  =
  C_{ab,\nu}c_s
  \frac{E_{ab,\nu}(\rho)}{G_J(\rho)}
  P_s^{ab}(\rho),
  \qquad
  P_{s_0}^{ab}=1.
  \label{eq:gauss-polynomial-factorization-app}
\end{equation}
Thus the normalization used in the main text is $C_{ab}(s)=C_{ab,\nu}c_s$. At
the seed, the factors $A_{s_0}$ and $\sqrt{U_\nu(J_{0,ab})}$ cancel,
recovering \Cref{eq:positive-real-seed}.

The Gamma recurrence gives
\begin{equation}
  \frac{G_J(\rho)}{G_{J-1}(\rho)}
  =
  \sqrt{J^2+\rho^2},
  \qquad
  \prod_{u=\nu+1}^{J}Q(u;\rho,\nu)
  =
  \sqrt{U_\nu(J)}
  \frac{G_J(\rho)}{G_\nu(\rho)}.
  \label{eq:gauss-gamma-ladder}
\end{equation}
Substituting the factorization into the real recurrence removes the spectral
square roots. For example,
\[
  Q(J;\rho,\nu)\frac{G_J(\rho)}{G_{J-1}(\rho)}
  =
  \sqrt{J^2-\nu^2}\,(J^2+\rho^2).
\]
This is a quadratic polynomial in $\rho$ multiplied by a factor independent of
$\rho$. In the coupled-spin branch, division by $Q(J;\rho,\nu)$ cancels the
corresponding Gamma ratio. The remaining normalization factors remove the
spin-dependent ladder and triangle roots.

Define
\[
  m_s=(\ell_a-j_a)+(\ell_b-j_b)+J-J_{0,ab}.
\]
Affine spectral coefficients multiply predecessors with degree bound $m_s-1$,
while quadratic spectral coefficients multiply predecessors with bound at most
$m_s-2$. Induction therefore gives
\begin{equation}
  \deg P_s^{ab}\leq m_s.
  \label{eq:gauss-pair-degree-app}
\end{equation}

The minimal triangle-boundary transfers raise one external spin and lower $J$.
Their Gamma ratio cancels the spectral ladder factor, leaving the degree bound
unchanged. The exceptional zero-spin diagonals raise two labels per step and
have spectral dependence of degree at most two after normalization. They
therefore obey the same bound.

The result also covers admissible targets with $J<J_{0,ab}$. The triangle
inequality implies
\[
  J+(\ell_a-j_a)+(\ell_b-j_b)\geq |j_a-j_b|,
\]
while $J\geq\nu$, so $m_s\geq0$.

Adding the four pair-degree bounds and the degree two of $\rho^2+\nu^2$ gives
\[
  2+N_{\mathrm{lift}}+2i+2k-2J_{0,12}-2J_{0,34}.
\]
The conversion to the common weight $\omega_{\nu;I,K}$ adds polynomial degrees
$2(I-i)$ and $2(K-k)$. This proves \Cref{eq:gaussian-block-degree}.

The polynomial representation is used to select the rule. The production
kernel evaluates the real coupling tables directly. All exact recurrence
branches give the same polynomial, so their weighted combination preserves
this structure in exact arithmetic.

\subsection{Finite support and the auxiliary measure}

The implementation constructs the rule on $[-R,R]$, with
\begin{equation}
  \begin{split}
    R={}&
    \gamma\bigl[\max\{j_1+j_2,j_3+j_4\}+2\eta\bigr]
    \\
    &+
    \max\left\{
    40,\,
    \frac{3}{2\pi}
    \left[
     22+N_{\mathrm{lift}}^{\max}+2I+2K+2\sum_{a=1}^{4}j_a
    \right]
    \right\}.
  \end{split}
  \label{eq:gauss-radius}
\end{equation}
Gamma asymptotics give
\begin{equation}
  \omega_{\nu;I,K}(\rho)
  \sim
  C_\pm|\rho|^{\beta_\nu}e^{-2\pi|\rho|},
  \qquad
  \beta_\nu
  =
  2\sum_a j_a+2J_{0,12}+2J_{0,34}-2I-2K-2.
  \label{eq:gauss-tail}
\end{equation}
Since $\beta_\nu+D_\nu=2\sum_a j_a+N_{\mathrm{lift}}^{\max}$, the maximal
polynomial tail power is independent of the spectral sector. This motivates a
common radius. The numerical constants in \Cref{eq:gauss-radius} provide an
implemented margin, rather than a certified relative-error bound.

Use the scaled coordinate $x=\rho/R$. The auxiliary measure uses 16-point
Gauss--Legendre panels of physical width at most two. Panel boundaries include
zero, the Gamma centers, and nearby offsets by one within the integration
interval. For a panel of center $c$ and half-width $h$, the nodes and positive
masses are
\begin{equation}
  \rho_m=c+h\xi_m,
  \qquad
  x_m=\rho_m/R,
  \qquad
  W_m=h\,w_m^{\mathrm{GL}}\,
       \omega_{\nu;I,K}(\rho_m).
  \label{eq:gauss-auxiliary-masses}
\end{equation}
Only the analytic weight is evaluated on this auxiliary mesh. Lifted coupling
tables are evaluated at the final Gaussian nodes.

Logarithmic evaluation gives the total mass $M_0=\sum_mW_m$ and normalized
masses $\eta_m=W_m/M_0$. The physical panel width already supplies the
integration Jacobian.

\subsection{Jacobi coefficients, nodes, and weights}

Let $p_k$ be orthonormal for the normalized discrete measure, with $p_0=1$,
and define $u_m^{(k)}=\sqrt{\eta_m}\,p_k(x_m)$. Starting from $u_m^{(-1)}=0$
and $\beta_0=0$, the discrete Stieltjes recurrence is
\begin{align}
  \alpha_k
  &=
  \sum_m x_m\bigl(u_m^{(k)}\bigr)^2,
  \notag\\
  v_m
  &=
  (x_m-\alpha_k)u_m^{(k)}
  -\beta_k u_m^{(k-1)},
  \notag\\
  \beta_{k+1}
  &=
  \sqrt{\sum_m v_m^2},
  \qquad
  u_m^{(k+1)}=v_m/\beta_{k+1}.
  \label{eq:gauss-stieltjes}
\end{align}
The reductions use compensated summation. For extreme mass ranges, local
recurrence components are represented by a double-precision mantissa and an
integer power-of-two exponent. This extends the exponent range without
increasing mantissa precision.

For $n=n_\nu$, the Jacobi matrix has diagonal $\alpha_0,\ldots,\alpha_{n-1}$
and off-diagonal $\beta_1,\ldots,\beta_{n-1}$. Its eigenvalues $z_q$ give
$\rho_q=Rz_q$. The included tridiagonal QL/QR solver is based on
DSTERF~\cite{LAPACKDSTERF} and requires no external LAPACK linkage.

The Christoffel formula gives the physical weights:
\begin{equation}
  \lambda_q
  =
  \frac{M_0}
  {\displaystyle\sum_{k=0}^{n-1}p_k(z_q)^2}.
  \label{eq:gauss-christoffel}
\end{equation}
Polynomial values and sums of squares are scaled during evaluation. The factor
used in booster assembly is evaluated as
\begin{equation}
  \frac{\lambda_q}{\omega_{\nu;I,K}(\rho_q)}
  =
  \exp\left[
   \log M_0
   -\log\sum_{k=0}^{n-1}p_k(z_q)^2
   -\log\omega_{\nu;I,K}(\rho_q)
  \right].
  \label{eq:gauss-harvesting-ratio}
\end{equation}
No additional factor of $R$ is required.

\subsection{Sharing construction across spectral sectors}

The allowed sectors are split into two interlaced families, within which $\nu$
advances by two and the Gamma-shape changes are integers. A parent measure
uses the componentwise minimum of the eight numerator shapes in its family.
Each physical sector is reached by multiplication by positive quadratics using
\Cref{eq:gaussian-positive-modification}.

In scaled coordinates, one modification has the form
\begin{equation}
  \dd\mu'(x)
  =
  C\bigl[(x-t)^2+s^2\bigr]\dd\mu(x),
  \qquad
  C=R^2/4,\quad t=b/R,\quad s=2a/R>0.
  \label{eq:gauss-measure-modification}
\end{equation}
For a parent Jacobi matrix $\mathsf J_m$ of order $m$, we compute the shifted
QR factorization
\[
  \mathsf J_m-(t+\ii s)\mathsf I=\mathsf Q\mathsf U,
  \qquad \mathsf U^*\mathsf U=(\mathsf J_m-t\mathsf I)^2+s^2\mathsf I,
\]
with $\mathsf U$ upper triangular and its diagonal real and positive. This
avoids the subtractive pivots of a direct Cholesky update. Since the first
column of $\mathsf Q$ is $[\mathsf J_m-(t+\ii s)\mathsf I]\bm e_0/U_{00}$, the
spectral weight at each eigenvalue $x$ in the normalized measure is multiplied
by $[(x-t)^2+s^2]/U_{00}^2$. The updated total mass and Jacobi matrix are
therefore
\begin{align}
  M'_0 &= C\,U_{00}^2 M_0,
  \label{eq:gauss-modified-mass}\\
  \mathsf J'_{m-1}
  &= [\mathsf Q^*\mathsf J_m\mathsf Q]_{m-1}
   = [\mathsf U\mathsf J_m\mathsf U^{-1}]_{m-1},
  \label{eq:gauss-modified-jacobi}
\end{align}
where $[\cdot]_{m-1}$ denotes the leading principal block of order $m-1$. The
parent rule is exact through degree $2m-1$. Multiplication by the quadratic
leaves exact moments through degree $2m-3$, enough to construct the modified
rule of order $m-1$. We only need the tridiagonal entries. Writing
$d_k=U_{kk}$, $h_k=\beta_{k+1}U_{k,k+1}/d_k$ and $h_{-1}=0$, we use
\[
  \alpha'_k=\alpha_k+h_k-h_{k-1}\quad(0\le k\le m-2),\qquad
  \beta'_k=\beta_k\,d_k/d_{k-1}\quad(1\le k\le m-2).
\]

The parent order is therefore padded by the number of modifications required
along each path to a physical sector. Common transformation prefixes and
completed rules are reused. This construction updates the
orthogonal-polynomial recurrence of the measure, rather than interpolating
coupling coefficients or booster values.

\subsection{Scope of polynomial exactness}

In exact arithmetic, the constructed $n$-point rule is exact through degree
$2n-1$ for its defining positive discrete measure. The finite interval and
auxiliary mesh approximate the full continuous measure. The implemented
booster therefore retains truncation, discretization, rule-construction,
coupling-recurrence, and summation errors. Independent numerical comparisons
are required to assess the resulting booster and amplitude accuracy.

\section{Normalization and boundary cases for Wigner sequences}
\label{app:wigner-recurrences}

We use the three-term coefficients of Refs.~\cite{Schulten1975,Luscombe1998}
in the ordering of \Cref{eq:wigner-three-term}. All formulas use physical
labels. The code stores twice each label as an integer, so a recurrence step
increments the stored index by two.

For $f_q^{(6)}$ in \Cref{eq:sixj-sequence}, the fixed triples $(a,c,e)$ and
$(b,c,d)$ must be admissible, with $q+a+b,q+d+e\in\mathbb Z$. For $g_q^{(3)}$
in \Cref{eq:threej-magnetic-sequence}, we require an admissible $(a,b,c)$,
$|M|\leq c$ and $c-M,a-q,b-M+q\in\mathbb Z$. A third family varies the first
spin at fixed magnetic numbers,
\begin{equation}
  f_q^{(3)}=\threej{q}{a}{b}{-m-n}{m}{n},
  \qquad \max\{|a-b|,|m+n|\}\leq q\leq a+b,
  \qquad q+a+b\in\mathbb Z,
  \label{eq:threej-spin-sequence}
\end{equation}
where $|m|\leq a$, $|n|\leq b$ and $a-m,b-n\in\mathbb Z$.

\paragraph{Endpoint propagation.}
The inward ratios from the upper and lower endpoints, respectively, are
\begin{equation}
  r_q=\frac{w_q}{w_{q-1}}=-\frac{C_q}{B_q+A_qr_{q+1}},
  \qquad
  s_q=\frac{w_q}{w_{q+1}}=-\frac{A_q}{B_q+C_qs_{q-1}}.
  \label{eq:wigner-ratios}
\end{equation}
The terms outside the interval drop out since $A_{q_{\max}}=0$ and
$C_{q_{\min}}=0$. We continue each ratio sweep while the ratios remain bounded
and their denominators are numerically resolved. We reconstruct the tails from
these ratios relative to the interior values, where the linear recurrence can
pass through zeros. For example, if the forward ratio
$w_{q_{\min}+1}/w_{q_{\min}}$ vanishes, its reciprocal $s_{q_{\min}}$ is
undefined. We then start the linear recurrence with
$(w_{q_{\min}},w_{q_{\min}+1})=(1,0)$ up to an overall scale.

For either sequence in spin, the lower endpoint equation degenerates at
$q_{\min}=0$. Writing $\tau_s=s(s+1)$, the first step for sequences with at
least two entries is then
\begin{align}
  \frac{f_1^{(6)}}{f_0^{(6)}}&=
  \frac{\tau_c-\tau_a-\tau_d}{2\sqrt{\tau_a\tau_d}},
  &&a=b,\quad d=e,
  \label{eq:sixj-zero-boundary}\\
  \frac{f_1^{(3)}}{f_0^{(3)}}&=\frac{m}{\sqrt{\tau_a}},
  &&a=b,\quad n=-m.
  \label{eq:threej-zero-boundary}
\end{align}

\paragraph{Scale and phase.}
For each family we impose $\sum_q p_q w_q^2=1$ over the complete admissible
range. The weights and upper-endpoint signs are given by
\begin{equation}
  \begin{array}{c|ccc}
    w_q & f_q^{(6)} & g_q^{(3)} & f_q^{(3)} \\
    \hline
    p_q & d_qd_c & d_c & d_q \\
    \operatorname{sgn} w_{q_{\max}} &
    (-1)^{a+b+d+e} & (-1)^{a-b+M} & (-1)^{a-b+m+n}
  \end{array} .
  \label{eq:wigner-normalization}
\end{equation}
These conditions also determine single-entry sequences directly.

\section{Operation counts for the CPU contractions}
\label{app:contraction-counts}

\subsection{Dependence on the requested output}
\label{app:output-costs}

To derive \Cref{tab:contraction-complexity}, keep $n_x$ and $n_{i_1}$ explicit
and let $b$ be the number of values retained on each of the four boundary
indices $i_2,\ldots,i_5$ during assembly. We take $b=1$ for a single component
and $b=m$ for the full tensor. Projecting a booster first leaves a single
vector in $k_a$ for each choice of its virtual-spins, so the direct coherent
calculation has $b=1$ and $n_{i_1}=m$. The virtual-intertwiners still have $m$
values each. We count each real or complex multiplication once and omit
additions.

For each $\bm\ell$, the $15j$ tensor in \nextfoam\ has $n_{i_1}m^4$ entries.
Each requires a product of five $6j$ symbols for every $x$ in \Cref{eq:15j}.
Each successive booster contraction replaces a virtual index of size $m$ by a
boundary index of size $b$. After $s$ such contractions the intermediate
tensor has $n_{i_1}b^s m^{4-s}$ entries, each formed by a dot product of
length $m$. Summing these costs gives
\begin{equation}
  O\!\left(n_{i_1}d^6
   \left[n_xm^4+\sum_{s=1}^{4} b^s m^{5-s}\right]\right).
  \label{eq:cost-next-assembly}
\end{equation}
For a coherent amplitude obtained by projecting the full tensor, $b=n_{i_1}=m$
in this expression. Contracting the five boundary vectors successively adds
$m^5+m^4+m^3+m^2+m$ multiplications after the sum over $\bm\ell$.

For \foam, fix $(x,i_1)$. Each outer branch initially carries one boundary
index and forms $b$ vectors of length $m$ for each of $d^3$ triples of
virtual-spins. The sum over $k_5$ or $k_2$ takes $O(m^2)$ multiplications per
vector. Attaching the next booster leaves $b^2$ columns on each branch. For
each choice of $(\bm q,\ell_{25})$ the two arrays $R$ and $L$ thus have size
$m\times b^2$. Each of their entries sums $d$ products. Finally, forming
$D_R=\mathsf C^T R$ requires $m^2b^2$ multiplications and forming $D_R^T L$
requires $mb^4$. Including the ranges of $x$ and $i_1$ gives
\begin{equation}
  O\!\left(n_x n_{i_1}
  \left[bm^2d^3+b^2md^5+(b^2m^2+b^4m)d^4\right]\right).
  \label{eq:cost-foam-assembly}
\end{equation}
For the direct coherent amplitude we add the four projections of
\Cref{eq:Bprojection}, each costing $m^2d^3$ multiplications, and the final
contraction with $C_1$. Setting $n_x=m$ and $n_{i_1}=1$ for a single component
or $n_{i_1}=m$ otherwise recovers the counts in
\Cref{tab:contraction-complexity}.

\subsection{Reuse in the direct coherent contraction}
\label{sec:reuse-cost}

For the two direct CPU contractions in \Cref{sec:controlled-benchmark}, we
count multiplications at fixed $(x,i_1)$ after projecting the boosters. With
$d=\Dl+1$ values per virtual-spin, treating the $d^6$ configurations
separately repeats three steps for each one. Forming $T_1$ and $T_2$ costs
$2(m^2+m)$ multiplications, applying the remaining two boosters costs $2m$,
and the central bilinear product costs $m^2+m$.

With reuse, each outer vector depends on only three virtual-spins. For each of
the $d^4$ choices of $(\bm q,\ell_{25})$, we sum over $\ell_{45}$ on the left
and $\ell_{23}$ on the right before combining the branches
(\Cref{eq:fixed-L,eq:fixed-R}). These two sums cost $2md$ multiplications and
reduce $d^2$ central products to one. The resulting counts are
\begin{align}
  N_{\mathrm{sep}} &= (3m^2+5m)d^6,
  \label{eq:count-separate}\\
  N_{\mathrm{reuse}} &= 2(m^2+m)d^3 + 2md^5 + (m^2+m)d^4.
  \label{eq:count-reused}
\end{align}

\section{Second-order stationary-phase coefficients}
\label{app:nnlo}

This appendix specifies the NNLO calculation used in \Cref{sec:physics}. The
spins are fixed rather than summed over, the coherent intertwiners are
unnormalized, and $\rho_f=\gamma(\lambda j_f^{(0)}+\eta)$. The coefficients
below describe the untruncated vertex.

\subsection{Action, measure, and local coordinates}

Fix $g_1=I$ and write $\langle v,w\rangle=v^\dagger w$ and
$J(z_0,z_1)=(-\bar z_1,\bar z_0)$. For $f=(a,b)$, set $Z_{ab}=g_a^\dagger z_{ab}$,
$Z_{ba}=g_b^\dagger z_{ab}$ and $N_{ab}=\langle Z_{ab},Z_{ab}\rangle$. In the
normalization of Ref.~\cite{Han2020NLO},
\begin{align}
  W_{\eta,\infty}(\lambda)
  &=\prod_{a<b}\frac{2\lambda j_{ab}^{(0)}+1}{\pi}
    \int\dd^{44}x\,u_\eta(x)e^{\lambda S_0(x)},
  \label{eq:nnlo-integral}\\
  S_0&=\sum_{a<b}j_{ab}^{(0)}
  \left[2\log\frac{\langle Z_{ab},\xi_{ab}\rangle
                          \langle J\xi_{ba},Z_{ba}\rangle}
                         {\sqrt{N_{ab}N_{ba}}}
        +\ii\gamma\log\frac{N_{ba}}{N_{ab}}\right].
  \label{eq:nnlo-action}
\end{align}
The integral includes the required patches. Around a chosen saddle use six
real variables for each free group and two for each projective spinor:
\begin{equation}
  \begin{aligned}
    g_c&=g_{c\star}
    \begin{pmatrix}a_c&b_c\\c_c&(1+b_cc_c)/a_c\end{pmatrix},
    &z_f&=z_{f\star}+(r_f+\ii s_f)Jz_{f\star},\\
    a_c&=1+x_{c1}+\ii x_{c2},
    &b_c&=x_{c3}+\ii x_{c4},\qquad c_c=x_{c5}+\ii x_{c6}.
  \end{aligned}
  \label{eq:nnlo-chart}
\end{equation}
Here $z_{f\star}$ is unit normalized. The Haar density is
$\dd^6x_c/(16\pi^4|a_c|^2)$ and the homogeneous projective two-form is
$\dd r_f\dd s_f$. Consequently
\begin{equation}
  \ell_\eta:=\log u_\eta
  =-4\log(16\pi^4)-\sum_{c=2}^5\log|a_c|^2
   -\sum_{a<b}\log(N_{ab}N_{ba})+\eta T,
  \label{eq:nnlo-density}
\end{equation}
with $T$ from \Cref{eq:large-spin-map-insertion}. The variable measure factors
must be differentiated along with the action.

The saddle inputs can be constructed without rounding tabulated normals.
Choose
\[
  \begin{aligned}
    \sqrt3\,\bm u_2&=(1,1,1),
    &\sqrt3\,\bm u_3&=(1,-1,-1),\\
    \sqrt3\,\bm u_4&=(-1,1,-1),
    &\sqrt3\,\bm u_5&=(-1,-1,1).
  \end{aligned}
\]
For the Euclidean geometry take $V_1=(1,\bm0)$ and $V_a=(-1/4,\sqrt{15}\bm
u_a/4)$. Normalize $\bm v_{ab}=V_a^0\bm V_b-V_b^0\bm V_a+ \bm
V_a\mathbin\times\bm V_b$ and choose $z_{ab\star}$ as the positive eigenspinor
of $\widehat{\bm v}_{ab}\cdot\bm\sigma$. One saddle has all $g_a=I$ and
$\xi_{ab}=J\xi_{ba}=z_{ab\star}$; the other has $g'_a=U_1^\dagger U_a$, where
$U_a=V_a^0I+\ii\bm V_a\cdot\bm\sigma$. For the Lorentzian geometry put
$v_1=\operatorname{arcosh}(5/\sqrt{22})$, $v_2=\operatorname{arcosh}(13/11)$
and $g_a=\exp[(v_1+\ii\pi)\bm u_a\cdot\bm\sigma/2]$ for $a>1$. With
$M_a=g_ag_a^\dagger$, the unit generalized eigenvector
$M_bz_{ab\star}=rM_az_{ab\star}$ uses $r=e^{v_1}$ on $1a$ faces and
$r=e^{-v_2}$ on the other faces. Normalizing $g_a^\dagger z_{ab\star}$ and
$g_b^\dagger z_{ab\star}$ gives $\xi_{ab}$ and $J\xi_{ba}$. The opposite
saddle has $g'_a=g_a^{-1}$. In either geometry its spinor is proportional to
$(g_a^{\prime\dagger})^{-1}\xi_{ab}$. These constructions describe the
geometries of Ref.~\cite{Dona2019} in local frames adapted to differentiation.

\subsection{Gaussian contractions through NNLO}

Center the coordinates at the saddle and set $H=\partial^2S_0(0)$,
$G=-H^{-1}$, and $t=\lambda^{-1/2}$. The Hessian is complex symmetric and
nondegenerate for the geometries considered~\cite{KaminskiSahlmann2019}.
Define the bilinear Gaussian average by
\begin{equation}
  \big\langle e^{q^Ty}\big\rangle_G=e^{q^TGq/2}.
  \label{eq:nnlo-gaussian}
\end{equation}
It is obtained from $e^{y^THy/2}$ by a damped Gaussian continuation. Wick
pairs are $\langle y_i y_j\rangle_G=G_{ij}$; there is no complex conjugation.
Let
\begin{equation}
  A_r(y)=\frac{\partial_{i_1}\cdots\partial_{i_r}S_0(0)}{r!}
  y_{i_1}\cdots y_{i_r},\quad
  L_r(y)=\frac{\partial_{i_1}\cdots\partial_{i_r}\ell_\eta(0)}{r!}
  y_{i_1}\cdots y_{i_r},\qquad B_r=L_r+A_{r+2}.
  \label{eq:nnlo-taylor-polynomials}
\end{equation}
For $r=1,\ldots,4$, the residual exponential is
$\exp(tB_1+t^2B_2+t^3B_3+t^4B_4+\cdots)$. Odd powers integrate to zero. The
even coefficients are
\begin{align}
  \kappa_1&=\left\langle B_2+\tfrac12B_1^2\right\rangle_G,
  \label{eq:nnlo-kappa1}\\
  \kappa_2&=\left\langle
  B_4+B_1B_3+\tfrac12B_2^2+\tfrac12B_1^2B_2+\tfrac1{24}B_1^4
  \right\rangle_G.
  \label{eq:nnlo-kappa2}
\end{align}
The five terms in \Cref{eq:nnlo-kappa2} correspond to the partitions of four
in the exponential expansion. Expanding each $B_r$ gives twenty Gaussian
averages. Equivalently, for $R=S_0-S_0(0)-x^THx/2$ and
$\mathcal D=G_{ij}\partial_i\partial_j$,
\begin{equation}
  u_\eta(0)\kappa_2=
  \left[\frac{\mathcal D^2u_\eta}{8}
  +\frac{\mathcal D^3(Ru_\eta)}{48}
  +\frac{\mathcal D^4(R^2u_\eta)}{768}
  +\frac{\mathcal D^5(R^3u_\eta)}{23040}
  +\frac{\mathcal D^6(R^4u_\eta)}{1105920}\right]_{x=0}.
  \label{eq:nnlo-differential-operator}
\end{equation}
This is the second-order specialization of the stationary-phase operator in
Ref.~\cite{Han2020NLO}, expressed for $e^{\lambda S_0}$. The condition
$R=O(\|x\|^3)$ limits the required derivatives of $S_0$ to order six and those
of $u_\eta$ to order four.

Each endpoint depends on at most eight real coordinates. Its logarithms are
expanded as truncated multivariate Taylor series, and the global Hessian is
inverted before contracting these local derivatives. The contractions on an
index set $I$ use the block $G_{II}$ of this full inverse. Internal Wick pairs
allow the fifth- and sixth-order derivatives to be reduced locally, leaving
global tensors of rank at most four. For tensors with degrees $d_a$, $l_a$
internal pairs, and $m_{ab}$ pairs between tensors, the multiplicity is
\begin{equation}
  M=\frac{\prod_a d_a!}
  {\prod_a 2^{l_a}l_a!\prod_{a<b}m_{ab}!},\qquad
  2l_a+\sum_{b\ne a}m_{ab}=d_a.
  \label{eq:nnlo-wick-multiplicity}
\end{equation}
The multiplicities sum to $(2m-1)!!$ for a degree-$2m$ moment. In particular,
the four-cubic term has $10395$ pairings grouped into $47$ patterns for four
labelled tensors. The exponential factors in \Cref{eq:nnlo-kappa2} are applied
separately.

\subsection{Normalization and numerical coefficients}

The local Gaussian contributes $\lambda^{-22}$, and the face dimensions
contribute $\lambda^{10}P(\lambda)$, giving $\lambda^{-12}$. Let $h_k$ be the
eigenvalues of $-H$ and define $D_H=\tfrac12\sum_{k=1}^{44}\log h_k$ by
continuation from the damped Gaussian, and
$U_\star=-\sum_{a<b}\log(N_{ab}N_{ba})|_\star$. Summing the $2^4$ independent
central copies once gives
\begin{equation}
  C_{0,+}=\frac{2^{10}}{\pi^4}
  \left(\prod_{a<b}2j_{ab}^{(0)}\right)e^{U_\star-D_H},\qquad
  C_{\eta,+}=C_{0,+}e^{\eta T(x_+)},\qquad
  \mathcal A=2|C_{0,+}|,\quad \delta_\eta=\arg C_{\eta,+}.
  \label{eq:nnlo-leading-normalization}
\end{equation}
The factor two in $\mathcal A$ combines the conjugate orientations. The
individual eigenvalue logarithms fix the Gaussian branch; the principal square
root of their multiplied determinant can lose a sign.
\Cref{tab:nnlo-coefficients,tab:nnlo-leading} specify the orientation
associated with $e^{+\ii\theta}$ in \Cref{eq:large-spin-expansion}. The
opposite orientation has conjugate coefficients.

\begin{table}[htbp]
  \centering
  \small
  \begin{tabular}{lrrll}
    \toprule
    Boundary & $\gamma$ & $\eta$ & $\kappa_1$ & $\kappa_2$\\
    \midrule
    Euclidean & 1.2 & 0 & $-5.01801838+0.93163280\ii$ & $9.61827200-3.11012833\ii$\\
             & 1.2 & 1 & $-19.18195280+0.93163280\ii$ & $196.63383822-16.13446274\ii$\\
             & 2 & 0 & $-2.18154297+0.96877535\ii$ & $1.87228414-0.89058613\ii$\\
             & 2 & 1 & $-21.38154297+0.96877535\ii$ & $248.24915914-19.37778801\ii$\\
    Lorentzian & 1.2 & 0 & $-4.83312417-4.18913021\ii$ & $7.39518772+32.35942110\ii$\\
             & 1.2 & 1 & $1.39427829+0.12596681\ii$ & $-9.00686641-2.15159600\ii$\\
             & 2 & 0 & $-4.59380949-4.54975839\ii$ & $-5.19891761+42.13433716\ii$\\
             & 2 & 1 & $5.44418782+5.63256092\ii$ & $-5.84689985+0.68283418\ii$\\
    \bottomrule
  \end{tabular}
  \caption{Rounded saddle coefficients with $P(\lambda)$ kept exact. The
    $\eta=1$ rows are used in \Cref{fig:large-spin-asymptotics}. Values are
    obtained from derivatives of the untruncated vertex integrand.}
  \label{tab:nnlo-coefficients}
\end{table}

\begin{table}[htbp]
  \centering
  \small
  \begin{tabular}{lrrrrr}
    \toprule
    Boundary & $\gamma$ & $\mathcal A$ & $\omega$ & $\delta_0$ & $\delta_1$\\
    \midrule
    Euclidean & 1.2 & $5.30505412265\times10^{-7}$ & $-0.307395051085$ & $0$ & $0$\\
             & 2   & $7.16487719398\times10^{-9}$ & $-0.307395051085$ & $0$ & $0$\\
    Lorentzian & 1.2 & $1.27311930124\times10^{-15}$ & $0.115540195004$ & $1.111029826611$ & $-1.432981972804$\\
             & 2   & $1.16714382628\times10^{-17}$ & $0.192566991673$ & $1.588399580342$ & $-2.651620085349$\\
    \bottomrule
  \end{tabular}
  \caption{Leading amplitudes and display angles, in radians. Euclidean phase
    residuals below $4\times10^{-15}$ are displayed as zero.}
  \label{tab:nnlo-leading}
\end{table}

For a fully expanded inverse-spin series,
\begin{equation}
  c_1=\kappa_1+p_1,\qquad c_2=\kappa_2+p_1\kappa_1+p_2,
  \qquad (p_1,p_2)=
  \begin{cases}(10,45),&\text{Euclidean},\\
    (1.9,1.5975),&\text{Lorentzian}.
  \end{cases}
  \label{eq:nnlo-full-series}
\end{equation}
Thus the full $\lambda^{-14}$ term after boundary rephasing is
$\lambda^{-14}\mathcal A\operatorname{Re}(e^{\ii\theta}c_2)$. Using $c_r$
while retaining an external $P$ would count the dimension corrections twice.

Across all eight cases, we verified that $\kappa_2$ is conjugated at the
opposite saddle, is unchanged under a nonlinear change of coordinates, and
satisfies $4\kappa_2(2\bm j^{(0)})=\kappa_2(\bm j^{(0)})$, with absolute
discrepancies below $2\times10^{-11}$ in all three checks.

\subsection{Calibration of the display phase}
\label{app:phase-calibration}

For each geometry and $\gamma$, let $u_\lambda=W_{\Dl}(\lambda)/
|W_{\Dl}(\lambda)|$ for the unshifted map at the largest measured truncation
at each $\lambda$. We choose $\alpha$ and $\beta$ in
\Cref{eq:large-spin-display} to minimize
\[
  r_\phi^2 =
  \frac{\sum_\lambda\lambda^2
   \bigl[\operatorname{Im}(u_\lambda e^{-\ii(\alpha+\beta\lambda)})\bigr]^2}
  {\sum_\lambda\lambda^2}.
\]
The sums run from $\lambda=2$ through $140$ for the Euclidean data and through
$80$ for the Lorentzian data. This fit allows the real amplitude to change
sign. We take $\alpha\in[-\pi/2,\pi/2)$ and select the smoother of the two
possible sign sequences. Of the two values of $\beta\in[0,2\pi)$ separated by
$\pi$, we use the one that minimizes $\|\Delta F\|_2/\|F\|_2$, where
$\Delta F$ denotes successive differences of the rephased real reference values.

\begin{center}
  \small
  \renewcommand{\arraystretch}{1.12}
  \begin{tabular}{lrrrr}
    \toprule
    Geometry & $\gamma$ & $10^7\alpha$ & $\beta$ & $10^7 r_\phi$ \\
    \midrule
    Euclidean & $1.2$ & $1.460648758$ & $2.482534617142702$ & $7.181$ \\
             & $2$ & $-2.325765198$ & $2.482534620088850$ & $5.207$ \\
    Lorentzian & $1.2$ & $1.884363652$ & $4.591595791563154$ & $5.693$ \\
             & $2$ & $3.592071760$ & $4.591595789068351$ & $4.997$ \\
    \bottomrule
  \end{tabular}
\end{center}
The angles are in radians. The check on the shifted map in \Cref{sec:physics}
uses these parameters unchanged and gives equal weight to each measured
amplitude.

\clearpage
\printbibliography[heading=bibintoc,title={References}]

@article{Ashtekar1986,
  author  = {Ashtekar, Abhay},
  title   = {New Variables for Classical and Quantum Gravity},
  journal = {Physical Review Letters},
  volume  = {57},
  pages   = {2244--2247},
  year    = {1986},
  doi     = {10.1103/PhysRevLett.57.2244}
}

@article{RovelliSmolin1995,
  author  = {Rovelli, Carlo and Smolin, Lee},
  title   = {Spin Networks and Quantum Gravity},
  journal = {Physical Review D},
  volume  = {52},
  pages   = {5743--5759},
  year    = {1995},
  doi     = {10.1103/PhysRevD.52.5743},
  eprint  = {gr-qc/9505006},
  archivePrefix = {arXiv}
}

@article{ReisenbergerRovelli1997,
  author  = {Reisenberger, Michael P. and Rovelli, Carlo},
  title   = {{``Sum over surfaces''} form of loop quantum gravity},
  journal = {Physical Review D},
  volume  = {56},
  pages   = {3490--3508},
  year    = {1997},
  doi     = {10.1103/PhysRevD.56.3490},
  eprint  = {gr-qc/9612035},
  archivePrefix = {arXiv}
}

@article{Baez1998,
  author  = {Baez, John C.},
  title   = {Spin Foam Models},
  journal = {Classical and Quantum Gravity},
  volume  = {15},
  pages   = {1827--1858},
  year    = {1998},
  doi     = {10.1088/0264-9381/15/7/004},
  eprint  = {gr-qc/9709052},
  archivePrefix = {arXiv}
}

@article{FreidelKrasnov2008,
  author  = {Freidel, Laurent and Krasnov, Kirill},
  title   = {A New Spin Foam Model for 4d Gravity},
  journal = {Classical and Quantum Gravity},
  volume  = {25},
  pages   = {125018},
  year    = {2008},
  doi     = {10.1088/0264-9381/25/12/125018},
  eprint  = {0708.1595},
  archivePrefix = {arXiv}
}

@book{Ruhl1970,
  author    = {R{\"u}hl, W.},
  title     = {The Lorentz Group and Harmonic Analysis},
  publisher = {W. A. Benjamin},
  location  = {New York},
  year      = {1970}
}

@article{KerimovVerdiev1978,
  author  = {Kerimov, G. A. and Verdiev, Yi. A.},
  title   = {{Clebsch--Gordan} coefficients of the {SL(2,C)} group},
  journal = {Reports on Mathematical Physics},
  volume  = {13},
  number  = {3},
  pages   = {315--326},
  year    = {1978},
  doi     = {10.1016/0034-4877(78)90059-9}
}

@unpublished{Collet,
  author = {François Collet},
  title = {A (Simple) Expression of the Unitary-Irreducible $SL(2,\mathbb{C})$ Representations as a
Finite Sum of Exponentials},
  year = {2018},
  note = {Unfinished, unpublished manuscript, dated 5 April 2018}
}

@article{Alexandrov2010,
  author        = {Alexandrov, Sergei},
  title         = {The new vertices and canonical quantization},
  journal       = {Physical Review D},
  volume        = {82},
  pages         = {024024},
  year          = {2010},
  doi           = {10.1103/PhysRevD.82.024024},
  eprint        = {1004.2260},
  archivePrefix = {arXiv}
}

@article{Perez2013,
  author        = {Perez, Alejandro},
  title         = {The Spin Foam Approach to Quantum Gravity},
  journal       = {Living Reviews in Relativity},
  volume        = {16},
  pages         = {3},
  year          = {2013},
  doi           = {10.12942/lrr-2013-3},
  eprint        = {1205.2019},
  archivePrefix = {arXiv},
  primaryClass  = {gr-qc}
}

@article{DonaSarno2018,
  author        = {Don{\`a}, Pietro and Sarno, Giorgio},
  title         = {Numerical methods for {EPRL} spin foam transition amplitudes and Lorentzian recoupling theory},
  journal       = {General Relativity and Gravitation},
  volume        = {50},
  pages         = {127},
  year          = {2018},
  doi           = {10.1007/s10714-018-2452-7},
  eprint        = {1807.03066},
  archivePrefix = {arXiv},
  primaryClass  = {gr-qc}
}

@article{EPRL2008,
  author  = {Engle, Jonathan and Livine, Etera and Pereira, Roberto and Rovelli, Carlo},
  title   = {{LQG} vertex with finite Immirzi parameter},
  journal = {Nuclear Physics B},
  volume  = {799},
  pages   = {136--149},
  year    = {2008},
  eprint  = {0711.0146},
  archivePrefix = {arXiv}
}

@inbook{Engle_2023,
   title={Spin Foams: Foundations},
   ISBN={9789811930799},
   DOI={10.1007/978-981-19-3079-9_99-1},
   booktitle={Handbook of Quantum Gravity},
   publisher={Springer Nature Singapore},
   author={Engle, Jonathan and Speziale, Simone},
   year={2023},
   pages={1–40} }

@article{Barrett2010,
  author  = {Barrett, John W. and Dowdall, Richard J. and Fairbairn, Winston J. and Hellmann, Frank and Pereira, Roberto},
  title   = {Lorentzian spin foam amplitudes: graphical calculus and asymptotics},
  journal = {Classical and Quantum Gravity},
  volume  = {27},
  pages   = {165009},
  year    = {2010},
  eprint  = {0907.2440},
  archivePrefix = {arXiv}
}

@article{Speziale2017,
  author  = {Speziale, Simone},
  title   = {Boosting Wigner's {$nj$}-symbols},
  journal = {Journal of Mathematical Physics},
  volume  = {58},
  pages   = {032501},
  year    = {2017},
  eprint  = {1609.01632},
  archivePrefix = {arXiv}
}

@article{Dona2019,
  author  = {Don{\`a}, Pietro and Fanizza, Marco and Sarno, Giorgio and Speziale, Simone},
  title   = {Numerical study of the Lorentzian {Engle--Pereira--Rovelli--Livine} spin foam amplitude},
  journal = {Physical Review D},
  volume  = {100},
  pages   = {106003},
  year    = {2019},
  eprint  = {1903.12624},
  archivePrefix = {arXiv}
}

@article{Gozzini2021,
  author  = {Gozzini, Francesco},
  title   = {A high-performance code for {EPRL} spin foam amplitudes},
  journal = {Classical and Quantum Gravity},
  volume  = {38},
  pages   = {225010},
  year    = {2021},
  eprint  = {2107.13952},
  archivePrefix = {arXiv}
}

@article{DonaFrisoni2022,
  author  = {Don{\`a}, Pietro and Frisoni, Pietropaolo},
  title   = {How-To compute {EPRL} spin foam amplitudes},
  journal = {Universe},
  volume  = {8},
  pages   = {208},
  year    = {2022},
  eprint  = {2202.04360},
  archivePrefix = {arXiv}
}

@article{Anderson1970,
  author  = {Anderson, R. L. and R{\k{a}}czka, R. and Rashid, M. A. and Winternitz, P.},
  title   = {Recursion and Symmetry Relations for the {Clebsch--Gordan} Coefficients of the Homogeneous Lorentz Group},
  journal = {Journal of Mathematical Physics},
  volume  = {11},
  pages   = {1059--1068},
  year    = {1970},
  doi     = {10.1063/1.1665197}
}

@article{Schulten1975,
  author  = {Schulten, Klaus and Gordon, Roy G.},
  title   = {Exact recursive evaluation of {3j}- and {6j}-coefficients for quantum-mechanical coupling of angular momenta},
  journal = {Journal of Mathematical Physics},
  volume  = {16},
  pages   = {1961--1970},
  year    = {1975},
  doi     = {10.1063/1.522426}
}

@article{Fousse2007,
  author  = {Fousse, Laurent and Hanrot, Guillaume and Lef{\`e}vre, Vincent and P{\'e}lissier, Patrick and Zimmermann, Paul},
  title   = {{MPFR}: A Multiple-Precision Binary Floating-Point Library with Correct Rounding},
  journal = {ACM Transactions on Mathematical Software},
  volume  = {33},
  number  = {2},
  eid     = {13},
  year    = {2007},
  doi     = {10.1145/1236463.1236468}
}

@online{WIGSGLL,
  author       = {Johansson, H{\aa}kan T.},
  title        = {{WIGSGLL} library and program},
  organization = {Chalmers University of Technology},
  url          = {https://fy.chalmers.se/subatom/wigsgll/},
  note         = {Software webpage, version 0.1}
}

@online{FASTWIGXJ,
  author       = {Johansson, H{\aa}kan T.},
  title        = {{FASTWIGXJ} library and program},
  organization = {Chalmers University of Technology},
  url          = {https://fy.chalmers.se/subatom/fastwigxj/},
  note         = {Software webpage, version 1.6.1}
}

@article{Luscombe1998,
  author  = {Luscombe, James H. and Luban, Marshall},
  title   = {Simplified recursive algorithm for {Wigner 3j and 6j} symbols},
  journal = {Physical Review E},
  volume  = {57},
  pages   = {7274--7277},
  year    = {1998},
  doi     = {10.1103/PhysRevE.57.7274}
}

@article{Johansson2016,
  author  = {Johansson, H. T. and Forss{\'e}n, C.},
  title   = {Fast and accurate evaluation of {Wigner 3j, 6j, and 9j} symbols using prime factorization and multiword integer arithmetic},
  journal = {SIAM Journal on Scientific Computing},
  volume  = {38},
  number  = {1},
  pages   = {A376--A384},
  doi     = {10.1137/15M1021908},
  year    = {2016},
  eprint  = {1504.08329},
  archivePrefix = {arXiv}
}

@article{Livine2007,
  author  = {Livine, Etera R. and Speziale, Simone},
  title   = {A new spinfoam vertex for quantum gravity},
  journal = {Physical Review D},
  volume  = {76},
  pages   = {084028},
  year    = {2007},
  eprint  = {0705.0674},
  archivePrefix = {arXiv}
}

@article{Gray2021,
  author  = {Gray, Johnnie and Kourtis, Stefanos},
  title   = {Hyper-optimized tensor network contraction},
  journal = {Quantum},
  volume  = {5},
  pages   = {410},
  year    = {2021},
  eprint  = {2002.01935},
  archivePrefix = {arXiv}
}

@article{Matthews2018,
  author  = {Matthews, Devin A.},
  title   = {High-Performance Tensor Contraction without Transposition},
  journal = {SIAM Journal on Scientific Computing},
  volume  = {40},
  pages   = {C1--C24},
  year    = {2018},
  eprint  = {1607.00291},
  archivePrefix = {arXiv}
}

@inproceedings{CuTensorNet,
  author = {Bayraktar, Harun and Charara, Ali and Clark, David and
            Cohen, Saul and Costa, Timothy and Fang, Yao-Lung L. and
            Gao, Yang and Guan, Jack and Gunnels, John and Haidar, Azzam and
            Hehn, Andreas and Hohnerbach, Markus and Jones, Matthew and
            Lubowe, Tom and Lyakh, Dmitry and Morino, Shinya and Springer, Paul and
            Stanwyck, Sam and Terentyev, Igor and Varadhan, Satya and
            Wong, Jonathan and Yamaguchi, Takuma},
  title = {{cuQuantum SDK}: A High-Performance Library for Accelerating Quantum Science},
  booktitle = {2023 IEEE International Conference on Quantum Computing and Engineering (QCE)},
  pages = {1050--1061},
  year = {2023},
  doi = {10.1109/QCE57702.2023.00119},
  eprint = {2308.01999},
  archivePrefix = {arXiv},
  primaryClass = {quant-ph}
}

@misc{MartinonSoftware,
  author       = {Martinon, Jeremy},
  title        = {{\texttt{sl2cfoam++}}},
  version      = {1.2.1},
  organization = {Zenodo},
  year         = {2026},
  doi          = {10.5281/zenodo.25417668}
}

@misc{Xu2023Contraction,
      title={NP-Hardness of Tensor Network Contraction Ordering}, 
      author={Jianyu Xu and Hanwen Zhang and Ling Liang and Lei Deng and Yuan Xie and Guoqi Li},
      year={2023},
      eprint={2310.06140},
      archivePrefix={arXiv},
      primaryClass={cs.CC},
      url={https://arxiv.org/abs/2310.06140}, 
}

@article{Conrady_2010,
   title={A spin foam model for general Lorentzian 4-geometries},
   volume={27},
   ISSN={1361-6382},
   url={http://dx.doi.org/10.1088/0264-9381/27/18/185011},
   DOI={10.1088/0264-9381/27/18/185011},
   number={18},
   journal={Classical and Quantum Gravity},
   publisher={IOP Publishing},
   author={Conrady, Florian and Hnybida, Jeff},
   year={2010},
   month=jul, pages={185011} }

@manual{cuTENSOR,
  author       = {{NVIDIA Corporation}},
  title        = {{cuTENSOR}: Release Notes, Version 2.2.0},
  url          = {https://docs.nvidia.com/cuda/cutensor/2.2.0/release_notes.html}
}

@article{Han2020NLO,
  author = {Han, Muxin and Huang, Zichang and Liu, Hongguang and Qu, Dongxue},
  title = {Numerical computations of next-to-leading order corrections in spinfoam large-{$j$} asymptotics},
  journal = {Physical Review D},
  volume = {102},
  pages = {124010},
  year = {2020},
  doi = {10.1103/PhysRevD.102.124010},
  eprint = {2007.01998},
  archivePrefix = {arXiv},
  primaryClass = {gr-qc}
}

@article{DerkachovSpiridonov2019,
  author        = {Derkachov, S. E. and Spiridonov, V. P.},
  title         = {The {$6j$}-Symbols for the {$SL(2,\mathbb{C})$} Group},
  journal       = {Theoretical and Mathematical Physics},
  volume        = {198},
  number        = {1},
  pages         = {29--47},
  year          = {2019},
  doi           = {10.1134/S0040577919010033},
  eprint        = {1711.07073},
  archivePrefix = {arXiv},
  primaryClass  = {math-ph}
}

@article{Yu,
author = {Rasch, J. and Yu, A. C. H.},
title = {Efficient Storage Scheme for Precalculated {Wigner 3j, 6j and Gaunt} Coefficients},
journal = {SIAM Journal on Scientific Computing},
volume = {25},
number = {4},
pages = {1416--1428},
year = {2004},
doi = {10.1137/S1064827503422932}
}

@book{AndrewsAskeyRoy1999,
  author = {Andrews, George E. and Askey, Richard and Roy, Ranjan},
  title = {Special Functions},
  series = {Encyclopedia of Mathematics and its Applications},
  volume = {71},
  publisher = {Cambridge University Press},
  year = {1999},
  doi = {10.1017/CBO9781107325937}
}

@article{EnglePereira2009Finiteness,
  author = {Engle, Jonathan and Pereira, Roberto},
  title = {Regularization and finiteness of the {Lorentzian LQG} vertices},
  journal = {Physical Review D},
  volume = {79},
  pages = {084034},
  year = {2009},
  doi = {10.1103/PhysRevD.79.084034},
  eprint = {0805.4696},
  eprinttype = {arxiv}
}

@article{BianchiDonaSpeziale2011,
  author = {Bianchi, Eugenio and Don{\`a}, Pietro and Speziale, Simone},
  title = {Polyhedra in loop quantum gravity},
  journal = {Physical Review D},
  volume = {83},
  pages = {044035},
  year = {2011},
  doi = {10.1103/PhysRevD.83.044035},
  eprint = {1009.3402},
  eprinttype = {arxiv}
}

@article{KaminskiSahlmann2019,
  author = {Kami{\'n}ski, Wojciech and Sahlmann, Hanno},
  title = {The {Hessian} in Spin Foam Models},
  journal = {Annales Henri Poincar{\'e}},
  volume = {20},
  pages = {3927--3953},
  year = {2019},
  doi = {10.1007/s00023-019-00839-7},
  eprint = {1906.05258},
  eprinttype = {arxiv}
}

@article{Regge1961,
  author = {Regge, Tullio},
  title = {General relativity without coordinates},
  journal = {Il Nuovo Cimento},
  volume = {19},
  pages = {558--571},
  year = {1961},
  doi = {10.1007/BF02733251}
}

@misc{Frisoni2021SelfEnergy,
  author        = {Frisoni, Pietropaolo},
  title         = {Studying the {EPRL} spinfoam self-energy},
  year          = {2021},
  eprint        = {2112.08528},
  archivePrefix = {arXiv},
  primaryClass  = {gr-qc},
  note          = {Contribution to the Proceedings of the 16th Marcel Grossmann Meeting}
}

@article{FrisoniGozziniVidotto2022,
  author        = {Frisoni, Pietropaolo and Gozzini, Francesco and Vidotto, Francesca},
  title         = {Numerical analysis of the self-energy in covariant Loop Quantum Gravity},
  journal       = {Physical Review D},
  volume        = {105},
  pages         = {106018},
  year          = {2022},
  doi           = {10.1103/PhysRevD.105.106018},
  eprint        = {2112.14781},
  archivePrefix = {arXiv},
  primaryClass  = {gr-qc}
}

@article{DonaFrisoni2023MonteCarlo,
  author        = {Don\`a, Pietro and Frisoni, Pietropaolo},
  title         = {Summing bulk quantum numbers with Monte Carlo in spin foam theories},
  journal       = {Physical Review D},
  volume        = {107},
  pages         = {106008},
  year          = {2023},
  doi           = {10.1103/PhysRevD.107.106008},
  eprint        = {2302.00072},
  archivePrefix = {arXiv},
  primaryClass  = {gr-qc}
}

@article{Riello2013SelfEnergy,
  author        = {Riello, Aldo},
  title         = {Self-Energy of the Lorentzian {EPRL-FK} Spin Foam Model of Quantum Gravity},
  journal       = {Physical Review D},
  volume        = {88},
  pages         = {024011},
  year          = {2013},
  doi           = {10.1103/PhysRevD.88.024011},
  eprint        = {1302.1781},
  archivePrefix = {arXiv},
  primaryClass  = {gr-qc}
}

@article{Dona2018Infrared,
  author        = {Don\`a, Pietro},
  title         = {Infrared divergences in the {EPRL-FK} Spin Foam model},
  journal       = {Class. Quantum Grav.},
  volume        = {35},
  number        = {17},
  pages         = {175019},
  year          = {2018},
  doi           = {10.1088/1361-6382/aad38f},
  eprint        = {1803.00835},
  archivePrefix = {arXiv},
  primaryClass  = {gr-qc}
}

@article{HorvitzThompson1952,
  author        = {Horvitz, D. G. and Thompson, D. J.},
  title         = {A Generalization of Sampling Without Replacement From a Finite Universe},
  journal       = {Journal of the American Statistical Association},
  volume        = {47},
  number        = {260},
  pages         = {663--685},
  year          = {1952},
  doi           = {10.1080/01621459.1952.10483446}
}

@article{Levin1973,
  author  = {Levin, David},
  title   = {Development of non-linear transformations for improving convergence of sequences},
  journal = {International Journal of Computer Mathematics},
  volume  = {3},
  number  = {1--4},
  pages   = {371--388},
  year    = {1973},
  doi     = {10.1080/00207167308803075}
}

@article{Aitken1927,
  author  = {Aitken, A. C.},
  title   = {On {Bernoulli}'s numerical solution of algebraic equations},
  journal = {Proceedings of the Royal Society of Edinburgh},
  volume  = {46},
  pages   = {289--305},
  year    = {1927},
  doi     = {10.1017/S0370164600022070}
}

@article{RichardsonGaunt1927,
  author  = {Richardson, Lewis F. and Gaunt, J. Arthur},
  title   = {The deferred approach to the limit. {Part I}. Single lattice. {Part II}. Interpenetrating lattices},
  journal = {Philosophical Transactions of the Royal Society of London. Series A},
  volume  = {226},
  pages   = {299--361},
  year    = {1927},
  doi     = {10.1098/rsta.1927.0008}
}

@book{SrivastavaKarlsson1985,
  author    = {Srivastava, H. M. and Karlsson, P. W.},
  title     = {Multiple Gaussian Hypergeometric Series},
  publisher = {Ellis Horwood},
  address   = {Chichester},
  year      = {1985}
}

@article{DagumMenon1998,
  author  = {Dagum, Leonardo and Menon, Ramesh},
  title   = {{OpenMP}: An Industry-Standard {API} for
             Shared-Memory Programming},
  journal = {IEEE Computational Science \& Engineering},
  volume  = {5},
  number  = {1},
  pages   = {46--55},
  year    = {1998},
  doi     = {10.1109/99.660313}
}

@misc{RakhshanRabusseau2026,
  author        = {Rakhshan, Beheshteh T. and
                   Rabusseau, Guillaume},
  title         = {Tensor Cookbook: Mastering Tensors
                   through Diagrams},
  year          = {2026},
  eprint        = {2605.16610},
  archivePrefix = {arXiv},
  primaryClass  = {cs.LG}
}

@online{LAPACKDSTERF,
  title = {{DSTERF}: eigenvalues of a symmetric tridiagonal matrix},
  organization = {LAPACK},
  url = {https://netlib.org/lapack/double/dsterf.f},
  urldate = {2026-12-13},
  note = {Pal--Walker--Kahan variant of the QL or QR algorithm}
}

@article{Asante:2024eft,
    author = "Asante, Seth K. and Steinhaus, Sebastian",
    title = "{Efficient tensor network algorithms for spin foam models}",
    eprint = "2406.19676",
    archivePrefix = "arXiv",
    primaryClass = "gr-qc",
    doi = "10.1103/PhysRevD.110.106018",
    journal = "Physical Review D",
    volume = "110",
    number = "10",
    pages = "106018",
    year = "2024"
}

\end{document}